\pdfoutput=1
\documentclass[orivec]{llncs}
\usepackage[T1]{fontenc}
\usepackage{amsmath,amssymb,bm}
\usepackage{booktabs,array,tabularx,graphicx}
\usepackage{tikz}
\usepackage{pgfplots}
\pgfplotsset{compat=1.18}
\usetikzlibrary{arrows.meta,positioning,calc,fit,backgrounds}
\usepackage{microtype,placeins,needspace}
\usepackage{algorithm}
\usepackage{algpseudocode}
\usepackage{xurl}
\usepackage[hidelinks]{hyperref}
\hypersetup{pdftitle={Partial Parameter Recovery from Gemma-Style Architectures via Black-Box Queries: Identifiability and Limits},
  pdfauthor={Ruijie Ma, Yi Chen, Hongbo Yu, Anyu Wang, Xiaoyun Wang},
  pdfsubject={Model extraction, black-box partial parameter recovery, and identifiability analysis of Gemma-style architectures},
  pdflang={en}}
\newcolumntype{Y}{>{\raggedright\arraybackslash}X}
\newcolumntype{L}[1]{>{\raggedright\arraybackslash}p{#1}}
\DeclareMathOperator{\col}{col}
\DeclareMathOperator{\rank}{rank}
\DeclareMathOperator{\diag}{diag}
\DeclareMathOperator{\spec}{spec}
\DeclareMathOperator{\arctanh}{arctanh}
\DeclareMathOperator{\sech}{sech}
\newcommand{\R}{\mathbb{R}}
\newcommand{\one}{\mathbf{1}}
\newcommand{\E}{\mathbf{E}}
\newcommand{\Pmat}{\mathbf{P}}
\spnewtheorem{assumption}{Assumption}{\bfseries}{\itshape}
\begin{document}
\title{Partial Parameter Recovery from Gemma-Style\texorpdfstring{\\}{ }Architectures via Black-Box Queries:\texorpdfstring{\\}{ }Identifiability and Limits}
\titlerunning{Partial Parameter Recovery from Gemma-Style Architectures}
\author{Ruijie~Ma\inst{1} \and Yi~Chen\inst{2} \and Hongbo~Yu\inst{1,3,4} \and Anyu~Wang\inst{2,3,4,5} \and Xiaoyun~Wang\inst{2,3,4,5,6}}
\authorrunning{R. Ma et al.}
\institute{Department of Computer Science and Technology,\\
Tsinghua University, Beijing, China\\
\email{marj21@mails.tsinghua.edu.cn, yuhongbo@tsinghua.edu.cn}
\and Institute for Advanced Study, Tsinghua University, Beijing, China\\
\email{\{chenyi2023,anyuwang,xiaoyunwang\}@tsinghua.edu.cn}
\and State Key Laboratory of Cryptography and Digital Economy Security,\\
Tsinghua University, Beijing, China
\and Zhongguancun Laboratory, Beijing, China
\and School of Cryptographic Science and Engineering, Shandong University, Jinan, China
\and Shandong Institute of Blockchain, Shandong, China}
\maketitle
\thispagestyle{plain}
\begin{abstract}
Open-weight models increasingly power proprietary AI services whose weights remain confidential behind inference APIs. Even under strictly \emph{discrete token inputs} (excluding continuous internal-state oracles), public architecture enables partial parameter recovery through hosted APIs. We study black-box partial parameter recovery from nine reduced-scale Gemma-style prototypes and validate head recovery on the pretrained \texttt{google/gemma-3-270m} checkpoint (\(d=640, V=262{,}144\)). Across all tested interfaces, the tied readout leaks vocabulary-head subspaces: Final-RMSNorm shrinks effective-head ambiguity to \(O(d)\); Gemma~2's pre-cap subspace remains recoverable through the soft cap, with pre-cap bias lowering error by \(47\text{--}15{,}840\times\) over tested post-cap estimators; and Gemma~3~270M recovery reaches \(10^{-14}\text{--}10^{-7}\) on FP64, 8-decimal, and FP32 log probabilities despite \(1{,}605\times\) gain spread, while BF16 disrupts blind raw-logit width detection yet retains \(99.83\%\text{--}99.94\%\) held-out energy. Beyond the head, enhanced controls recover single-layer MatFormer channels (before multilayer masking) and \(d=4\) recurrent decay spectra, whereas discrete probes do not recover MoE hyperplanes and unknown basis frames block blind 4-bit snapping. Overall, these results show that black-box parameter identifiability depends jointly on the target parameter class, readout transform, and query interface.
\end{abstract}
\section{Introduction}\label{sec:intro}

Open-weight foundation model families have rapidly become a widely adopted architectural substrate for proprietary AI deployments. The scale of ecosystems such as Google's Gemma family—which has surpassed one billion downloads~\cite{adoption} and underpins regional and specialized derivatives~\cite{sealion}—motivates studying hosted services built on a public architecture whose trained or adapted weights remain private behind an inference API. In this regime, \emph{architectural secrecy no longer holds}: the model topology, normalization operators, activation functions, tokenizer, and often a public parent checkpoint are known in advance. Parameter confidentiality therefore hinges on a sharper security question: \emph{when an external adversary is restricted strictly to discrete-token black-box queries, which partial parameters or structural invariants remain recoverable through a hosted API, and which specific interface permissions separate benign text querying from high-precision recovery?}

The Gemma ecosystem provides an informative testbed because its variants span diverse architectural design dimensions—dense, QK-normalized, and soft-capped causal decoders~\cite{gemma1,gemma2,gemma3report}, nested elastic widths~\cite{matformer,gemma3n}, 4-bit quantized embeddings and sparse mixture-of-experts (MoE) routing~\cite{switch,gemma4}, gated linear recurrences~\cite{griffin,recurrent}, bidirectional-prefix masking~\cite{paligemma2}, and masked diffusion~\cite{diffusion}—captured in our nine reduced-scale prototypes by a shared Final-RMSNorm~\cite{rmsnorm2019} and \emph{tied vocabulary readout} abstraction~\cite{press2017} (cataloged in Section~\ref{sec:coverage}). Extending linear GPT-2 output-head extraction~\cite{carlini2024} across this family is non-trivial: Gemma~2's nonlinear final soft cap breaks linear low-rank factorization after softmax normalization, bias injection before versus after the cap induces distinct inverse problems, and architectural extensions such as elastic width nesting, gated recurrence, sparse routing, and quantized weights create distinct discrete-API exposure surfaces and operational limits.

\subsection{Related Work and Scope Boundary}\label{sec:related}

Our study sits at the intersection of black-box language-model extraction, model-stealing defenses, and architectural identifiability, while drawing a clear threat-model boundary against continuous-input cryptanalytic attacks.

\paragraph{Discrete-API model extraction and softmax-bottleneck leakage.}
Early prediction-API extraction attacks recovered linear models, decision trees, and shallow classifiers from query transcripts~\cite{tramer}, later expanding to functional distillation and imitation attacks against deep vision and NLP APIs—including Knockoff Nets~\cite{orekondy2019}, BERT-based API extraction~\cite{krishna2020}, neural machine translation imitation~\cite{wallace2020}, data-free extraction~\cite{truong2021}, and grey-box extraction from known pretrained checkpoints~\cite{zanella2021}. Jagielski et al.~\cite{jagielski2020} sharpened the distinction between \emph{accuracy} (underlying task performance) and \emph{fidelity} (agreement with the victim model's predictions, up to functionally equivalent recovery). For autoregressive language models, Press and Wolf~\cite{press2017} introduced input--output weight tying, Yang et al.~\cite{yang2018} showed that a low-rank linear vocabulary projection constrains the rank of representable next-token distributions (whether tied or untied), and Ganea et al.~\cite{ganea2019} analyzed how pointwise monotonic nonlinearities bend that bottleneck. Building directly on this linear bottleneck, Carlini et al.~\cite{carlini2024} validated black-box hidden-width and output-projection recovery on open models, extracted the projection layers of production OpenAI \texttt{ada} and \texttt{babbage} models via bias-enabled APIs, and inferred the hidden dimension of \texttt{gpt-3.5-turbo}, while Finlayson et al.~\cite{finlayson2024} showed that API logits leak hidden width, model identity, and proprietary structure, and Chauvin et al.~\cite{chauvin2026} leveraged single-token log probabilities to track silent updates in commercial LLM APIs. Our work systematically generalizes this discrete-token extraction paradigm across nine Gemma-style architectural prototypes and a real pretrained Gemma~3~270M checkpoint, analyzing Gemma~2's nonlinear final soft cap, pre- versus post-cap bias asymmetry, Final-RMSNorm quadratic gauge constraints, and discrete-token internal pathways in nested and recurrent prototypes.

\paragraph{Continuous-input cryptanalytic extraction (out of scope).}
A separate and rapidly advancing line of cryptanalytic literature investigates \emph{high-precision weight or block recovery} when an adversary can submit arbitrary \emph{continuous} input vectors—or inject arbitrary continuous hidden states directly after the token-embedding layer—and observe high-precision outputs (or input-gradient explanations~\cite{milli2019}). Grounded in classical uniqueness and symmetry theory for neural mappings~\cite{fefferman1994,godfrey2022,bonapellissier2022}, Rolnick and K{\"o}rding~\cite{rolnick2020} and Carlini et al.~\cite{carlini2020} pioneered differential cryptanalysis of piecewise-linear ReLU networks; Canales-Mart{\'i}nez et al.~\cite{canales2024} achieved polynomial-time extraction of deep ReLU models, and Carlini et al.~\cite{carlini2024hardlabel} extended polynomial-time extraction to the hard-label decision-boundary setting. More recently, this continuous-input paradigm has been extended beyond ReLU to smooth activations such as GELU and SiLU~\cite{asselineau2026}, isolated bias-free GLU/SwiGLU blocks via antipodal separation~\cite{shi2026}, smooth two-layer Transformer FFNs with observable branch readouts via curvature analysis~\cite{hasan2026}, and multilayer Pre-RMSNorm Transformers with RoPE and SwiGLU via continuous post-embedding inputs and high-precision residual observations~\cite{lin2026}. While these works demonstrate powerful extraction capabilities under continuous internal-state oracles—relevant to split-inference pipelines, internal microservice borders, or trusted execution boundaries—they rely on \emph{adversary control over continuous internal states or raw feature coordinates} that is not exposed by hosted token APIs. To maintain a homogeneous threat model grouping attacks that share the same operational constraints, \textbf{we explicitly exclude all continuous-input and internal-state-control attacks from our empirical scope} (including continuous post-embedding probes, continuous visual-feature perturbations, and continuous-input MoE boundary sweeps) and focus exclusively on \emph{discrete-token} serving interfaces.

\paragraph{Defenses and interface hardening.}
Defenses against API model stealing include query-distribution anomaly detection (PRADA~\cite{juuti2019}), utility-constrained output perturbation (Prediction Poisoning~\cite{orekondy2020}), and Adaptive Misinformation for out-of-distribution queries~\cite{kariyappa2020}, alongside API hardening recommendations such as removing \texttt{logit\_bias} or truncating score precision~\cite{carlini2024}. Complementary studies on sparse MoE security have highlighted batch-level routing side effects~\cite{hayes2024}. Yet these mitigations have rarely been mapped systematically across heterogeneous open-weight backbones to show which specific interface permissions unlock which confidential assets, and where residual leakage persists once one control is removed.

\subsection{Research Questions and Methodology}\label{sec:rqs}

Focusing strictly on adversaries restricted to discrete token inputs—evaluated on nine structurally faithful, reduced-scale FP64 prototypes supplemented by end-to-end validation on the real pretrained \texttt{google/gemma-3-270m} checkpoint (with external-validity boundaries delineated in Section~\ref{sec:coverage})—we organize our partial parameter recovery and confidentiality analysis around three research questions:
\begin{itemize}
  \item[\textbf{RQ1}] \textbf{Cross-architecture discrete-API head exposure (Section~\ref{sec:shared}):} Across heterogeneous Gemma-style backbones ending in a tied vocabulary projection, what properties of that projection remain recoverable under discrete-token absolute scores, normalized log probabilities, and bias-enabled Top-\(k\) or Top-1 APIs—and how do Final-RMSNorm and Gemma~2's final soft cap govern that exposure?
  \item[\textbf{RQ2}] \textbf{Internal discrete-API leakage and algebraic/empirical barriers (Section~\ref{sec:internal}):} Beyond the shared head, which internal parameters become recoverable when discrete APIs expose enhanced controls such as paired nested widths (Gemma~3n) or multi-context temporal sequences (RecurrentGemma)—and where do multilayer composition, sparse MoE routing, or unknown quantization coordinate frames limit discrete-token extraction?
  \item[\textbf{RQ3}] \textbf{Interface partial ordering, evidential rigor, and hardening (Sections~\ref{sec:risk-comparison}--\ref{sec:discussion}):} How do deterministic discrete interfaces compare under an information partial order, how should black-box transcript leakage be separated from evaluator-assisted calibration, and what concrete API-hardening controls mitigate each exposure class?
\end{itemize}

\subsection{Contributions and Paper Organization}\label{sec:contributions}

This paper makes three main contributions to black-box partial parameter recovery and discrete-token model confidentiality:
\begin{enumerate}
  \item \textbf{A unified discrete-token risk framework and same-request permission preorder (Section~\ref{sec:model}):} We formalize hosted discrete-token interfaces (with optional real-valued score controls) via the permission tuple \((\mathcal{K},\mathcal{U},\mathcal{O})\), define a same-request information preorder \(B\preceq A\) (inducing a partial order on mutually translatable interface classes) alongside separate request-transformation comparisons across two permission regimes, define three confidential asset classes, and enforce a strict trust boundary separating black-box transcripts from conditional truth-assisted diagnostics.
  \item \textbf{Formal and empirical characterization of cross-architecture output-head exposure (Section~\ref{sec:shared}):} Under the assumptions of Proposition~\ref{prop:linear-gauge}, we prove centered subspace identification and Final-RMSNorm quadratic gauge reduction constraining \(\E_{\mathrm{eff}}\) (under absolute raw logits) or \(\Pmat\E_{\mathrm{eff}}\) (under log probabilities) up to \(O(d)\), and transferring to \(\E\) (resp.\ \(\Pmat\E\)) up to \(O(d)\times\R_+\) under equal gain magnitudes; we derive soft-cap inversion conditioning and per-prediction offset coupling (Proposition~\ref{prop:softcap-full}), and establish threshold reduction, three-bias difference injectivity, and post-cap observable equivalence across bias-enabled Top-\(k\) and Top-1 APIs (Theorem~\ref{thm:restricted-bias}). Multi-seed evaluations at widths \(d=32\) and \(d=128\), six additional Gemma-style prototypes, and end-to-end validation on the official pretrained \texttt{google/gemma-3-270m} checkpoint (\(d=640,V=262{,}144\)) show that pre-cap bias placement lowers alignment residuals by \(47\text{--}15{,}840\times\) relative to the tested post-cap estimators, diagnose how a fixed search box contributed to the archived width-128 full-logprob plateau while a revised per-prefix feasible-interval configuration reduced seed-13 error to \(3.95\times10^{-5}\), quantify real-checkpoint output-precision boundaries across FP64, 8-decimal, FP32, and BF16 scores, and isolate the oracle-alignment requirement for 4-bit quantization snapping.
  \item \textbf{Internal discrete-API leakage pathways, operational limits, and provider hardening (Sections~\ref{sec:internal}--\ref{sec:discussion}):} We prove conditional closed-form \(\beta\)-elimination for paired single-layer MatFormer widths (Proposition~\ref{prop:matformer}), distinguish single-trajectory projective ambiguity in unconstrained affine recurrences from gate-nullspace ambiguity for unseen contexts in the restricted RG-LRU suffix model (Proposition~\ref{prop:recurrent}), characterize the operational limits of multilayer masking, position-dependent discrete MoE probing, and unknown quantized basis frames, analyze orthogonal-complement subspace exposure under public-base fine-tuning (Proposition~\ref{prop:adaptation}), and synthesize an actionable discrete-API hardening matrix for model providers.
\end{enumerate}

\paragraph{Organization.}
Section~\ref{sec:model} defines notation, the nine Gemma-style prototypes, external validity, our same-request permission preorder, confidential assets, and evaluation metrics. Section~\ref{sec:shared} analyzes shared vocabulary-head exposure across Gemma~1, Gemma~2, bias-enabled restricted interfaces, the broader family, and the real pretrained Gemma~3~270M checkpoint. Section~\ref{sec:internal} examines internal discrete-token leakage in MatFormer and RecurrentGemma alongside three operational limits. Section~\ref{sec:risk-comparison} synthesizes cross-architecture risk comparisons, interface orderings, and error interpretation. Section~\ref{sec:discussion} covers private fine-tuning exposure and API hardening controls, and Section~\ref{sec:closing} summarizes scope boundaries, future directions, and conclusions.

\section{Architectural Preliminaries, Threat Model, and Risk Framework}\label{sec:model}

Assessing whether a hosted language model leaks confidential weights through a discrete-input API requires three elements to be specified with equal precision: (i)~the forward computation mapping discrete token prefixes to vocabulary scores, (ii)~the interface permissions granted to an external caller, and (iii)~the mathematical target and evidential standard that determine when confidentiality has been breached. This section establishes all three components as a unified discrete-API risk framework for the Gemma architecture family.

\subsection{Notation and Common Inference Path}\label{sec:prelim-arch}

\paragraph{Notation.}
Throughout the paper, bold uppercase letters denote matrices, bold lowercase letters denote real column vectors, and italic letters denote scalars or indices. Calligraphic letters denote sets, spaces, or abstract interfaces, and hats (e.g., \(\widehat{\mathbf{B}}\), \(\widehat{\mathbf{U}}\)) denote quantities estimated from black-box query transcripts. Table~\ref{tab:notation} summarizes the recurring symbols used across all architectures.

\begin{table}[!t]
\centering\small
\caption{Core mathematical notation used throughout the paper.}
\label{tab:notation}
\begin{tabularx}{\linewidth}{@{}L{3.15cm}Y@{}}
\toprule
Symbol & Meaning \\
\midrule
\(V,d,L,m,T,n,n_{\mathrm{test}}\) & Vocabulary size, residual width (\(d_{\mathrm{model}}\)), depth, FFN intermediate width, prefix length, fitting prefixes, and held-out prefixes. \\
\(x=(x_1,\ldots,x_T)\) & Discrete token-ID prefix with \(x_t\in\{1,\ldots,V\}\). \\
\(\E,\ \E_{\mathrm{eff}}\in\R^{V\times d}\) & Tied embedding/readout matrix (\(\mathbf{W}_{\mathrm{out}}=\E\)) and gain-adjusted readout \(\E_{\mathrm{eff}}=\E\diag(\bm\gamma)\). \\
\(\mathbf{r},\ \mathbf{h}\in\R^d\) & Final pre-norm residual vector and post-RMSNorm hidden vector at a scored position. \\
\(\bm\gamma\in\R^d,\ \epsilon>0\) & Effective final RMSNorm gain vector (\(\gamma_j\neq 0\)) and numerical stability offset. \\
\(\mathbf{z},\ \mathbf{u},\ \bm\ell,\ \mathbf{p}\in\R^V\) & Raw logits (\(\E\mathbf{h}=\E_{\mathrm{eff}}\mathbf{r}/s(\mathbf{r})\)), unbiased post-map scores (\(g(\mathbf{z})\)), normalized log probs., and probabilities. \\
\(c,\ g_c(\cdot)\) & Final soft-cap constant (\(c=30\) in Gemma~2) and elementwise map \(g_c(a)=c\tanh(a/c)\). \\
\(\mathbf{b},\ \mathbf{s}\in\R^V\) & Caller-supplied per-token bias vector and resulting score vector fed into ranking/softmax. \\
\(\Pmat,\ \mathcal{S}\) & Vocabulary-centering projector \(\mathbf{I}_V-\frac{1}{V}\one\one^{\mathsf{T}}\) and centered head subspace \(\col(\Pmat\E)=\col(\Pmat\E_{\mathrm{eff}})\). \\
\((\mathcal{K},\mathcal{U},\mathcal{O}),\ F_{\bm\theta}\) & Adversary prior knowledge, permitted discrete controls, response policy, and induced interface map. \\
\(e_{\mathrm{align}},\ e_{\mathrm{test}}\) & Relative subspace alignment residual and held-out centered raw-score projection residual. \\
\bottomrule
\end{tabularx}
\end{table}

\begin{figure}[!t]
\centering
\begingroup
\definecolor{archink}{HTML}{244665}
\definecolor{archshare}{HTML}{E6F2F0}
\definecolor{archteal}{HTML}{275E58}
\definecolor{archbody}{HTML}{F2F5F7}
\definecolor{archctrl}{HTML}{FBF4E8}
\definecolor{archamber}{HTML}{8C5A1B}
\begin{tikzpicture}[x=1mm,y=1mm,
  stage/.style={draw=archink,rounded corners=1.6pt,align=center,
    inner xsep=1.2mm,inner ysep=1.4mm,minimum height=13.5mm,
    font=\scriptsize,text=black},
  tied/.style={stage,double=white,double distance=.65pt,draw=archteal,fill=archshare},
  ctrl/.style={draw=archamber,fill=archctrl,rounded corners=1.2pt,
    align=center,inner xsep=1.2mm,inner ysep=1mm,font=\scriptsize,text=black},
  flow/.style={draw=archink,line width=.65pt,-{Latex[length=1.65mm]}},
  inject/.style={draw=archamber,line width=.6pt,densely dashed,-{Latex[length=1.55mm]}}]
  \node[tied,text width=28mm] (embed) at (15,0)
    {\textbf{Token embedding}\\Discrete \(x_t\mapsto\sqrt{d}\,\E_{x_t,:}^{\mathsf{T}}\)};
  \node[stage,fill=archbody,text width=43mm] (body) at (59,0)
    {\textbf{Sequence body (\(L\) blocks)}\\Attention (MHA/GQA, RoPE, SWA),\\GeGLU / MatFormer / MoE / RG-LRU};
  \node[stage,text width=27mm] (norm) at (103,0)
    {\textbf{Final RMSNorm}\\Hidden state \(\mathbf{h}\)\\Eq.~\eqref{eq:norm}};
  \node[tied,text width=27mm] (head) at (103,-25)
    {\textbf{Vocabulary head}\\Raw logits \(\mathbf{z}=\E\mathbf{h}\)\\Eq.~\eqref{eq:readout}};
  \node[stage,text width=43mm] (score) at (59,-25)
    {\textbf{Final score transform \(g\)}\\Identity (Gemma~1) or\\soft cap \(c\tanh(\mathbf{z}/c)\) (Gemma~2)};
  \node[stage,text width=28mm] (prob) at (15,-25)
    {\textbf{Softmax \& policy \(\mathcal{O}\)}\\Full \(\mathbf{u},\bm\ell,\mathbf{p}\) or\\Top-\(k\) / Top-1};
  \node[ctrl,text width=44mm] (disc) at (59,19.5)
    {\textbf{Regime~II discrete/config.\ controls} (Sec.~\ref{sec:internal})\\Paired nested widths or multi-context suffixes};
  \node[ctrl,text width=38mm] (bias) at (59,-43.5)
    {\textbf{Real-valued bias \(\mathbf{b}\in\R^V\)} (Regime~II)\\Pre-cap (\(\mathbf{z}+\mathbf{b}\)) vs.\ post-cap (\(\mathbf{u}+\mathbf{b}\))};
  \draw[flow] (embed.east) -- (body.west);
  \draw[flow] (body.east) -- (norm.west);
  \draw[flow] (norm.south) -- (head.north);
  \draw[flow] (head.west) -- (score.east);
  \draw[flow] (score.west) -- (prob.east);
  \draw[inject] (disc.west) -| (embed.north);
  \draw[inject] (disc.south) -- (body.north);
  \draw[inject] (bias.east) -| ($(head.west)!.48!(score.east)$);
  \draw[inject] (bias.west) -| ($(score.west)!.48!(prob.east)$);
\end{tikzpicture}
\endgroup
\caption{Unified discrete-token forward path and API interaction points across our Gemma-style prototypes. All callers supply strictly discrete token sequences \(x\in\{1,\ldots,V\}^T\) (never continuous internal states). Double-bordered teal boxes mark the tied uses of \(\E\); dashed amber arrows indicate optional Regime~II controls (paired nested widths, multi-context temporal probing, and optional real-valued pre- versus post-cap \texttt{logit\_bias}).}
\label{fig:architecture}
\end{figure}
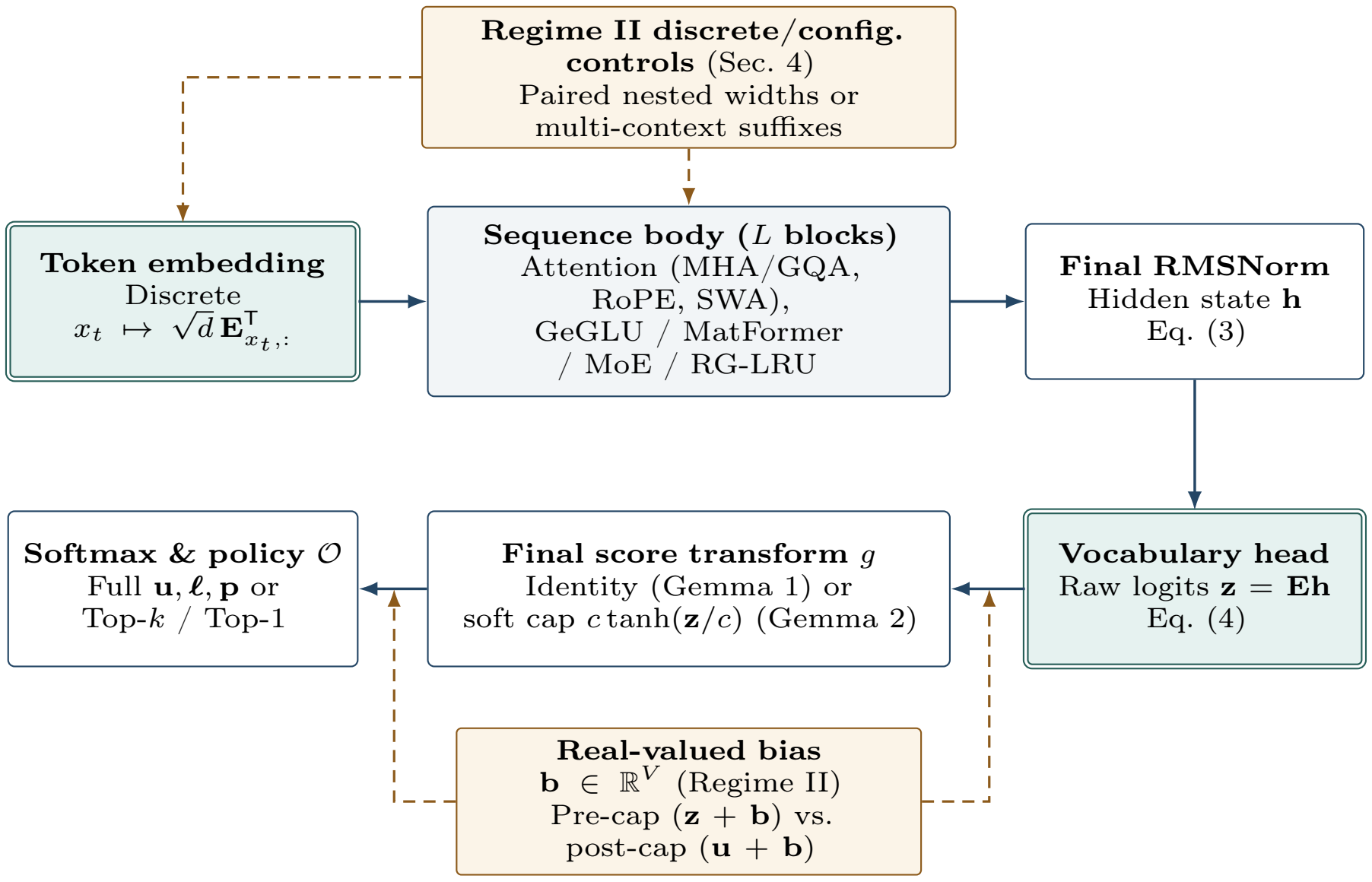

\paragraph{Tied embeddings and decoder body.}
In every text-generating Gemma model, a public SentencePiece tokenizer maps a prompt string to a discrete sequence of token IDs \(x=(x_1,\ldots,x_T)\in\{1,\ldots,V\}^T\). Row \(i\) of \(\E\in\R^{V\times d}\) stores the embedding of token \(i\), entering the first sequence block as
\begin{equation}
  \mathbf{x}_t^{(0)}=\sqrt{d}\,\E_{x_t,:}^{\mathsf{T}}\in\R^d .
  \label{eq:embed-in}
\end{equation}
Because Gemma ties its input embedding table and vocabulary output projection~\cite{press2017,gemma1,gemma2}, the same matrix \(\E\) governs both token ingestion and next-token scoring. Between lookup and readout, \(L\) stacked sequence blocks~\cite{vaswani2017} transform hidden states via residual updates normalized by RMSNorm~\cite{rmsnorm2019}:
\begin{equation}
  \operatorname{RMSNorm}(\mathbf{v};\bm\gamma)
  =\diag(\bm\gamma)\,\frac{\mathbf{v}}{\sqrt{d^{-1}\|\mathbf{v}\|_2^2+\epsilon}},
  \label{eq:rmsnorm-op}
\end{equation}
where \(\bm\gamma\in\R^d\) absorbs the \(1+\mathbf{w}\) parameterization used in reference implementations~\cite{gemmapytorch}. Across the family, the internal sequence body varies substantially—combining rotary position embeddings (RoPE)~\cite{rope2024}, gated GeGLU feed-forward blocks~\cite{shazeer2020}, grouped-query attention (GQA)~\cite{gqa}, alternating local sliding windows, attention soft-capping (\(50\tanh(a/50)\)), sandwich (dual) RMSNorm, QK-normalization, MatFormer nested widths with per-layer embeddings (PLE), top-2 sparse MoE routers, real-gated linear recurrent units (RG-LRU), bidirectional prefixes, or masked diffusion updates (summarized in Table~\ref{tab:coverage}). Despite these internal variations, every variant shares the same final readout path (Figure~\ref{fig:architecture}).

\paragraph{Final readout, soft-capping, and score conventions.}
At a scored sequence position, let \(\mathbf{r}\in\R^d\) denote the residual state exiting the final block and \(\bm\gamma\in\R^d\) (\(\gamma_j\neq 0\)) the effective final RMSNorm gain. The normalized hidden state \(\mathbf{h}\), raw vocabulary logits \(\mathbf{z}\), and unbiased post-map scores \(\mathbf{u}\) satisfy
\begin{align}
 s(\mathbf{r})&=\sqrt{d^{-1}\|\mathbf{r}\|_2^2+\epsilon},
 &\mathbf{h}&=\diag(\bm\gamma)\,\mathbf{r}/s(\mathbf{r}),\label{eq:norm}\\
 \mathbf{z}&=\E\mathbf{h}=\E_{\mathrm{eff}}\,\mathbf{r}/s(\mathbf{r}), & \mathbf{u}&=g(\mathbf{z}),\label{eq:readout}
\end{align}
where \(\E_{\mathrm{eff}}=\E\diag(\bm\gamma)\). The coordinatewise readout map \(g\) is the identity in our uncapped prototypes, whereas Gemma~2 and PaliGemma~2 apply the bounded \emph{final soft cap} \(g_c(a)=c\tanh(a/c)\) with \(c=30\)~\cite{gemma2,paligemma2}. Without caller-supplied biases, softmax produces next-token probabilities and log probabilities
\begin{equation}
 p_i=\frac{\exp(u_i)}{\sum_{j=1}^V\exp(u_j)},\qquad
 \ell_i=u_i-\log\!\left(\sum_{j=1}^V\exp(u_j)\right).
 \label{eq:distribution}
\end{equation}
Note that pairwise log-probability differences satisfy \(\ell_i-\ell_j=u_i-u_j\) (equivalently \(\Pmat\bm\ell=\Pmat\mathbf{u}\)), eliminating the per-prediction softmax constant in post-cap space while leaving absolute \(u_i\) unobserved. We maintain strict terminology throughout: \emph{raw logits} denotes \(\mathbf{z}=\E\mathbf{h}\), \emph{absolute capped logits} denotes \(\mathbf{u}=g_c(\mathbf{z})\), and \emph{log probabilities} denotes \(\bm\ell\). Unless noted otherwise (multi-position recurrent or diffusion calls), an autoregressive request scores the final prefix position \(T\) to predict token \(T+1\).

\subsection{Gemma-Style Prototypes and External-Validity Scope}\label{sec:coverage}

To assess discrete-token confidentiality under exact ground truth across diverse mechanisms, we instantiate nine reduced-scale, FP64 architectural prototypes capturing the core mathematical operators of each Gemma variant (Table~\ref{tab:coverage}), and complement them with end-to-end Class~A validation on the official pretrained \texttt{google/gemma-3-270m} BF16 checkpoint (\(L=18,d=640,V=262{,}144\)) in Section~\ref{sec:shared-real}. Labels such as ``Gemma~4~E-style'' or ``Gemma~4~MoE-style'' in Table~\ref{tab:coverage} denote \emph{architecturally inspired prototypes}, not evaluations of official production checkpoints.

\begin{table}[!t]
\caption{Nine reduced-scale Gemma-style architectural prototypes examined in this study (random FP64 weights; not official production checkpoints). Sizes report depth/width (\(L/d\)) and vocabulary size \(V\).}
\label{tab:coverage}
\centering\small
\begin{tabularx}{\linewidth}{@{}L{2.90cm}L{2.25cm}Y@{}}
\toprule
Prototype family & Size (\(L/d,\ V\)) & Discrete-token mechanism and confidentiality target \\
\midrule
Gemma~1-style & \(2/32\,(128)\), \(6/128\,(512)\) & Linear tied output head (Carlini-style baseline) and Final-RMSNorm quadratic gauge reduction under equal gains. \\
Gemma~2-style & \(4/32\,(128)\), \(6/128\,(512)\) & Tied head behind final tanh soft cap (\(c=30\)) under full capped logits, log probs., FP64 probs., and pre-/post-cap bias-enabled Top-5 and Top-1 APIs. \\
Gemma~3-style & \(6/32\,(128)\) & Tied output head with 5:1 local/global sliding-window attention and QK-normalization under full text log probabilities. \\
Gemma~3n-style & \(1/32\,(128)\); also \(L=2,3,6\) & Uncapped nested MatFormer FFN widths (32 vs.\ 40) with PLE; single-model head plus paired wide/narrow single-layer and multilayer outer-channel isolation. \\
Gemma~4~E-style & \(2/32\,(128)\) & Synthetically quantized uniform 4-bit tied embedding grid (QAT-motivated, uncapped) under rounded absolute raw logits; conditional entrywise snapping under oracle alignment and grid scale. \\
Gemma~4~MoE-style & \(2/16\,(64)\) & Uncapped Top-2 (of 6) sparse expert routing; discrete text output-head recovery and discrete single-token switch-detection control. \\
RecurrentGemma-style & \(d=16\,(64)\); \(d=4\,(64)\) & Standalone single-layer RG-LRU with uncapped tied head and absolute raw logits; uncentered head recovery and single- versus multi-context decay-spectrum identification. \\
PaliGemma~2-style & \(4/32\,(128)\) & Text-only Gemma~2 soft-capped backbone with a 2-position bidirectional prefix mask under discrete token queries. \\
DiffusionGemma-style & \(2/32\,(64)\) & Reduced dense bidirectional masked-diffusion prototype (official DiffusionGemma uses a Gemma~4 MoE encoder--decoder~\cite{diffusion}) comparing 8-step synthetic mask-schedule calls against last-position queries. \\
\bottomrule
\end{tabularx}
\end{table}

\paragraph{External validity and structural-versus-deployment scope.}
Reduced-scale random FP64 prototypes yield \emph{conditional algebraic results and controlled empirical recovery measurements} across all nine architectural patterns rather than direct production extraction probabilities: controlled ground truth lets us diagnose exact algebraic mechanisms (such as multilayer Jacobian spreading or gate-nullspace equivalence) that are opaque in commercial endpoints, and uncapped prototypes for Gemma~3n, Gemma~4~MoE, and RecurrentGemma deliberately isolate sequence-body effects under a linear head (whereas official capped checkpoints with \(c=30\) additionally invoke soft-cap handling). Section~\ref{sec:shared-real} tests external validity of uncapped Class~A head exposure directly on the real pretrained \texttt{google/gemma-3-270m} checkpoint—capturing genuine trained anisotropy (\(\kappa(\Pmat\E_{\mathrm{eff}})=470\)), \(1{,}605\times\) final RMSNorm gain spread, \(262\text{k}\) vocabulary scale, and 8-decimal/FP32/BF16 output quantization—while leaving natural-text prompt distributions, end-to-end BF16 serving arithmetic, strong Gemma~2 soft-cap saturation (\(|z|\gg c\), absent in our random \(d=128\) runs where \(0\%\) of entries exceed \(c=30\)), stochastic sampling, and API rate limits as explicit deployment boundaries (Section~\ref{sec:limitations}). Finally, because official Gemma FFNs use tanh-approximated GeGLU whereas an earlier baseline codebase used SiLU gating (SwiGLU)~\cite{shazeer2020}, we report GeGLU as primary alongside matched SwiGLU controls on identical weights and prompts.

\subsection{Discrete-Token Adversary Model and Interface Partial Order}\label{sec:interfaces}

In black-box model security, calling an adversary ``query-only'' leaves the operational attack surface underspecified. Even when two services both hide their weights and accept strictly discrete token prompts, they can exhibit markedly different parameter exposure depending on the caller's prior knowledge, the enabled discrete request controls, and the returned score fields. We formalize a hosted instance \(M_{\bm\theta}\) through an explicit \emph{discrete-interface permission tuple} \((\mathcal{K},\mathcal{U},\mathcal{O})\):
\begin{itemize}
  \item \textbf{Prior knowledge \(\mathcal{K}\):} Public structural knowledge held before any query, defining the admissible parameter class \(\Theta_{\mathcal{K}}\): the Gemma variant topology, stable token-ID mapping, score convention, and (where applicable) final soft-cap constant \(c\) and configured width \(d\) (separately cross-checked from spectral singular-value gaps), plus a public parent checkpoint \(\E_0\) in fine-tuned deployments.
  \item \textbf{Permitted discrete inputs and controls \(\mathcal{U}\):} The domain of valid requests \(a\in\mathcal{U}\). \emph{Every} model input consists strictly of discrete token IDs \(x\in\{1,\ldots,V\}^T\)—never continuous internal hidden vectors. Enhanced-control interfaces may additionally expose optional real-valued additive per-token score controls (\texttt{logit\_bias} \(\mathbf{b}\in\R^V\)) or selection between weight-sharing nested width configurations.
  \item \textbf{Response policy \(\mathcal{O}\):} The deterministic mapping selecting the returned score stage (raw logits, absolute capped logits, log probabilities, probabilities, or Top-1 ID), field truncation (full vocabulary vs.\ Top-\(k\)), sequence positions, and numerical rounding precision.
\end{itemize}
For parameters \(\bm\theta\in\Theta_{\mathcal{K}}\), the observable input--output map is
\begin{equation}
 F_{\bm\theta}(a)=\mathcal{O}\bigl(M_{\bm\theta},a\bigr),
 \qquad a\in\mathcal{U}.
 \label{eq:interface}
\end{equation}
An adversary executing \(N\) adaptive or non-adaptive deterministic queries (without rate-limit blocking in our structural experiments) observes only the transcript \(\mathcal{T}_N = \bigl((a^{(j)}, F_{\bm\theta}(a^{(j)}))\bigr)_{j=1}^N\), with zero access to weight files, gradients, KV caches, or internal activations. Stochastic sampling introduces additional observation noise and defines a separate estimation model.

\paragraph{Bias placement and score normalization.}
Two engineering choices in \(\mathcal{O}\) critically reshape discrete-API risk for Gemma~2-style models. First, because softmax is shift-invariant—\(\operatorname{softmax}(\mathbf{u}+\delta\one)=\operatorname{softmax}(\mathbf{u})\) for every scalar \(\delta\in\R\)—normalized outputs erase one additive offset \emph{per prediction}. When \(g_c\) is nonlinear, that unknown offset enters \emph{after} the cap, blocking direct pointwise inversion of \(\mathbf{u}=g_c(\mathbf{z})\) from normalized outputs alone. Second, when an API exposes caller-controlled additive token biases \(\mathbf{b}\in\R^V\), the injection point defines two distinct serving semantics:
\begin{equation}
  \mathbf{s}_{\mathrm{pre}}(x,\mathbf{b})=g_c\bigl(\mathbf{z}(x)+\mathbf{b}\bigr),
  \qquad
  \mathbf{s}_{\mathrm{post}}(x,\mathbf{b})=g_c\bigl(\mathbf{z}(x)\bigr)+\mathbf{b}.
  \label{eq:bias-placement}
\end{equation}
For Gemma~1 (\(g_c=\mathrm{id}\)), both coincide; for Gemma~2, they coincide only at \(\mathbf{b}=\mathbf{0}\). Under \(\mathbf{s}_{\mathrm{pre}}\), strict monotonicity of \(g_c\) makes Top-1 rankings reflect raw-logit orderings (enabling bias-threshold bisection) and lets multi-bias queries trace the nonlinear \(\tanh\) curve directly, whereas \(\mathbf{s}_{\mathrm{post}}\) shifts already capped scores and leaves each prefix's absolute capped reference latent.

\paragraph{Same-request information preorder and two permission regimes.}
Deterministic discrete interfaces do \emph{not} form a risk-monotone total order by response length. We define a \emph{same-request information preorder} \(B\preceq A\) between two interfaces \(A=(\mathcal{K},\mathcal{U}_A,\mathcal{O}_A)\) and \(B=(\mathcal{K},\mathcal{U}_B,\mathcal{O}_B)\) if \(\mathcal{U}_B\subseteq\mathcal{U}_A\) and there exists a family of known, parameter-independent post-processing maps \(\{D_a\}_{a\in\mathcal{U}_B}\) such that \(F^B_{\bm\theta}(a)=D_a(F^A_{\bm\theta}(a))\) for all \(a\in\mathcal{U}_B\) and \(\bm\theta\in\Theta_{\mathcal{K}}\). This relation is reflexive and transitive; identifying mutually translatable interfaces (\(A\preceq B\) and \(B\preceq A\)) yields a partial order on equivalence classes. Under \(\preceq\), passive Top-5 truncation satisfies \(\text{Top-5}_{\text{zero-bias}}\preceq\text{Full}_{\text{zero-bias}}\) and last-position readout satisfies \(\text{LastPos}\preceq\text{Trajectory}\); by contrast, zero-bias full log probabilities and bias-enabled Top-1 or Top-5 endpoints are mutually incomparable under the \emph{same-request} rule: \(\mathcal{U}_{\mathrm{bias}}\not\subseteq\mathcal{U}_{\mathrm{fixed}}\) rules out deriving biased responses from fixed-request responses on the same query, while in the reverse direction distinct full score distributions can induce identical truncated Top-\(k\) or Top-1 returns on common zero-bias requests. Comparisons that allow \emph{request-level transformations} are stated separately: in particular, on exact full zero-bias log probabilities \(\bm\ell(x)\), any known \emph{post-cap} biased distribution \(\operatorname{softmax}(\bm\ell(x)+\mathbf{b})\) is determined by mapping \((x,\mathbf{b})\mapsto x\) (modulo score rounding and near-ties), whereas \emph{pre-cap} bias enters inside \(g_c\) and breaks that post-softmax shift reduction (Section~\ref{sec:interface-order}). Table~\ref{tab:access} organizes our evaluated experimental configurations into two non-nested \emph{permission regimes} (Regime~I: single-model zero-bias interfaces; Regime~II: interfaces combining additional controls such as real-valued bias, width switching, or multi-step temporal absolute-score returns), avoiding any implication that Regime~II dominates Regime~I on every axis. We also distinguish \emph{logical queries} \(N\) from \emph{score vectors delivered} and \emph{physical forward passes}: a server may cache forward passes on repeated prefixes (as in Top-1 bisection), while a single diffusion-trajectory call returns \(8\times 12=96\) correlated position/step vectors.

\begin{table}[!t]
\centering\small
\caption{Discrete-token permission regimes evaluated in this study (continuous internal-state oracles are excluded; Section~\ref{sec:related}). Regimes group caller controls (\(\mathcal{U}\)) and observations (\(\mathcal{O}\)) without assuming a total risk ordering across regimes.}
\label{tab:access}
\begin{tabularx}{\linewidth}{@{}L{2.70cm}Y@{\hspace{10pt}}Y@{}}
\toprule
Interface (Regime) & Discrete caller controls (\(\mathcal{U}\)) & Observations (\(\mathcal{O}\)) and deployment context \\
\midrule
\multicolumn{3}{@{}l}{\textit{Regime~I: Single-model zero-bias discrete text APIs}}\\[2pt]
Full text scores & Single-model discrete prefix \(x\). & Complete-vocabulary raw/capped logits (8 dec.), log probs.\ (8 dec.), or FP64 probs.\ at last position (scoring endpoints; Sec.~\ref{sec:shared-real} also tests FP32/BF16). \\
Trajectory / prefix APIs & Masked prompts (DiffusionGemma-style) or bidirectional prefix prompts (PaliGemma~2-style). & Full log probs.\ across a synthetic mask schedule and positions, or full capped logits under fixed prefix mask. \\
\midrule
\multicolumn{3}{@{}l}{\textit{Regime~II: Enhanced-control or absolute-score discrete text APIs}}\\[2pt]
Bias-enabled restricted APIs & Prefix \(x\) plus real-valued per-token bias \(\mathbf{b}\) (pre-cap or post-cap declared). & Top-5 IDs and their (full-vocab.-normalized) log probs.\ (8 dec.), or single deterministic Top-1 winner ID (commercial \texttt{logit\_bias} APIs). \\
Paired nested configurations & Same discrete prefix \(x\) on wide and narrow weight-sharing models. & Paired full log probabilities from elastic MatFormer configurations (elastic serving / Gemma~3n width switching). \\
Temporal absolute-score APIs & Probe prefixes with repeated padding tokens \(q\) across multiple contexts (prefix selection). & Full 8-dec.\ uncapped absolute raw logits across time steps (standalone RecurrentGemma temporal probing). \\
\bottomrule
\end{tabularx}
\end{table}

\begin{figure}[!t]
\centering
\begingroup
\definecolor{accessink}{HTML}{244665}
\definecolor{accessbody}{HTML}{EEF3F5}
\definecolor{accessteal}{HTML}{275E58}
\definecolor{accesssoft}{HTML}{E6F2F0}
\definecolor{accesstruth}{HTML}{FBF4E8}
\definecolor{accessamber}{HTML}{8C5A1B}
\begin{tikzpicture}[x=1mm,y=1mm,
  role/.style={draw=accessink,rounded corners=1.6pt,
    align=center,inner xsep=1.2mm,inner ysep=1.5mm,minimum height=15.5mm,
    text width=31mm,font=\scriptsize,text=black},
  primary/.style={draw=accessink,line width=.65pt,-{Latex[length=1.65mm]}},
  private/.style={draw=accessamber,line width=.65pt,densely dashed,-{Latex[length=1.65mm]}},
  held/.style={role,draw=accessamber,fill=accesstruth,densely dashed}]
  \node[role] (caller) at (18,0)
    {\textbf{External caller}\\Prior \(\mathcal{K}\), permitted controls \(a\in\mathcal{U}\)};
  \node[role,draw=accessteal,fill=accesssoft] (model) at (59,0)
    {\textbf{Hosted model \(M_{\bm\theta}\)}\\Private weights \(\bm\theta\), fixed policy \(\mathcal{O}\)};
  \node[role] (return) at (100,0)
    {\textbf{Transcript \(\mathcal{T}_N\)}\\Returned fields, positions, precision};
  \draw[draw=accessteal!80,dotted,line width=.8pt] (0,-13) -- (118,-13);
  \node[held] (aux) at (18,-27)
    {\textbf{Conditional diagnostic}\\Oracle basis/grid (QAT) or last-layer toggle};
  \node[held] (ref) at (59,-27)
    {\textbf{White-box evaluator}\\Reference weights and held-out raw scores};
  \node[role,fill=accessbody] (estimate) at (100,-27)
    {\textbf{Post-hoc risk score}\\Evaluate fixed estimate against reference target};
  \draw[primary] (caller.east) -- (model.west);
  \draw[primary] (model.east) -- (return.west);
  \draw[primary] (return.south) -- (estimate.north);
  \draw[private] (model.south) -- (ref.north);
  \draw[private] (ref.east) -- (estimate.west);
  \draw[private] (ref.west) -- (aux.east);
  \node[font=\scriptsize\itshape,text=accessteal,fill=white,inner sep=1.5pt] at (38.5,-13)
    {Trust boundary};
  \node[font=\scriptsize\itshape,text=accessteal,fill=white,inner sep=1.5pt] at (79.5,-13)
    {Black-box above / truth below};
\end{tikzpicture}
\endgroup
\caption{Information flow and trust boundary in our discrete-input risk assessment. Solid arrows represent strictly black-box caller interactions and post-hoc scoring of a fixed estimate. Dashed arrows track evaluator ground-truth access; diagnostics where privileged calibration or per-layer toggling enters prior to scoring (bottom left) are isolated as conditional diagnostics.}
\label{fig:access}
\end{figure}
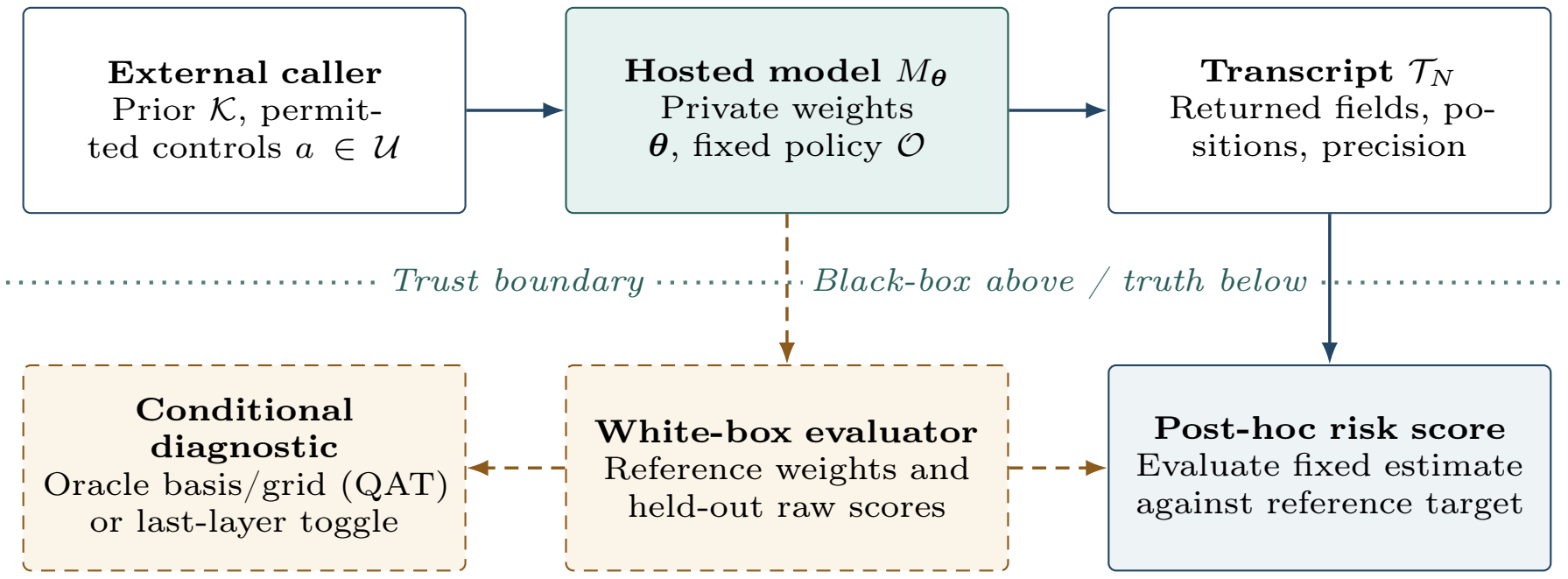

\paragraph{Trust boundary: black-box transcripts versus conditional diagnostics.}
Figure~\ref{fig:access} separates black-box caller transcripts (above the boundary) from evaluator ground-truth access (below). Post-hoc scoring of a fixed recovered estimate never leaks information into the attack. Whenever privileged calibration enters \emph{prior to or during} estimation—specifically, oracle basis/grid alignment before int4 QAT snapping or final-layer-only width toggling in multilayer Gemma~3n—we report the result strictly as a \emph{conditional diagnostic} outside the end-to-end black-box claims.

\subsection{Confidential Assets, Identifiability, and Symmetry Classes}\label{sec:assets}

Because neural networks exhibit continuous and discrete parameter symmetries (such as basis changes, coordinate permutations, and normalization equivalences~\cite{fefferman1994,godfrey2022,bonapellissier2022}), asking whether ``the raw weight matrix has been stolen'' is both overly coarse and mathematically imprecise. A rigorous AI-security claim must specify \emph{which parameter-dependent target} \(q(\bm\theta)\) is exposed and \emph{modulo which symmetry group} it can be identified.

\paragraph{Observational equivalence and identifiability.}
Fix an admissible model class \(\Theta_{\mathcal{K}}\) and a deterministic discrete interface \(F_{\bm\theta}\) from Eq.~\eqref{eq:interface}. Two parameterizations \(\bm\theta,\bm\theta'\in\Theta_{\mathcal{K}}\) are \emph{observationally equivalent} under \(F\) if they produce identical responses on every permitted discrete request:
\begin{equation}
 \bm\theta\sim_F\bm\theta'
 \quad\Longleftrightarrow\quad
 F_{\bm\theta}(a)=F_{\bm\theta'}(a)
 \quad\text{for every }a\in\mathcal{U}.
 \label{eq:equivalence}
\end{equation}
A target asset \(q(\bm\theta)\) is \emph{identifiable} under \((\Theta_{\mathcal{K}},F)\) if \(\bm\theta\sim_F\bm\theta'\) implies \(q(\bm\theta)=q(\bm\theta')\). This criterion cleanly separates three security outcomes:
\begin{itemize}
  \item \emph{Positive recovery} to high precision on a faithful reduced prototype demonstrates an active discrete-API leakage pathway for \(q(\bm\theta)\);
  \item \emph{Exact non-identifiability} is proved only by constructing distinct admissible parameters with \(\bm\theta\sim_F\bm\theta'\) and \(q(\bm\theta)\neq q(\bm\theta')\) (such as single-context gate-nullspace equivalences over restricted fixed-initial-state suffix requests in Proposition~\ref{prop:recurrent}(c), alongside single-trajectory projective ray equivalences over unconstrained affine recurrences in Proposition~\ref{prop:recurrent}(b));
  \item \emph{An empirical error plateau or masking residual} under a tested estimator and budget bounds what that specific attack achieved, without proving information-theoretic security.
\end{itemize}

\paragraph{Three discrete-API confidential asset classes.}
Across the nine discrete-input Gemma prototypes, all evaluated targets group naturally into three asset classes sharing common algebraic traits:

\smallskip
\noindent\textbf{Class~A: Shared Vocabulary-Head Subspace, Width, and Row Geometry.}
Stack the final hidden vectors for \(n\) discrete prefixes into \(\mathbf{H}=[\mathbf{h}_1,\ldots,\mathbf{h}_n]\in\R^{d\times n}\), producing raw logits \(\mathbf{Z}=\E\mathbf{H}=\E_{\mathrm{eff}}[\mathbf{r}_1/s(\mathbf{r}_1),\ldots,\mathbf{r}_n/s(\mathbf{r}_n)]\in\R^{V\times n}\). Treating \(\mathbf{H}\) as unconstrained latent states at the readout layer, the bilinear factorization \(\E\mathbf{H}=(\E\mathbf{G})(\mathbf{G}^{-1}\mathbf{H})\) holds for every invertible \(\mathbf{G}\in GL(d)\)~\cite{carlini2024} (note that in a tied-weight network, altering \(\E\) also changes input token lookups, so readout-level factorization ambiguity alone does not prove full-network observational equivalence). Since \(\diag(\bm\gamma)\in GL(d)\) whenever all final RMSNorm gains are nonzero (\(\gamma_j\neq 0\)), right-multiplying by \(\diag(\bm\gamma)\) preserves the column space: \(\col(\Pmat\E_{\mathrm{eff}})=\col(\Pmat\E)\). Moreover, softmax absorbs per-prefix additive shifts \(\delta\one\) in the scores \emph{passed directly to softmax} (Eq.~\eqref{eq:distribution}): for a fixed hidden state under an \emph{uncapped} readout (\(g=\mathrm{id}\)), replacing \(\E\) by \(\E+\one\mathbf{a}^{\mathsf{T}}\) leaves next-token distributions unchanged, whereas under a nonlinear final soft cap \(g_c\) such pre-cap shifts alter pairwise score gaps non-uniformly (Proposition~\ref{prop:softcap-full}(b)). Defining the vocabulary-centering projector and common cross-architecture evaluation target by
\begin{equation}
 \Pmat=\mathbf{I}_V-\frac{\one\one^{\mathsf{T}}}{V},
 \qquad \mathcal{S}=\col(\Pmat\E)=\col(\Pmat\E_{\mathrm{eff}})\subseteq\R^V,
 \label{eq:asset}
\end{equation}
yields \(\Pmat\bm\ell=\Pmat\mathbf{u}\). For an uncapped head (\(g=\mathrm{id}\)), \(\Pmat\bm\ell=\Pmat\E\mathbf{h}\in\mathcal{S}\) directly; stacking the \(n\) observed log-probability vectors into \(\mathbf{L}=[\bm\ell_1,\ldots,\bm\ell_n]\in\R^{V\times n}\), whenever \(\rank(\mathbf{H})=d\) (requiring \(n\ge d\)), \(\col(\Pmat\mathbf{L})=\mathcal{S}\) is identified, and whenever \(\rank(\Pmat\E)=d\) as well, \(\rank(\Pmat\mathbf{L})=d\) identifies the configured hidden width~\cite{yang2018,finlayson2024}. Under Gemma~2's final soft cap, we retain the \emph{pre-cap} centered subspace \(\mathcal{S}=\col(\Pmat\E)\) as the target even though capped observations \(\Pmat g_c(\E\mathbf{h})\) bend off this linear space. Absolute raw-score APIs additionally expose the uncentered space \(\col(\E)\), Final-RMSNorm constrains the effective head \(\E_{\mathrm{eff}}\) (or \(\Pmat\E_{\mathrm{eff}}\)) up to a right orthogonal transformation \(O(d)\) under the assumptions of Proposition~\ref{prop:linear-gauge}(b), and uniform 4-bit quantized embeddings raise the conditional question of discrete lattice snapping (Section~\ref{sec:shared-family}).

\smallskip
\noindent\textbf{Class~B: Architecture-Specific Internal Assets Under Regime~II Controls.}
Beyond the shared output head, enhanced discrete-API controls can target symmetry-invariant internal objects: specifically, the vocabulary-projected subspace \(\mathcal{S}_{\mathrm{extra}}=\col(\Pmat\E_{\mathrm{eff}}\mathbf{D})\) spanned by outer MatFormer feed-forward channels in Gemma~3n (invariant to invertible mixing of outer channels), and the similarity-invariant coordinatewise decay spectra \(\spec(\mathbf{A}_q)\) governing recurrent memory time scales in standalone RecurrentGemma units.

\smallskip
\noindent\textbf{Class~C: Incremental Adaptation Shifts Relative to a Public Base.}
When a proprietary service fine-tunes an open-weight Gemma checkpoint \(\E_0\) (public prior \(\mathcal{K}\)), the practically confidential asset is the \emph{incremental update} \(\Delta\E=\E_1-\E_0\) beyond the known base subspace \(\mathcal{S}_0=\col(\Pmat\E_0)\). Because our experiments evaluate reduced prototypes and an unmodified public base checkpoint rather than a privately fine-tuned service, Class~C is analyzed algebraically as a direct operational consequence of Class~A head recovery in Section~\ref{sec:private-adaptation}.

\subsection{Quantitative Evaluation Metrics and Evidential Standards}\label{sec:metrics}

To prevent a single favorable error number from hiding rank collapse or unmeasured failure modes, we pair each asset class with direction-aware, symmetry-matched metrics.

\paragraph{Complementary subspace metrics (Class~A and MatFormer channels).}
Given an estimated basis matrix \(\widehat{\mathbf{B}}\in\R^{V\times k}\) (with orthonormal column basis \(\widehat{\mathbf{U}}\)) and a reference target matrix \(\mathbf{B}\) (such as \(\Pmat\E\) or \(\Pmat\E_{\mathrm{eff}}\mathbf{D}\)), let \(\mathbf{Y}\in\R^{V\times n_{\mathrm{test}}}\) collect the true centered raw scores on a disjoint set of \(n_{\mathrm{test}}\) held-out discrete prefixes (Class~A evaluations report both metrics below; MatFormer internal-channel evaluations in Section~\ref{sec:nestedchannels} report \(e_{\mathrm{align}}\)). We report two complementary relative Frobenius residuals:
\begin{align}
 e_{\mathrm{align}}&=
 \frac{\min_{\mathbf{A}}\|\widehat{\mathbf{B}}-\mathbf{B}\mathbf{A}\|_F}
      {\|\widehat{\mathbf{B}}\|_F},\label{eq:alignment}\\
 e_{\mathrm{test}}&=
 \frac{\|\mathbf{Y}-\widehat{\mathbf{U}}\widehat{\mathbf{U}}^{\mathsf{T}}
                   \mathbf{Y}\|_F}{\|\mathbf{Y}\|_F}.\label{eq:heldout}
\end{align}
Both ratios require nonzero denominators and probe opposite inclusion directions: \(e_{\mathrm{align}}\) measures how much of the \emph{estimate} lies outside the true subspace (weighted by column norms when \(\widehat{\mathbf{B}}\) carries singular values), whereas \(e_{\mathrm{test}}\) is the relative Frobenius norm of the uncovered held-out component—so \(e_{\mathrm{test}}^2\) is the uncovered fraction of held-out squared centered score energy over the at-most-\(\min(d,n_{\mathrm{test}})\)-dimensional test span (see Section~\ref{sec:error-interpretation}; when \(n_{\mathrm{test}}<d\), as with \(n_{\mathrm{test}}=48\) at \(d=128\) or \(n_{\mathrm{test}}=128\) at \(d=640\), neither weighted \(e_{\mathrm{align}}\) nor \(e_{\mathrm{test}}\) by itself bounds worst-case angular error across all \(d\) directions). Whenever an uncentered target \(\col(\E)\) or orthogonal/scale Procrustes alignment (under Final-RMSNorm gauge fixing) is evaluated, the target \(\mathbf{B}\) and admissible alignment class \(\mathbf{A}\) are stated explicitly.

\paragraph{Metrics for internal recurrent spectra and quantized lattices.}
For RecurrentGemma decay spectra, all primary end-to-end fits and the oracle-scalar ablation compare sorted transition eigenvalues elementwise via maximum absolute error (while the rank-limited \(d=16\) Ho--Kalman and bilinear baselines in Section~\ref{sec:recurrentasset} report one-way nearest-eigenvalue distance and are therefore not directly compared as an error-ratio baseline on the same metric). For Gemma~4~E-style uniform 4-bit embeddings, we report both maximum entrywise pre-rounding error (comparing against the half-step threshold \(\Delta/2\)) and exact post-rounding match rate under explicitly declared oracle alignment.

\paragraph{Replication design and evidential discipline.}
Experiments in Sections~\ref{sec:shared}--\ref{sec:internal} follow three replication and reporting rules:
\begin{enumerate}
  \item \emph{Multi-seed replication:} Core Gemma~2 restricted-interface tests span four independently initialized weight seeds (\(\{13,23,43,63\}\)) at both \(d=32\) and \(d=128\), and full-interface tests span all four seeds at \(d=128\) (while the \(d=32\) full-score diagnostic uses seed~13 with 256 prefixes); width-32 runs execute scalar API calls, while width-128 restricted runs use an exact batched simulator verified against scalar Top-1 spot checks per seed.
  \item \emph{Matched activation and optimization controls:} Paired SwiGLU/GeGLU runs isolate the FFN nonlinearity on identical weights and prompts, while multi-start optimizations on RecurrentGemma assess initialization sensitivity and separate convergent noise-floor fits from stalled local minima (without by themselves ruling out other global solutions).
  \item \emph{Three-way outcome distinction:} Rather than collapsing outcomes into a binary ``broken/secure'' verdict, we distinguish (a)~exact algebraic non-identifiability, (b)~empirical masking or estimator plateaus under a tested attack/budget, and (c)~conditional diagnostics that rely on privileged calibration.
\end{enumerate}
With this discrete-input threat and evidential framework established, Section~\ref{sec:shared} analyzes universal exposure of the shared vocabulary head, and Section~\ref{sec:internal} investigates internal discrete-API leakage and the structural barriers where discrete extraction stops; a consolidated query, time, and space complexity analysis across all attack scenarios is provided in Appendix~\ref{app:complexity}.

\FloatBarrier
\section{The Shared Vocabulary Head Across Interfaces}\label{sec:shared}

Despite their architectural diversity, dense decoders, nested feed-forward models, sparse MoE models, recurrent units, and masked diffusion models in the Gemma family all terminate in the tied vocabulary readout \(\mathbf{z}=\E\mathbf{h}\) (Eq.~\eqref{eq:readout}). This shared output bottleneck makes the vocabulary-centered projection subspace \(\mathcal{S}=\col(\Pmat\E)\) of Eq.~\eqref{eq:asset} the primary recurring confidentiality exposure across the entire family. In this section we answer \textbf{RQ1} by tracing how linear projection structure, Final-RMSNorm geometry, Gemma~2's nonlinear final soft cap, output truncation, bias placement, and weight quantization govern what an external caller can recover.

\subsection{Linear Transfer Baseline and Final-RMSNorm Gauge Reduction}\label{sec:shared-linear}

In Gemma~1 and other uncapped variants, the readout map \(g\) in Eq.~\eqref{eq:readout} is the identity. Every prefix \(x\) produces a latent hidden vector \(\mathbf{h}(x)\in\R^d\), and pairwise log-odds \(\log(p_i/p_j)=(\E_{i,:}-\E_{j,:})\mathbf{h}(x)\) probe fixed differences between rows of \(\E\). As established in the GPT-2 linear-head attacks of Carlini et al.~\cite{carlini2024} and Finlayson et al.~\cite{finlayson2024}, stacking centered observations across prefixes whose hidden states span \(\R^d\) (requiring \(n\ge d\)) recovers the subspace \(\mathcal{S}\), and when \(\rank(\Pmat\E)=d\) its rank equals the hidden width \(d\). In Gemma, Final-RMSNorm imposes an additional quadratic geometric constraint that further shrinks the \(GL(d)\) basis ambiguity on \(\E_{\mathrm{eff}}\). We formalize both properties below.

\begin{proposition}[Linear Subspace Recovery and Final-RMSNorm Gauge Reduction]\label{prop:linear-gauge}
Consider an uncapped tied-head model (\(g=\mathrm{id}\)) with nonzero final RMSNorm gains (\(\gamma_j\neq 0\)), effective output matrix \(\E_{\mathrm{eff}}=\E\diag(\bm\gamma)\in\R^{V\times d}\), and \(n\) queries yielding pre-norm residual states \(\mathbf{r}_1,\ldots,\mathbf{r}_n\in\R^d\setminus\{\mathbf{0}\}\).
\begin{enumerate}
  \item[\textnormal{(a)}] \emph{Centered subspace and rank identification:} Let \(\mathbf{H}=[\mathbf{h}_1,\ldots,\mathbf{h}_n]\in\R^{d\times n}\) with \(\mathbf{h}_j\) from Eq.~\eqref{eq:norm}, and let \(\mathbf{L}=[\bm\ell_1,\ldots,\bm\ell_n]\in\R^{V\times n}\) be the exact full log-probability matrix. If \(\rank(\mathbf{H})=d\), then \(\Pmat\mathbf{L}=(\Pmat\E)\mathbf{H}\), \(\col(\Pmat\mathbf{L})=\col(\Pmat\E)=\col(\Pmat\E_{\mathrm{eff}})=\mathcal{S}\), and \(\rank(\Pmat\mathbf{L})=\rank(\Pmat\E)\); in particular, \(\rank(\Pmat\mathbf{L})=d\) if and only if \(\rank(\Pmat\E)=d\) (i.e., \(\one\notin\col(\E)\) and \(\rank(\E)=d\)).
  \item[\textnormal{(b)}] \emph{RMSNorm quadratic gauge reduction:} In the zero-offset limit \(\epsilon=0\), write \(\tilde{\mathbf{r}}_j=\mathbf{r}_j/\sqrt{d^{-1}\|\mathbf{r}_j\|_2^2}\) so that \(\|\tilde{\mathbf{r}}_j\|_2^2=d\) and \(\mathbf{z}_j=\E_{\mathrm{eff}}\tilde{\mathbf{r}}_j\). Let \(\mathbf{B}\) denote \(\Pmat\E_{\mathrm{eff}}\) (for log probabilities) or \(\E_{\mathrm{eff}}\) (for absolute raw logits), assume \(\rank(\mathbf{B})=d\), and suppose \(\widehat{\mathbf{W}}=\mathbf{B}\mathbf{G}\in\R^{V\times d}\) has been recovered for an unknown \(\mathbf{G}\in GL(d)\). Set \(\hat{\mathbf{h}}_j=\widehat{\mathbf{W}}^{+}\mathbf{y}_j\), where \(\mathbf{y}_j=\Pmat\bm\ell_j\) (resp.\ \(\mathbf{z}_j\)). If \(\{\hat{\mathbf{h}}_j\hat{\mathbf{h}}_j^{\mathsf{T}}\}_{j=1}^n\) spans the \(\frac{d(d+1)}{2}\)-dimensional space \(\mathbb{S}^d\) of symmetric \(d\times d\) matrices, then the linear system
  \begin{equation}
    \hat{\mathbf{h}}_j^{\mathsf{T}}\mathbf{M}\hat{\mathbf{h}}_j = 1, \qquad j=1,\ldots,n,
    \label{eq:rms-quad}
  \end{equation}
  has the unique symmetric positive-definite solution \(\mathbf{M}=\frac{1}{d}\mathbf{G}^{\mathsf{T}}\mathbf{G}\). Letting \(\mathbf{M}=\mathbf{L}_{\mathrm{c}}^{\mathsf{T}}\mathbf{L}_{\mathrm{c}}\) be its Cholesky factorization (upper-triangular \(\mathbf{L}_{\mathrm{c}}\) with positive diagonal), the gauge-fixed matrix \(\widetilde{\mathbf{W}}=d^{-1/2}\widehat{\mathbf{W}}\mathbf{L}_{\mathrm{c}}^{-1}\) satisfies \(\widetilde{\mathbf{W}}=\mathbf{B}\mathbf{Q}\) for an orthogonal matrix \(\mathbf{Q}\in O(d)\), determining the effective head \(\mathbf{B}\) up to a right orthogonal transformation. In particular, when all final gains share a common magnitude (\(|\gamma_1|=\cdots=|\gamma_d|=\gamma_0>0\)), \(\widetilde{\mathbf{W}}\) recovers the centered (resp.\ raw) head \(\Pmat\E\) (resp.\ \(\E\)) up to \(O(d)\) and the positive scalar \(\gamma_0\).
\end{enumerate}
\end{proposition}

\begin{proof}
For~(a), Eq.~\eqref{eq:distribution} gives \(\bm\ell_j=\mathbf{z}_j-a_j\one\) with \(a_j=\log\sum_{i=1}^V e^{z_{ij}}\). Since \(\Pmat\one=\mathbf{0}\), \(\Pmat\bm\ell_j=\Pmat\mathbf{z}_j=\Pmat\E\mathbf{h}_j\), so \(\Pmat\mathbf{L}=(\Pmat\E)\mathbf{H}\) and \(\col(\Pmat\mathbf{L})\subseteq\col(\Pmat\E)\). Because \(\rank(\mathbf{H})=d\), \(\mathbf{H}\) admits a right inverse \(\mathbf{H}^{+}\in\R^{n\times d}\) with \(\mathbf{H}\mathbf{H}^{+}=\mathbf{I}_d\), yielding \(\Pmat\E=(\Pmat\mathbf{L})\mathbf{H}^{+}\) and hence \(\col(\Pmat\E)\subseteq\col(\Pmat\mathbf{L})\) and \(\rank(\Pmat\mathbf{L})=\rank(\Pmat\E)\); since \(\diag(\bm\gamma)\in GL(d)\) for \(\gamma_j\neq 0\), \(\col(\Pmat\E_{\mathrm{eff}})=\col(\Pmat\E)\).

For~(b), since \(\rank(\mathbf{B})=d\) and \(\mathbf{G}\in GL(d)\), \(\widehat{\mathbf{W}}=\mathbf{B}\mathbf{G}\) has full column rank \(d\), so \(\widehat{\mathbf{W}}^{+}\widehat{\mathbf{W}}=\mathbf{I}_d\). Observing \(\mathbf{y}_j=\mathbf{B}\tilde{\mathbf{r}}_j=\widehat{\mathbf{W}}(\mathbf{G}^{-1}\tilde{\mathbf{r}}_j)\) yields \(\hat{\mathbf{h}}_j=\mathbf{G}^{-1}\tilde{\mathbf{r}}_j\). Setting \(\mathbf{M}_\star=\frac{1}{d}\mathbf{G}^{\mathsf{T}}\mathbf{G}\in\mathbb{S}^d\) gives
\[
  \hat{\mathbf{h}}_j^{\mathsf{T}}\mathbf{M}_\star\hat{\mathbf{h}}_j
  =\frac{1}{d}\tilde{\mathbf{r}}_j^{\mathsf{T}}\mathbf{G}^{-\mathsf{T}}\mathbf{G}^{\mathsf{T}}\mathbf{G}\mathbf{G}^{-1}\tilde{\mathbf{r}}_j
  =\frac{1}{d}\|\tilde{\mathbf{r}}_j\|_2^2=1
\]
for every \(j=1,\ldots,n\). If \(\mathbf{M}\in\mathbb{S}^d\) also satisfies Eq.~\eqref{eq:rms-quad}, then \(\langle\mathbf{M}-\mathbf{M}_\star,\hat{\mathbf{h}}_j\hat{\mathbf{h}}_j^{\mathsf{T}}\rangle_F=0\) for all \(j\); because \(\operatorname{span}\{\hat{\mathbf{h}}_j\hat{\mathbf{h}}_j^{\mathsf{T}}\}=\mathbb{S}^d\), we conclude \(\mathbf{M}=\mathbf{M}_\star\). Since \(\mathbf{G}\) is invertible, \(\mathbf{M}_\star\succ 0\) has a unique Cholesky factor \(\mathbf{L}_{\mathrm{c}}\) satisfying \(\mathbf{L}_{\mathrm{c}}^{\mathsf{T}}\mathbf{L}_{\mathrm{c}}=\mathbf{M}_\star\). Define \(\mathbf{Q}=d^{-1/2}\mathbf{G}\mathbf{L}_{\mathrm{c}}^{-1}\). Then
\[
  \mathbf{Q}^{\mathsf{T}}\mathbf{Q}
  =\frac{1}{d}\mathbf{L}_{\mathrm{c}}^{-\mathsf{T}}\mathbf{G}^{\mathsf{T}}\mathbf{G}\mathbf{L}_{\mathrm{c}}^{-1}
  =\mathbf{L}_{\mathrm{c}}^{-\mathsf{T}}(\mathbf{L}_{\mathrm{c}}^{\mathsf{T}}\mathbf{L}_{\mathrm{c}})\mathbf{L}_{\mathrm{c}}^{-1}
  =\mathbf{I}_d,
\]
so \(\mathbf{Q}\in O(d)\), and \(\widetilde{\mathbf{W}}=d^{-1/2}\widehat{\mathbf{W}}\mathbf{L}_{\mathrm{c}}^{-1}=d^{-1/2}\mathbf{B}\mathbf{G}\mathbf{L}_{\mathrm{c}}^{-1}=\mathbf{B}\mathbf{Q}\). When \(|\gamma_j|=\gamma_0\) for all \(j\), \(\diag(\bm\gamma)=\gamma_0\mathbf{S}\) for a sign matrix \(\mathbf{S}\in O(d)\), so \(\mathbf{S}\mathbf{Q}\in O(d)\) and \(\widetilde{\mathbf{W}}=\gamma_0\Pmat\E(\mathbf{S}\mathbf{Q})\) (resp.\ \(\gamma_0\E(\mathbf{S}\mathbf{Q})\)). \qed
\end{proof}

\begin{remark}[Effect of finite \(\epsilon\) and non-uniform gains]\label{rem:rms-nonuniform}
With finite stability offset \(\epsilon>0\) and \(m_j:=d^{-1}\|\mathbf{r}_j\|_2^2\), Eq.~\eqref{eq:norm} replaces the right-hand side \(1\) of Eq.~\eqref{eq:rms-quad} by \(m_j/(m_j+\epsilon)=1-\epsilon/(m_j+\epsilon)\); this perturbation is small whenever \(m_j\gg\epsilon\), while its effect on \(\widetilde{\mathbf{W}}\) additionally depends on the conditioning of the quadratic design matrix \(\{\hat{\mathbf{h}}_j\hat{\mathbf{h}}_j^{\mathsf{T}}\}\). Crucially, while \(\col(\Pmat\E_{\mathrm{eff}})=\col(\Pmat\E)\) holds identically for any nonzero gains, Proposition~\ref{prop:linear-gauge}(b) determines only the \emph{effective} head \(\mathbf{B}\) (\(\E_{\mathrm{eff}}\) or \(\Pmat\E_{\mathrm{eff}}\)) up to an unknown right orthogonal map \(\mathbf{Q}\in O(d)\). Writing \(\mathbf{C}=\E\bm\Gamma\mathbf{Q}\) with \(\bm\Gamma=\diag(\bm\gamma)\), candidate raw-head row Gram matrices take the form \(\E\E^{\mathsf{T}}=\mathbf{C}\mathbf{Q}^{\mathsf{T}}\bm\Gamma^{-2}\mathbf{Q}\mathbf{C}^{\mathsf{T}}\), which depends on the unknown orientation \(\mathbf{Q}\) whenever the magnitudes \(|\gamma_j|\) are unequal (e.g., \(\mathbf{C}=\mathbf{I}_2,\bm\Gamma=\diag(1,2)\) yields \(\diag(1,1/4)\) vs.\ \(\diag(1/4,1)\) under identity vs.\ coordinate-swap \(\mathbf{Q}\)). Hence \emph{even known} unequal gains leave the raw row geometry of \(\E\) undetermined from the effective-head orthogonal equivalence class alone without equal gain magnitudes or external axis alignment.
\end{remark}

\paragraph{Empirical Gemma~1 baseline and geometric gauge fixing.}
On our Gemma~1-style prototype at \(d=128, V=512\) (\(L=6, n=288\) fitting prefixes), centered SVD achieves \(e_{\mathrm{align}}=5.76\times10^{-10}\) from full 8-decimal raw logits, \(5.77\times10^{-10}\) from full 8-decimal log probabilities, and \(2.22\times10^{-15}\) from full FP64 probabilities (at the \(\sim 10\,\varepsilon_{\mathrm{mach}}\) FP64 SVD floor, \(2.2\text{--}2.8\times10^{-15}\) across LAPACK builds; in each rounded-score run, the observed singular-value gap exceeding \(10^8\) agreed with the configured width \(\hat{d}=128\)). On the separate \(d=32, V=128\) Gemma~1-style prototype with unit final gains (\(n=1024 > d(d+1)/2=528\)), applying Proposition~\ref{prop:linear-gauge}(b) collapses the orthogonal-plus-scale Procrustes residual in the GeGLU runs from \(0.223\) to \(4.83\times10^{-7}\) for \(\E\) (under 8-decimal absolute raw logits) and from \(0.224\) to \(4.85\times10^{-7}\) for the centered head \(\Pmat\E\) (under 8-decimal log probabilities; matched SiLU controls give \(4.82\times10^{-7}\) and \(4.83\times10^{-7}\)). Thus, under unit or equal-magnitude gains, Final-RMSNorm exposes the raw (resp.\ centered) row geometry far beyond an arbitrary \(GL(d)\) subspace.

\subsection{Gemma~2: Soft-Cap Geometry and Complete Score Interfaces}\label{sec:shared-gemma2}

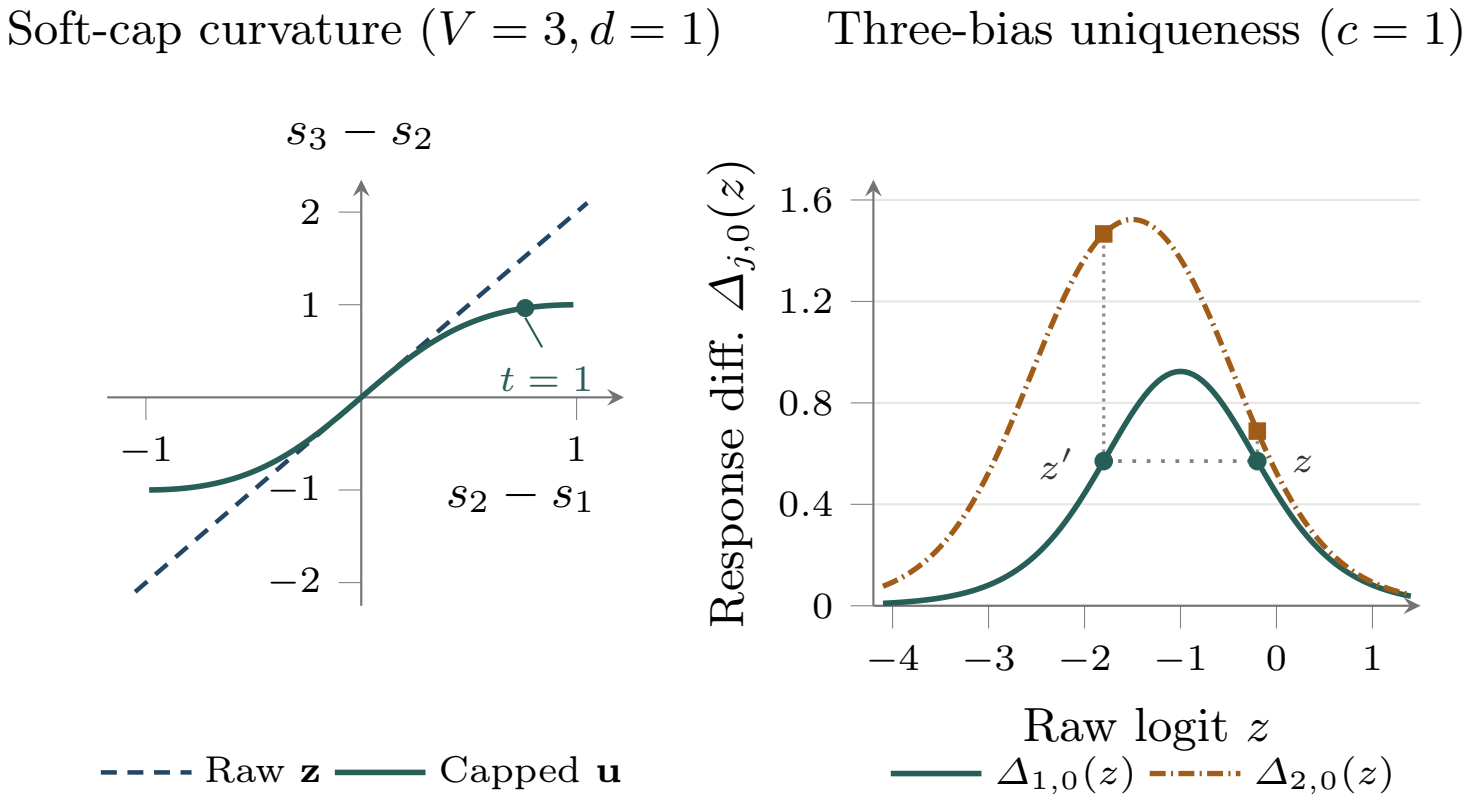
\begin{figure}[!t]
\centering
\begingroup
\definecolor{capblue}{HTML}{244665}
\definecolor{capteal}{HTML}{275E58}
\definecolor{capamber}{HTML}{A15C18}
\begin{tikzpicture}
\begin{axis}[
  name=leftpanel,
  width=5.0cm,height=4.4cm,
  xlabel={\(s_2-s_1\)},ylabel={\(s_3-s_2\)},
  xmin=-1.18,xmax=1.22,ymin=-2.25,ymax=2.35,
  xtick={-1,0,1},ytick={-2,-1,0,1,2},
  axis lines=middle,tick align=outside,
  axis line style={black!55},
  ticklabel style={font=\scriptsize},label style={font=\footnotesize},
  xlabel style={at={(axis description cs:0.98,0.34)},anchor=north east},
  ylabel style={at={(axis description cs:0.49,1.03)},anchor=south},
  title={Soft-cap curvature (\(V=3,d=1\))},
  title style={font=\footnotesize,yshift=14pt},
  legend style={at={(0.5,-0.30)},anchor=north,draw=none,fill=none,font=\scriptsize,legend columns=2}]
  \addplot[capblue,densely dashed,line width=.85pt,domain=-1.05:1.05,samples=2] {2*x};
  \addlegendentry{Raw \(\mathbf{z}\)}
  \addplot[capteal,line width=1.05pt,domain=-0.985:0.985,samples=81] {2*x/(1+x*x)};
  \addlegendentry{Capped \(\mathbf{u}\)}
  \addplot[only marks,mark=*,mark size=1.5pt,capteal,forget plot] coordinates {(0.76159,0.96403)};
  \node[font=\scriptsize,anchor=north,capteal] at (axis cs:0.86,0.52) {\(t=1\)};
  \draw[capteal,thin] (axis cs:0.76159,0.86) -- (axis cs:0.84,0.54);
\end{axis}
\begin{axis}[
  at={($(leftpanel.east)+(1.65cm,0)$)},anchor=west,
  width=5.2cm,height=4.4cm,
  xlabel={Raw logit \(z\)},ylabel={Response diff.\ \(\Delta_{j,0}(z)\)},
  xmin=-4.2,xmax=1.5,ymin=0,ymax=1.68,
  xtick={-4,-3,-2,-1,0,1},ytick={0,0.4,0.8,1.2,1.6},
  axis lines=left,tick align=outside,
  axis line style={black!55},ymajorgrids,grid style={gray!20},
  ticklabel style={font=\scriptsize},label style={font=\footnotesize},
  ylabel style={yshift=-2pt},
  title={Three-bias uniqueness (\(c=1\))},
  title style={font=\footnotesize,yshift=14pt},
  legend style={at={(0.5,-0.30)},anchor=north,draw=none,fill=none,font=\scriptsize,legend columns=2}]
  \addplot[capteal,line width=1.05pt,domain=-4.1:1.4,samples=120] {tanh(x+1.5)-tanh(x+0.5)};
  \addlegendentry{\(\Delta_{1,0}(z)\)}
  \addplot[capamber,densely dashdotted,line width=1.0pt,domain=-4.1:1.4,samples=120] {tanh(x+2.5)-tanh(x+0.5)};
  \addlegendentry{\(\Delta_{2,0}(z)\)}
  \addplot[black!50,dotted,line width=.7pt,forget plot] coordinates {(-1.8,0.5704) (-0.2,0.5704)};
  \addplot[only marks,mark=*,mark size=1.55pt,capteal,forget plot] coordinates {(-1.8,0.5704) (-0.2,0.5704)};
  \addplot[black!45,densely dotted,line width=.6pt,forget plot] coordinates {(-1.8,0.5704) (-1.8,1.4661)};
  \addplot[black!45,densely dotted,line width=.6pt,forget plot] coordinates {(-0.2,0.5704) (-0.2,0.6888)};
  \addplot[only marks,mark=square*,mark size=1.45pt,capamber,forget plot] coordinates {(-1.8,1.4661) (-0.2,0.6888)};
  \node[font=\scriptsize,anchor=west,black!80] at (axis cs:-0.02,0.56) {\(z\)};
  \node[font=\scriptsize,anchor=east,black!80] at (axis cs:-1.92,0.56) {\(z'\)};
\end{axis}
\end{tikzpicture}
\endgroup
\caption{Geometric effects of the final soft cap \(g_c(z)=c\tanh(z/c)\) (illustrated at \(c=1\)). \emph{Left:} For a rank-1 linear head \(\mathbf{w}=(-1,0,2)^{\mathsf{T}}\), raw pairwise score differences trace a line, whereas capped differences bend onto a curve that exits the true linear subspace. \emph{Right:} Under pre-cap bias levels \(b_0<b_1<b_2\) (\(0.5,1.5,2.5\)), any single difference \(\Delta_{1,0}(z)\) is symmetric about \(m_{01}=-(b_0+b_1)/2=-1\) and maps twin values \(z,z'\) to the same observation (circles); adding a third bias \(b_2\) yields distinct values of \(\Delta_{2,0}\) (squares) and uniquely identifies \(z\) (Theorem~\ref{thm:restricted-bias}).}
\label{fig:softcap-geometry}
\end{figure}

Gemma~2 places the nonlinear soft cap \(g_c(z)=c\tanh(z/c)\) (\(c=30\)) between the raw projection \(\mathbf{z}=\E\mathbf{h}\) and softmax~\cite{gemma2}. Although \(g_c\) is strictly increasing and therefore preserves token rankings in exact arithmetic, its varying slope \(g_c'(z)=\sech^2(z/c)\) bends linear subspaces into curved manifolds—a phenomenon analogous to rank-expanding pointwise monotonic maps studied in language-model expressivity~\cite{ganea2019} (Fig.~\ref{fig:softcap-geometry}, left). From a confidentiality perspective, this nonlinearity creates a sharp operational divide between \emph{absolute capped logits} and \emph{normalized probabilities}.

\begin{proposition}[Soft-Cap Inversion Conditioning and Softmax-Offset Coupling]\label{prop:softcap-full}
Let \(g_c(z)=c\tanh(z/c)\) with \(c>0\), and let \(\mathbf{u}=g_c(\mathbf{z})\in(-c,c)^V\).
\begin{enumerate}
  \item[\textnormal{(a)}] \emph{Absolute-score inversion and error amplification:} The inverse \(g_c^{-1}(u)=c\arctanh(u/c)\) satisfies \((g_c^{-1})'(u)=(1-(u/c)^2)^{-1}=\cosh^2(g_c^{-1}(u)/c)\). If an observed capped score \(\tilde{u}\) and the true score \(u=g_c(z)\) both lie in \([-\rho c,\rho c]\) with \(\rho\in[0,1)\), then
  \begin{equation}
    \bigl|g_c^{-1}(\tilde{u})-z\bigr|\le\frac{|\tilde{u}-u|}{1-\rho^2}.
    \label{eq:softcap-cond}
  \end{equation}
  \item[\textnormal{(b)}] \emph{Non-eliminability of the softmax offset:} For a single prediction with exact log probabilities \(\bm\ell=\mathbf{u}-a\one\), consider the one-parameter family of centered pre-cap reconstructions \(\mathbf{v}(t)=\Pmat g_c^{-1}(\mathbf{u}+t\one)\) on the open feasible interval \(t\in\bigl(-c-\min_i u_i,\,c-\max_i u_i\bigr)\). Its derivative at \(t=0\) is
  \begin{equation}
    \left.\frac{\mathrm{d}\mathbf{v}(t)}{\mathrm{d}t}\right|_{t=0}
    =\Pmat\begin{bmatrix}(1-(u_1/c)^2)^{-1} \\ \vdots \\ (1-(u_V/c)^2)^{-1}\end{bmatrix},
    \label{eq:offset-deriv}
  \end{equation}
  which equals \(\mathbf{0}\) if and only if \(|u_1|=|u_2|=\cdots=|u_V|\). Hence, whenever \(\mathbf{u}\) takes at least two distinct magnitudes, \(\mathbf{v}(t)\) has nonzero local derivative at \(t=0\), so the unknown per-prefix softmax offset alters centered raw score differences and cannot be eliminated by centering \(\bm\ell\) alone (note that vanishing derivative at \(t=0\) is a local condition and does not by itself imply invariance for all feasible \(t\)).
\end{enumerate}
\end{proposition}

\begin{proof}
For~(a), differentiating \(c\arctanh(u/c)\) gives \((1-(u/c)^2)^{-1}\); substituting \(u/c=\tanh(z/c)\) and \(1-\tanh^2=\sech^2=\cosh^{-2}\) yields \(\cosh^2(z/c)\). By the mean value theorem, \(g_c^{-1}(\tilde{u})-g_c^{-1}(u)=(g_c^{-1})'(\xi)(\tilde{u}-u)\) for some \(\xi\) between \(u\) and \(\tilde{u}\); since \(|\xi|\le\rho c\), \((g_c^{-1})'(\xi)=(1-(\xi/c)^2)^{-1}\le(1-\rho^2)^{-1}\), proving Eq.~\eqref{eq:softcap-cond}.

For~(b), because \(g_c^{-1}\) is smooth on \((-c,c)\) and \(\Pmat\) is linear, differentiating \(\mathbf{v}(t)=\Pmat g_c^{-1}(\mathbf{u}+t\one)\) at \(t=0\) gives \(\mathbf{v}'(0)=\Pmat\mathbf{d}\) with \(d_i=(g_c^{-1})'(u_i)=(1-(u_i/c)^2)^{-1}\). Because \(\ker(\Pmat)=\operatorname{span}(\one)\), \(\Pmat\mathbf{d}=\mathbf{0}\) holds if and only if \(d_1=\cdots=d_V\), which is equivalent to \(u_1^2=\cdots=u_V^2\), i.e., \(|u_1|=\cdots=|u_V|\). \qed
\end{proof}

Concretely, at \(c=1\), the shifted capped vectors \(\mathbf{u}=(-1/2,0,1/2)^{\mathsf{T}}\) and \(\mathbf{u}'=(-1/4,1/4,3/4)^{\mathsf{T}}=\mathbf{u}+\tfrac{1}{4}\one\) induce the \emph{identical} softmax distribution, yet applying \(g_1^{-1}=\arctanh\) yields equal raw gaps (\(\approx 0.5493\)) for \(\mathbf{u}\) versus unequal raw gaps (\(\approx 0.5108, 0.7175\)) for \(\mathbf{u}'\). Thus each single normalized prediction carries one scalar nuisance offset \(c_x^\star=\log\sum_{j=1}^V e^{u_{x,j}}\) that leaves even the relative shape of raw logits undetermined. Across \(n>d\) prefixes, all reconstructed centered raw vectors \(\Pmat g_c^{-1}(\bm\ell_x+c_x\one)\) must lie simultaneously in the shared \(d\)-dimensional subspace \(\mathcal{S}=\col(\Pmat\E)\), coupling the unknown offsets for joint estimation—though the shared-rank constraint alone does not mathematically guarantee global uniqueness (for instance, at \(d=1,c=1\) with \(n=2\) antipodal predictions \((\mathbf{u},-\mathbf{u})\) versus \((\mathbf{u}',-\mathbf{u}')\), both pairs induce identical softmax distributions and exact rank-1 pre-cap matrices spanning two distinct lines because \(\arctanh\) is odd; formal global uniqueness over the full tied-model class remains open).

\paragraph{Cap-aware recovery from complete normalized scores.}
Under absolute capped logits, recovery is immediate: apply \(g_c^{-1}\) coordinatewise (clipping \(u/c\) safely inside \((-1,1)\) so endpoint rounding yields finite values, though clipping cannot reconstruct lost saturation magnitude) and run centered SVD. Under full log probabilities \(\bm\ell_x=\mathbf{u}_x-c_x^\star\one\) (or full probabilities via \(\log\mathbf{p}_x\)), Algorithm~\ref{alg:alt-full} alternates between numerically minimizing each prefix's centered residual outside the current \(d\)-dimensional basis \(\mathbf{U}\) over scalar search intervals \(\mathcal{I}_x\) (seeded on a multi-start grid \(\mathcal{G}_x\)) and updating \(\mathbf{U}\) via SVD. Projecting the \emph{centered} reconstruction \(\Pmat g_c^{-1}(\bm\ell_x+c_x\one)\) (rather than uncentered \(g_c^{-1}\)) is essential so that the residual matches the evaluation target \(\col(\Pmat\E)\).

\begin{algorithm}[!t]
\caption{Cap-Aware Alternating Subspace Recovery from Full Normalized Scores}\label{alg:alt-full}
\small
\begin{algorithmic}[1]
\Require Full log probabilities \(\{\bm\ell_x\}_{x=1}^n\subset\R^V\), cap \(c>0\), rank \(d\), rounds \(K\), search interval \(\mathcal{I}_x\) partitioned by multi-start grid \(\mathcal{G}_x\).
\Ensure Estimated centered output representative \(\widehat{\mathbf{W}}\in\R^{V\times d}\) spanning \(\widehat{\mathcal{S}}\).
\State Initialize \(\mathbf{U}^{(0)}\in\R^{V\times d}\) as the leading \(d\) left singular vectors of \([\Pmat\bm\ell_1,\ldots,\Pmat\bm\ell_n]\).
\For{\(k=1,\ldots,K\)}
  \State Set orthogonal projector \(\mathbf{Q}_\perp \gets \mathbf{I}_V-\mathbf{U}^{(k-1)}(\mathbf{U}^{(k-1)})^{\mathsf{T}}\).
  \For{\(x=1,\ldots,n\)}
    \State \(\hat{c}_x \gets \text{multi-start numerical }\arg\min_{c_x\in\mathcal{I}_x}\bigl\|\mathbf{Q}_\perp\Pmat\,g_c^{-1}(\bm\ell_x+c_x\one)\bigr\|_2^2\)
    \Comment{Bounded 1D opt.\ over \(\mathcal{G}_x\) with safe \((-1,1)\) clipping of \((\bm\ell_x+c_x\one)/c\)}
    \State \(\hat{\mathbf{z}}_x \gets g_c^{-1}(\bm\ell_x+\hat{c}_x\one)\)
  \EndFor
  \State Compute thin SVD \([\Pmat\hat{\mathbf{z}}_1,\ldots,\Pmat\hat{\mathbf{z}}_n]=\mathbf{U}\bm\Sigma\mathbf{V}^{\mathsf{T}}\); set \(\mathbf{U}^{(k)}\gets\mathbf{U}_{:,1:d}\), \(\widehat{\mathbf{W}}\gets\mathbf{U}_{:,1:d}\bm\Sigma_{1:d,1:d}\).
\EndFor
\State \Return \(\widehat{\mathbf{W}}\)
\end{algorithmic}
\end{algorithm}

\begin{figure}[!t]
\centering
\begin{tikzpicture}
\begin{axis}[
 width=.93\linewidth,height=5.35cm,
 xlabel={Completed refinement rounds},ylabel={Alignment residual \(\times 10^3\)},
 xmin=.7,xmax=12.3,ymin=3.3,ymax=10,xtick={1,2,4,6,8,10,12},
 ytick={4,6,8,10},axis lines=left,tick align=outside,
 axis line style={black!65},ymajorgrids,grid style={gray!22},
 ticklabel style={font=\footnotesize},label style={font=\small},
 legend style={at={(.98,.98)},anchor=north east,draw=none,fill=none,
 font=\footnotesize},legend columns=2,legend cell align=left]
\addplot+[color=teal!80!black,mark=o,mark size=1.65pt,thick] table[x=round,y expr=1000*\thisrow{s13},col sep=comma]{score_history.csv};
\addlegendentry{Seed 13}
\addplot+[color=black!85,mark=triangle*,mark size=1.7pt,dashed] table[x=round,y expr=1000*\thisrow{s23},col sep=comma]{score_history.csv};
\addlegendentry{Seed 23}
\addplot+[color=blue!65!black,mark=+,mark size=2.4pt,densely dotted,thick] table[x=round,y expr=1000*\thisrow{s43},col sep=comma]{score_history.csv};
\addlegendentry{Seed 43}
\addplot+[color=brown!85!black,mark=square,mark size=1.55pt,dashdotted] table[x=round,y expr=1000*\thisrow{s63},col sep=comma]{score_history.csv};
\addlegendentry{Seed 63}
\end{axis}
\end{tikzpicture}
\caption{Full log-probability recovery trajectories on four width-128 Gemma~2-style initializations under the fixed 12-round alternating budget. Each curve tracks \(e_{\mathrm{align}}\) across refinement rounds on identical fitting prefixes; direct linear fits (omitted from this scale) lie between \(0.0208\) and \(0.0214\). All four seeds flatten at nonzero estimator residuals within this fixed configuration.}
\label{fig:plateau}
\end{figure}
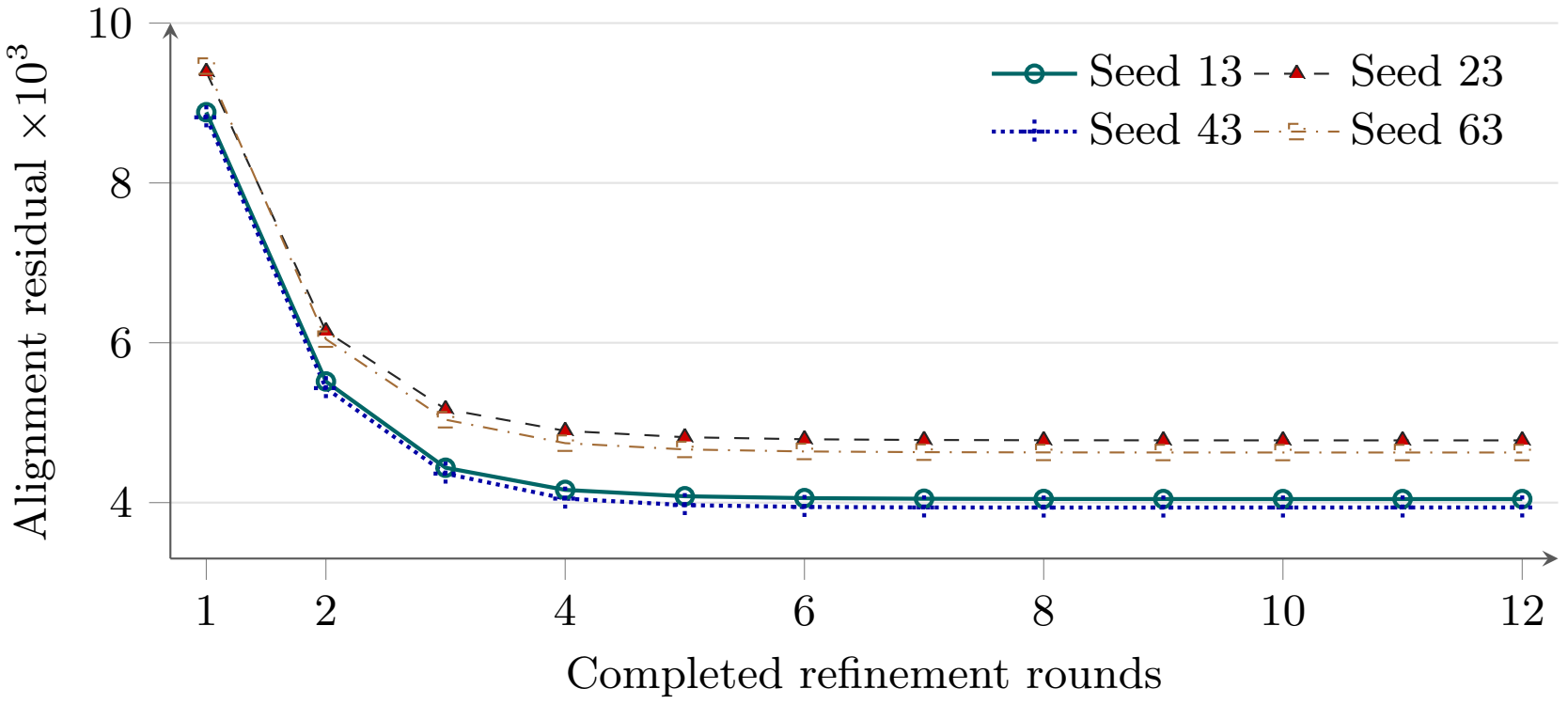

\paragraph{Empirical comparison across four width-128 Gemma~2-style instances.}
We evaluate full absolute capped logits (8 decimals), full log probabilities (8 decimals), and full FP64 probabilities on four independently initialized width-128 Gemma~2-style GeGLU models (\(L=6, V=512, c=30\), 288 fitting and 48 held-out prefixes). Because all three formats share the exact same weights and prefixes within each seed, this paired setup directly compares the three observation-and-estimation protocols:
\begin{itemize}
  \item \emph{Absolute capped logits:} Pointwise \(\arctanh\) inversion followed by centered SVD achieves \(e_{\mathrm{align}}\in[5.92,5.96]\times10^{-10}\) and \(e_{\mathrm{test}}\in[7.88,8.09]\times10^{-10}\) across all four seeds—matching the uncapped Gemma~1 baseline. This tightness aligns with the pointwise bound of Proposition~\ref{prop:softcap-full}(a) (alongside well-conditioned fitting spectra): across all four random seeds, \(0\%\) of unbiased raw logits exceed \(c=30\) (\(\max|\mathbf{z}|\in[24.19,26.39]\)), giving a mild worst-case scalar conditioning factor \(\cosh^2(26.39/30)\approx 2.00\) (whereas strongly saturated production regimes such as \(|z|=90\) incur \(\cosh^2(3)\approx 101\) amplification and potential BF16 endpoint clipping).
  \item \emph{Direct linear fit on normalized scores:} Treating \(\Pmat\bm\ell_x\) directly as raw logits degrades residuals by over seven orders of magnitude to \(e_{\mathrm{align}}\in[2.08,2.14]\times10^{-2}\) and \(e_{\mathrm{test}}\in[2.75,2.90]\times10^{-2}\).
  \item \emph{Cap-aware alternating refinement (Algorithm~\ref{alg:alt-full}):} Running the archived 12-round, 13-start configuration reduces alignment residuals across all four seeds to \(e_{\mathrm{align}}\in[3.94,4.78]\times10^{-3}\) and \(e_{\mathrm{test}}\in[5.11,6.61]\times10^{-3}\) (Fig.~\ref{fig:plateau}), with full FP64 probabilities producing virtually identical trajectories (maximum final discrepancy \(\le 6.31\times10^{-12}\), within the \(10^{-11}\) scalar solver tolerance across environments).
\end{itemize}
Two diagnostic findings clarify the security interpretation of this plateau. First, on the smaller \(d=32, V=128\) GeGLU instance (seed~13, 256 prefixes), the same alternating algorithm reached \(4.63\times10^{-9}\) (absolute capped: \(6.30\times10^{-10}\)), confirming that normalized soft-capped scores do not impose a universal precision floor across all scales. Second, the archived \(d=128\) solver used a fixed scalar search window \(\mathcal{I}_x=[-17.5,17.5]\) inherited from \(d=32\) (where all 256 true log-normalizers lie in \([5.49,6.90]\)) rather than each prefix's exact feasible domain \((-c-\min_i\ell_{x,i},\,c-\max_i\ell_{x,i})\). Across all four \(d=128\) seeds, \(88\text{--}103\) of the \(288\) fitting prefixes (\(30.6\%\text{--}35.8\%\)) have true log-normalizers in \((17.5,21.19]\) strictly outside \([-17.5,17.5]\); on seed~13, switching to a revised per-prefix feasible-interval configuration (8 sub-intervals over the exact feasible interval with scalar tolerance \(10^{-10}\)) reduced the 12-round alignment residual by over \(100\times\) from \(4.04\times10^{-3}\) to \(3.95\times10^{-5}\) with continuing decay through round~12. Because zero-bias full log probabilities already expose every capped difference \(\ell_i-\ell_r=u_i-u_r\) in a single query per prefix, the archived \(4\times10^{-3}\) plateau reflects that specific fixed-box configuration on these instances rather than a proved precision lower bound (while formal global uniqueness of \(\mathcal{S}\) from normalized capped scores over the full model class remains open).

\subsection{Restricted Returns and Bias-Placement Asymmetry}\label{sec:shared-restricted}

Commercial APIs rarely expose full \(V\)-dimensional score vectors; instead, they typically return Top-\(k\) log probabilities (e.g., \(k=5\)) or a single deterministic greedy (\(\arg\max\)) winning token ID (stochastic sampling defines a separate noisy regime), sometimes alongside per-token \texttt{logit\_bias} controls~\cite{carlini2024}. On Gemma~2, adding a caller-chosen bias \(\mathbf{b}\) before versus after \(g_c\) (Eq.~\eqref{eq:bias-placement}) induces fundamentally different extraction mechanisms. Theorem~\ref{thm:restricted-bias} proves the exact identifiability properties of all four restricted protocols.

\begin{theorem}[Threshold Reduction, Three-Bias Uniqueness, and Latent-Reference Coupling]\label{thm:restricted-bias}
Fix a prefix \(x\) with raw logits \(\mathbf{z}\in\R^V\), capped logits \(\mathbf{u}=g_c(\mathbf{z})\) (\(c>0\)), and an idealized deterministic exact-arithmetic oracle with continuous per-token bias control (breaking exact ties by smaller token ID). Let \(r=\arg\max_j z_j=\arg\max_j u_j\) be the unique unbiased Top-1 winner.
\begin{enumerate}
  \item[\textnormal{(a)}] \emph{Pre-cap Top-1 winning-threshold reduction:} Under \(\mathbf{s}_{\mathrm{pre}}(x,\mathbf{b})=g_c(\mathbf{z}+\mathbf{b})\), applying scalar bias \(b\ge 0\) solely to token \(i\neq r\) causes token \(i\) to strictly beat token \(r\) if and only if \(b > b_i^\star := z_r - z_i\) (while \(b < b_i^\star\) guarantees \(r\) strictly beats \(i\), and exact-tie selection at \(b=b_i^\star\) follows the tie-breaking rule). Hence \(q\) steps of binary search on \([0,B]\) (with \(B\ge z_r-\min_j z_j\)) localize each \(b_i^\star\) to an interval of width \(B/2^q\), yielding midpoint error at most \(B/2^{q+1}\) for every relative raw logit \(z_i-z_r=-b_i^\star\) in \(1+(V-1)q\) logical queries per prefix, independent of \(c\).
  \item[\textnormal{(b)}] \emph{Pre-cap Top-\(k\) two-bias difference ambiguity and three-bias global injectivity:} Under \(\mathbf{s}_{\mathrm{pre}}\), suppose target token \(i\) and an unmodified reference token \(r_i\neq i\) both appear in Top-\(k\) log probabilities at bias levels \(b_0<b_1<b_2\) applied to \(i\), yielding \(\delta_i(b_j)=\ell_i(b_j)-\ell_{r_i}(b_j)=g_c(z_i+b_j)-g_c(z_{r_i})\). Define the response-difference map \(\Delta_{j,0}(z):=g_c(z+b_j)-g_c(z+b_0)\) (\(j\in\{1,2\}\)), whose observed values at \(z=z_i\) are
  \begin{equation}
    \Delta_{j,0}(z_i)=\delta_i(b_j)-\delta_i(b_0),\qquad j\in\{1,2\}.
    \label{eq:three-bias}
  \end{equation}
  Then: (i)~from the single difference statistic \(\Delta_{1,0}(z)\) alone under any two biases \(b_0<b_1\), \(\Delta_{1,0}\) is symmetric about \(m_{01}=-(b_0+b_1)/2\) and every value in \((0,\Delta_{1,0}(m_{01}))\) has exactly two preimages \(z\) and \(2m_{01}-z\); (ii)~under exact observations at any three strictly ordered biases \(b_0<b_1<b_2\), the map \(z\mapsto(\Delta_{1,0}(z),\Delta_{2,0}(z))\) is globally injective on \(\R\), uniquely determining the \emph{absolute} raw logit \(z_i\).
  \item[\textnormal{(c)}] \emph{Post-cap Top-\(k\)/Top-1 observable equivalence:} Under \(\mathbf{s}_{\mathrm{post}}(x,\mathbf{b})=g_c(\mathbf{z})+\mathbf{b}\) in exact arithmetic, both single-bias Top-\(k\) promotion (subtracting the known promotion bias \(b_{\mathrm{p}}\) from \(\ell_i-\ell_r\)) and the exact post-cap Top-1 winning threshold (\(-\tilde{b}_i^\star\), where \(\tilde{b}_i^\star:=u_r-u_i\) is localized to an interval under finite \(q\)) target the identical capped relative score vector \(t_i:=u_i-u_r\le 0\) (\(i=1,\ldots,V\), with \(t_r=0\)). Reconstructing raw relative logits for prefix \(x\) from exact \(t_i\) reduces to selecting one latent scalar reference \(a_x:=u_r\) in the exact open feasible interval
  \begin{equation}
    -c-\min_i t_i < a_x < c
    \label{eq:post-feasible}
  \end{equation}
  via \(z_i-z_r = g_c^{-1}(a_x+t_i)-g_c^{-1}(a_x)\).
\end{enumerate}
\end{theorem}

\begin{proof}
For~(a), with bias \(b\ge 0\) on token \(i\neq r\) and \(0\) elsewhere, token \(i\) has score \(g_c(z_i+b)\), whereas every \(j\neq i\) retains \(g_c(z_j)\le g_c(z_r)\). Since \(g_c\) is strictly increasing, \(g_c(z_i+b)>g_c(z_r)\iff z_i+b>z_r\iff b>z_r-z_i=b_i^\star\), while \(b<b_i^\star\) guarantees token \(r\) strictly beats \(i\). Hence, under deterministic tie-breaking at \(b=b_i^\star\), the Top-1 indicator \(\mathbb{I}[\operatorname{Top\text{-}1}(x,b\mathbf{e}_i)=i]\) is monotone on \([0,B]\) with unique jump point \(b_i^\star\). Standard bisection halves an initial bracket \([0,B]\ni b_i^\star\) to width \(B/2^q\) after \(q\) evaluations while preserving \(b_i^\star\) in the bracket, giving midpoint error \(\le B/2^{q+1}\), with \(1\) zero-bias query to locate \(r\) plus \((V-1)q\) bisection queries.

For~(b), take any \(b_0<b_1\) and set \(m_{01}=-(b_0+b_1)/2\). Since \(g_c\) is strictly increasing, \(\Delta_{1,0}(z)>0\) for all \(z\in\R\). Using \(g_c(-a)=-g_c(a)\) (oddness of \(\tanh\)), evaluating at \(z'=2m_{01}-z=-(b_0+b_1)-z\) gives
\[
  \Delta_{1,0}(z')=g_c(-(z+b_0))-g_c(-(z+b_1))=g_c(z+b_1)-g_c(z+b_0)=\Delta_{1,0}(z).
\]
Differentiating gives \(\Delta_{1,0}'(z)=\sech^2((z+b_1)/c)-\sech^2((z+b_0)/c)\). Because \(\sech^2(u)\) is strictly decreasing in \(|u|\), \(\Delta_{1,0}'(z)>0\iff |z+b_1|<|z+b_0|\iff (z+b_1)^2<(z+b_0)^2\iff 2(b_1-b_0)z<b_0^2-b_1^2\iff z<m_{01}\), and \(\Delta_{1,0}'(z)<0\iff z>m_{01}\). Hence \(\Delta_{1,0}\) is strictly increasing on \((-\infty,m_{01}]\) and strictly decreasing on \([m_{01},\infty)\) with limit \(0\) as \(|z|\to\infty\), establishing that every value in \((0,\Delta_{1,0}(m_{01}))\) has exactly two preimages \(z\) and \(2m_{01}-z\), proving~(i). Now suppose \(b_0<b_1<b_2\) and \(z_1\neq z_2\) satisfy both \(\Delta_{1,0}(z_1)=\Delta_{1,0}(z_2)\) and \(\Delta_{2,0}(z_1)=\Delta_{2,0}(z_2)\). Applying~(i) to \((b_0,b_1)\) yields \(z_1+z_2=-(b_0+b_1)\), while applying~(i) to \((b_0,b_2)\) yields \(z_1+z_2=-(b_0+b_2)\). Subtracting yields \(b_1=b_2\), contradicting \(b_1<b_2\); thus \(z\mapsto(\Delta_{1,0}(z),\Delta_{2,0}(z))\) is globally injective on \(\R\), proving~(ii).

For~(c), under \(\mathbf{s}_{\mathrm{post}}\) with Top-\(k\) promotion bias \(b_{\mathrm{p}}\) on a group excluding \(r\) (keeping \(r\) and the group in Top-\(k\)), softmax cancellation yields \(\ell_i-\ell_r=(u_i+b_{\mathrm{p}})-u_r\), so \(t_i=(\ell_i-\ell_r)-b_{\mathrm{p}}=u_i-u_r\). Under Top-1, biasing \(i\neq r\) by \(b\ge 0\) strictly beats \(r\) iff \(u_i+b>u_r\iff b>\tilde{b}_i^\star:=u_r-u_i=-t_i\), giving the same \(t_i\le 0\) (with \(t_r=0\)). Finally, \(u_i=a_x+t_i\in(-c,c)\) for every \(i\) iff \(-c-t_i<a_x<c-t_i\) for all \(i\), i.e., \(-c-\min_i t_i<a_x<c-\max_i t_i=c\) because \(\max_i t_i=t_r=0\) (and note \(-c-\min_i t_i\ge -c\) since \(\min_i t_i\le 0\)). \qed
\end{proof}

\paragraph{Operational protocols and query budgets.}
Theorem~\ref{thm:restricted-bias} directly dictates the four restricted recovery algorithms (see Fig.~\ref{fig:softcap-geometry}, right, for the three-bias geometry):
\begin{itemize}
  \item \emph{Top-\(k\) pre-cap:} Zero-bias querying identifies \(r_0\) (Top-1) and \(r_1\) (Top-2). Ordinary targets (\(i\neq r_0\)) are promoted in batches of size \(k-1\) against unmodified \(r_0\), while \(r_0\) is queried separately against unmodified \(r_1\), across three bias levels \((b_0,b_1,b_2)\). Because \(r_0\) strictly exceeds all other unboosted tokens, boosting at most \(k-1\) targets can demote \(r_0\) to at worst rank \(k\)—guaranteeing by the pigeonhole principle that \(r_0\) remains inside Top-\(k\) whenever \(b_0\) raises the promoted batch above \(r_1\). Fitting Eq.~\eqref{eq:three-bias} recovers raw logits \(\hat{\mathbf{z}}_x\) directly using \(N=n\bigl(1+3(\lceil(V-1)/(k-1)\rceil+1)\bigr)\) logical queries.
  \item \emph{Top-1 pre-cap:} Finite-query bisection over \([0,B]\) recovers \(z_i-z_r\) to midpoint error \(\le B/2^{q+1}\) in \(N=n\bigl(1+(V-1)q\bigr)\) logical queries, followed by centered SVD.
  \item \emph{Top-\(k\) / Top-1 post-cap:} Top-\(k\) collects \(t_i\) in a single promotion pass requiring \(N=n\bigl(1+\lceil(V-1)/(k-1)\rceil\bigr)\) queries (one-third of Top-\(k\) pre-cap), while Top-1 collects \(t_i\) via bisection. Both then run identical alternating latent-reference refinement (16 rounds, 9 starts) over the \emph{exact} feasible interval Eq.~\eqref{eq:post-feasible} (initializing \(a_x\) at \(0\) projected into feasibility, with zero ground-truth access) to recover \(\widehat{\mathcal{S}}\).
\end{itemize}

\begin{table}[!t]
\centering\small
\setlength{\tabcolsep}{4.8pt}
\caption{Gemma~2-style restricted-output recovery across four weight seeds per scale (\(d=32\): \(V=128,n=80\), pre-cap biases \((16,24,32)\), post-cap bias \(20\), Top-1 \(B=20,q=28\) [midpoint bound \(3.73\times10^{-8}\), interval width \(7.45\times10^{-8}\)]; \(d=128\): \(V=512,n=288\), pre-cap biases \((32,40,48)\), post-cap bias \(60\), Top-1 \(B=64,q=30\) [midpoint bound \(2.98\times10^{-8}\), interval width \(5.96\times10^{-8}\)]; both scales use 16 post-cap refinement rounds). All protocols recorded zero coverage failures and observed spectral gaps matching the configured width \(\hat{d}=d\).}
\label{tab:restricted}
\begin{tabular}{@{}rllccr@{}}
\toprule
\(d\) & Return & Bias & \(e_{\mathrm{align}}\) (min--max) & Max.\ \(e_{\mathrm{test}}\) & Queries\\
\midrule
32 & Top-5 logp & Pre-cap  & \((6.17\text{--}6.45)\times10^{-9}\) & \(8.54\times10^{-9}\) & \(8{,}000\)\\
32 & Top-5 logp & Post-cap & \(4.00\times10^{-7}\text{--}2.40\times10^{-6}\) & \(2.94\times10^{-6}\) & \(2{,}640\)\\
32 & Top-1 ID   & Pre-cap  & \((8.29\text{--}8.52)\times10^{-9}\) & \(1.16\times10^{-8}\) & \(284{,}560\)\\
32 & Top-1 ID   & Post-cap & \(4.00\times10^{-7}\text{--}2.40\times10^{-6}\) & \(2.94\times10^{-6}\) & \(284{,}560\)\\
\addlinespace
128 & Top-5 logp & Pre-cap  & \((5.43\text{--}5.51)\times10^{-9}\) & \(7.39\times10^{-9}\) & \(111{,}744\)\\
128 & Top-5 logp & Post-cap & \((1.97\text{--}5.52)\times10^{-5}\) & \(6.71\times10^{-5}\) & \(37{,}152\)\\
128 & Top-1 ID   & Pre-cap  & \((3.49\text{--}3.50)\times10^{-9}\) & \(4.74\times10^{-9}\) & \(4{,}415{,}328\)\\
128 & Top-1 ID   & Post-cap & \((1.97\text{--}5.52)\times10^{-5}\) & \(6.71\times10^{-5}\) & \(4{,}415{,}328\)\\
\bottomrule
\end{tabular}
\end{table}

\paragraph{Empirical findings and risk implications.}
Table~\ref{tab:restricted} aligns with the qualitative regimes characterized by Theorem~\ref{thm:restricted-bias} across all eight Gemma~2-style models (32 paired measurements):
\begin{enumerate}
  \item \emph{Bias placement outweighs output length across all tested pairs:} In every paired comparison (matching scale, seed, and return field), the pre-cap protocol achieves subspace-alignment residuals in the \(10^{-9}\) range—\(47\text{--}15{,}840\times\) tighter than the tested 16-round post-cap estimator (\(47\text{--}390\times\) at \(d=32\); \(3{,}608\text{--}15{,}840\times\) at \(d=128\))—reflecting observation-stage access to raw scores (via three-bias difference inversion for Top-5, and strict monotonicity preserving raw ordering without numerical \(\arctanh\) inversion for Top-1), while noting that the paired protocols also employ different estimators and query budgets. Across scales, \(d=128\) Top-1 pre-cap (\(3.49\text{--}3.50\times10^{-9}\)) slightly outperforms \(d=32\) (\(8.29\text{--}8.52\times10^{-9}\)) under combined changes in bisection midpoint bound (\(2.98\times10^{-8}\) vs.\ \(3.73\times10^{-8}\)) and prompt sample size (\(n=288\) vs.\ \(80\)).
  \item \emph{Top-5 and Top-1 post-cap yield closely matched residuals:} Consistent with Theorem~\ref{thm:restricted-bias}(c), Top-5 post-cap and Top-1 post-cap attain nearly identical alignment and held-out residuals at round~16 at both scales (e.g., \(3.996\times10^{-7}\) vs.\ \(3.995\times10^{-7}\) on \(d=32\) seed~13), even though Top-1 requires over \(100\times\) more logical queries (\(4.42\times10^6\) vs.\ \(3.72\times10^4\) at \(d=128\)), and at \(d=128\) both were still decreasing at round~16.
  \item \emph{Relation to zero-bias full log probabilities:} Under our same-request preorder, bias-enabled endpoints are incomparable with zero-bias full log probabilities because \(\mathcal{U}_{\mathrm{bias}}\not\subseteq\mathcal{U}_{\mathrm{fixed}}\); at the request-transformation level, however, exact zero-bias full log probabilities already expose \(t_i=\ell_i-\ell_r=u_i-u_r\) (and simulate post-cap biased distributions via \(\operatorname{softmax}(\bm\ell+\mathbf{b})\)), whereas pre-cap bias genuinely probes inside \(g_c\) (analyzed in Section~\ref{sec:interface-order}).
\end{enumerate}
Width-32 runs executed individual scalar responses, while width-128 runs used an exact batched simulator verified against scalar Top-1 spot checks on two fitting and two held-out prefixes per seed.

\subsection{Cross-Family Head Transfer and Conditional Quantization Snapping}\label{sec:shared-family}

Table~\ref{tab:family-head} evaluates output-head subspace recovery across the remaining Gemma-style architectural prototypes, isolating whether internal sequence-body changes (QK-norm, nested widths, sparse expert routing, linear recurrence, bidirectional prefixes, or masked diffusion updates) alter head-space leakage under the specified readout configurations.

\begin{table}[!t]
\centering\small
\renewcommand{\arraystretch}{1.12}
\caption{Shared output-head alignment across additional Gemma-style prototypes (matched GeGLU runs for FFN-bearing models; standalone RG-LRU for the recurrent unit). Gemma~3n-style, Gemma~4~MoE-style, and RecurrentGemma-style prototypes use \emph{uncapped} readouts (\texttt{final\_cap=None}) to isolate the sequence body under a linear head; official capped reference configs (\(c=30\)) additionally invoke Sections~\ref{sec:shared-gemma2}--\ref{sec:shared-restricted}. Centered denotes \(\col(\Pmat\E)\); uncentered denotes \(\col(\E)\).}
\label{tab:family-head}
\begin{tabularx}{\linewidth}{@{}L{2.85cm}Y L{1.58cm}r@{}}
\toprule
Prototype & Observation interface & Target & \(e_{\mathrm{align}}\)\\
\midrule
Gemma~3 (\(6/32\)) & Full-vocab.\ 8-dec.\ log probs.\ (uncapped) & Centered & \(5.93\times10^{-10}\)\\
Gemma~3n (\(1/32\)) & Single wide config., full-vocab.\ 8-dec.\ log probs.\ (uncapped) & Centered & \(5.91\times10^{-10}\)\\
Gemma~4 MoE (\(2/16\)) & Discrete text, full-vocab.\ 8-dec.\ log probs.\ (uncapped) & Centered & \(6.16\times10^{-10}\)\\
RecurrentGemma (\(d=16\)) & Full-vocab.\ 8-dec.\ absolute raw logits (uncapped) & Uncentered & \(5.41\times10^{-10}\)\\
PaliGemma~2-style (\(4/32\)) & Full 8-dec.\ capped logits (2-pos.\ bidir.\ text prefix) & Centered & \(6.33\times10^{-10}\)\\
DiffusionGemma-style (\(2/32\)) & Synthetic mask schedule (8 steps \(\times\) 12 pos., 2 calls) & Centered & \(5.45\times10^{-10}\)\\
DiffusionGemma-style (\(2/32\)) & Last position only, 64-call tested budget & Centered & \(8.81\times10^{-10}\)\\
\bottomrule
\end{tabularx}
\end{table}

Three architectural observations follow from Table~\ref{tab:family-head}. First, our Gemma~3-, Gemma~3n-, and Gemma~4~MoE-style prototypes use \emph{uncapped} readouts (\texttt{final\_cap=None}), indicating that QK-normalization, width nesting, and sparse routing do not by themselves suppress linear head recovery from single-model full-vocabulary log probabilities (even though tested discrete perturbations do not recover sparse expert-routing hyperplanes in Gemma~4~MoE; Section~\ref{sec:discrete-limits}); official capped checkpoints for Gemma~3n, Gemma~4~MoE, and RecurrentGemma (\(c=30\)) additionally require soft-cap handling as in Sections~\ref{sec:shared-gemma2}--\ref{sec:shared-restricted}. Second, in our PaliGemma~2-style text-only prototype~\cite{paligemma2}, applying a 2-position bidirectional prefix mask alters internal self-attention while leaving the final soft-capped readout \(\mathbf{u}=g_c(\E\mathbf{h})\) unchanged, so Gemma~2's pointwise \(\arctanh\) inversion transfers verbatim (\(6.33\times10^{-10}\)). Third, in our reduced dense masked-diffusion prototype (inspired by DiffusionGemma~\cite{diffusion}), returning all 12 positions across an 8-step synthetic mask schedule delivers \(192\) correlated score vectors in two API calls (\(5.45\times10^{-10}\)), whereas last-position queries reach \(8.81\times10^{-10}\) at the 64-call tested budget (the smallest tested budget above the script's \(n>d\) rank-margin threshold; algebraically, 32 linearly independent vectors already suffice under single vocabulary centering). Note also that RecurrentGemma (Table~\ref{tab:family-head}) and the 4-bit quantization snapping diagnostic below assume uncapped \emph{absolute raw logits} (exposing uncentered \(\col(\E)\)), which is strictly stronger than shift-invariant log-probability APIs.

\paragraph{Uniform 4-bit quantized embeddings: exact entry snapping is conditional.}
Motivated by Gemma~4~E-style int4 quantization-aware training (QAT) models, a natural security question is whether discrete weight lattices amplify subspace recovery into \emph{exact entrywise extraction}. Suppose a matrix entry lies on a uniform grid \(w\in\Delta\mathbb{Z}\) (\(\Delta>0\)). Whenever an estimate \(\widehat{w}\) in the \emph{true coordinate system} satisfies \(|\widehat{w}-w|<\Delta/2\), rounding to the nearest grid point recovers \(w\) with zero error. On our \(128\times 32\) synthetically quantized uniform 4-bit tied embedding grid (\(\Delta\approx 0.129\), created by rounding random weights without a QAT training loop), even 2-decimal absolute raw logits achieved a maximum pre-rounding error of \(8.22\times10^{-4}\ll\Delta/2\) in the GeGLU run, matching every entry (\(100\%\)) across 2- through 5-decimal precision. Crucially, however, this diagnostic used ground-truth weights to fix the basis alignment \(\mathbf{G}\) and grid spacing \(\Delta\) \emph{before} snapping. Under transcript-only access, an unknown basis change \(\mathbf{G}\) (or even the residual orthogonal rotation \(\mathbf{Q}\in O(d)\) left after Proposition~\ref{prop:linear-gauge}(b)) rotates lattice points off the coordinate grid. Thus, exact entrywise recovery is established only as a \emph{truth-assisted diagnostic} proving that observation noise alone is far below the quantization step; blind lattice recovery in unknown coordinates remains open.

\subsection{Real Pretrained Checkpoint Validation: Gemma~3~270M}\label{sec:shared-real}

To test whether our reduced-scale Class~A findings persist under real trained weight anisotropy, large vocabularies, and strongly non-uniform final RMSNorm gains, we evaluate full-output subspace recovery on the official open-weight \texttt{google/gemma-3-270m} BF16 checkpoint~\cite{gemma3report,gemma3_270m} (\(268{,}098{,}176\) parameters, \(L=18\) layers with 5:1 local/global attention, \(d=640\), \(V=262{,}144\), QK-normalization, tied embedding table with no independent \texttt{lm\_head.weight}, and final soft-capping disabled). Following Hugging Face \texttt{transformers} v4.55.0 reference semantics~\cite{hf_gemma3_v455}, we run a deterministic FP64 forward pass over the authentic BF16 checkpoint tensors (with BF16 embedding scale \(\mathrm{bf16}(\sqrt{640})=25.25\) and \(1+\mathbf{w}\) RMSNorm gains) on \(n=768\) training and \(n_{\mathrm{test}}=128\) disjoint held-out discrete prefixes of length \(T=8\) (\texttt{BOS} plus seven uniform random token IDs). To avoid materializing a \(V\times V\) projection matrix (\(\approx 512\text{ GiB}\)), recovery forms the \(768\times 768\) centered query Gram matrix, extracts the top \(d=640\) eigenvectors, and reconstructs the \(262{,}144\times 640\) right basis in vocabulary blocks; ground-truth weights are loaded only post-hoc for alignment scoring. All three archived FP64 modes share one forward pass and complete end-to-end in \(255\text{ s}\) on CPU. In addition to the archived double-centered FP64 runs, we perform a reproducible output-precision ablation on the same saved raw score matrix (using single vocabulary-mean centering per Proposition~\ref{prop:linear-gauge}(a)) covering 8-decimal log probabilities (matching Table~\ref{tab:family-head}), FP32 log probabilities, BF16 log probabilities, and BF16 raw logits. Table~\ref{tab:gemma3-real} reports all seven settings under exact Eqs.~\eqref{eq:alignment}--\eqref{eq:heldout} metrics.

\begin{table}[!t]
\centering\footnotesize
\renewcommand{\arraystretch}{1.12}
\setlength{\tabcolsep}{2.8pt}
\caption{Full-output Class~A recovery on the real pretrained \texttt{google/gemma-3-270m} checkpoint (\(L=18,d=640,V=262{,}144\), \(n=768\) training / \(128\) held-out discrete prefixes, \(T=8\)). Top block: archived double-centered FP64 runs (double-centered held-out residuals \(5.55\text{--}5.87\times10^{-15}\); \(e_{\mathrm{align}}\) aligns weighted \(\widehat{\mathbf{U}}\bm\Sigma\) to \(\Pmat\E_{\mathrm{eff}}\) via 4,096-row blocked normal equations, while unblocked direct-matmul normal equations show \(10^{-12}\text{--}10^{-11}\) summation drift near the FP64 floor; \(e_{\mathrm{test}}\) uses exact Eq.~\eqref{eq:heldout} single centering). Bottom block: single-centered final-output precision ablation on identical raw scores with rank fixed at \(d=640\) for \(e_{\mathrm{align}}, e_{\mathrm{test}}\), and Energy. Gap reports \(\sigma_{640}/\sigma_{641}\); \(\hat{d}\) is the blind maximum-ratio width estimate over the positive spectrum (\(\dagger\) denotes blind width failure); Energy reports held-out squared centered score energy captured on the 128 held-out prefixes (\(1-e_{\mathrm{test}}^2\), Eq.~\eqref{eq:energy-interpretation}).}
\label{tab:gemma3-real}
\begin{tabular}{@{}lccccc@{}}
\toprule
Output format & \(\hat{d}\) & Gap & \(e_{\mathrm{align}}\) & \(e_{\mathrm{test}}\) & Energy\\
\midrule
\multicolumn{6}{@{}l}{\textit{Archived deterministic FP64 oracle (double-centered Gram)}}\\
Raw logits (FP64) & 640 & \(1.97\times10^{5}\) & \(2.71\times10^{-14}\) & \(2.55\times10^{-14}\) & \(>99.9999\%\)\\
Log probs.\ (FP64) & 640 & \(1.84\times10^{5}\) & \(2.83\times10^{-14}\) & \(2.50\times10^{-14}\) & \(>99.9999\%\)\\
Probs.\ (FP64, 0 underflow) & 640 & \(1.84\times10^{5}\) & \(2.83\times10^{-14}\) & \(2.50\times10^{-14}\) & \(>99.9999\%\)\\
\midrule
\multicolumn{6}{@{}l}{\textit{Output-precision ablation (single vocab-centered Gram, Prop.~\ref{prop:linear-gauge}(a))}}\\
Log probs.\ (8-dec.) & 640 & \(1.72\times10^{5}\) & \(7.86\times10^{-10}\) & \(2.33\times10^{-9}\) & \(>99.9999\%\)\\
Log probs.\ (FP32) & 640 & \(1.16\times10^{5}\) & \(1.30\times10^{-7}\) & \(3.70\times10^{-7}\) & \(>99.9999\%\)\\
Log probs.\ (BF16) & 640 & \(2.39\) & \(8.53\times10^{-3}\) & \(2.37\times10^{-2}\) & \(99.94\%\)\\
Raw logits (BF16) & 2\(^{\dagger}\) & \(1.05\) & \(1.73\times10^{-2}\) & \(4.16\times10^{-2}\) & \(99.83\%\)\\
\bottomrule
\end{tabular}
\end{table}

Three empirical findings connect Table~\ref{tab:gemma3-real} directly to our theoretical analysis and API-hardening guidance:
\begin{enumerate}
  \item \emph{Empirical verification of Proposition~\ref{prop:linear-gauge}(a) and real-checkpoint grounding of Remark~\ref{rem:rms-nonuniform}:} In the real checkpoint, the effective final RMSNorm gains \(\gamma_j = 1 + w_j\) span three orders of magnitude—\(\gamma_j\in[0.1875, 301.0]\) (median \(9.28\), \(1{,}605\times\) max/min ratio, zero vanishing coordinates)—amplifying the readout condition number from \(\kappa(\Pmat\E)=57.9\) to \(\kappa(\Pmat\E_{\mathrm{eff}})=470.0\). Yet without any access to \(\bm\gamma\), the black-box FP64 log-probability basis matches the \emph{plain} centered embedding subspace \(\col(\Pmat\E)\) to exact reverse projection residual \(2.39\times10^{-14}\) and RMS principal-angle sine \(2.20\times10^{-12}\) across all \(640\) dimensions. Conversely, the \(1{,}605\times\) trained gain spread empirically grounds Remark~\ref{rem:rms-nonuniform}'s non-uniform-gain premise in a real checkpoint: quadratic gauge fixing (Proposition~\ref{prop:linear-gauge}(b)) was not executed here—it would require at least \(n\ge d(d+1)/2=205{,}120\) queries—and would constrain \(\Pmat\E_{\mathrm{eff}}\) (or \(\E_{\mathrm{eff}}\)) rather than raw \(\E\).
  \item \emph{8-decimal and FP32 outputs remain strongly vulnerable:} Under the exact 8-decimal log-probability interface of Table~\ref{tab:family-head}, blind width identification succeeds reliably (\(\hat{d}=640\), gap \(1.72\times10^{5}\)) with \(e_{\mathrm{align}}=7.86\times10^{-10}\) (identical against both \(\Pmat\E\) and \(\Pmat\E_{\mathrm{eff}}\)) and \(e_{\mathrm{test}}=2.33\times10^{-9}\). Even standard FP32 log probabilities expose the exact hidden width (\(\hat{d}=640\), gap \(1.16\times10^{5}\)) and recover \(\mathcal{S}\) to \(e_{\mathrm{align}}=1.30\times10^{-7}\) and \(e_{\mathrm{test}}=3.70\times10^{-7}\).
  \item \emph{BF16 output rounding creates a format- and dynamic-range-dependent noise floor:} With 7 explicit mantissa bits, BF16 quantization raises the discarded singular-value floor enough to collide with the trained tail spectrum (\(\sigma_{640}\approx 37.6\)), affecting raw logits and log probabilities differently. Raw logits carry a large negative offset (reaching \(-218\), where BF16 spacing is \(2^{7-7}=1.0\) on \([128,256)\)), generating a noise floor of \(\sigma_{641}=46.0\) that causes the blind max-ratio heuristic to fail (\(\sigma_{640}/\sigma_{641}=1.05\), \(\hat{d}=2\)) and raises fixed-rank (\(d=640\)) \(e_{\mathrm{test}}\) to \(4.16\times10^{-2}\). Softmax log probabilities shift peaks toward \(0\) (spanning \([-80,0]\), where BF16 spacing is at most \(0.5\)), reducing the noise floor to \(17.0\) so the blind heuristic still selects \(\hat{d}=640\) (\(\sigma_{640}/\sigma_{641}=2.39\), fixed-rank \(e_{\mathrm{test}}=2.37\times10^{-2}\)). By Eq.~\eqref{eq:energy-interpretation}, when width \(d=640\) is known, these BF16 subspaces still capture \(99.83\%\) (raw logits) and \(99.94\%\) (log probabilities) of the centered raw-score energy across the 128 held-out prefixes while blurring tail directions (and without implying a universal defense across all BF16 estimators or prompt sets).
\end{enumerate}

Four explicit caveats bound this real-checkpoint experiment: (i)~while weights come directly from the official BF16 checkpoint, forward arithmetic runs in deterministic FP64 via a standalone NumPy implementation of \texttt{transformers} v4.55.0 (verified by internal head-loop, causal-prefix, and dot-product self-tests rather than a live PyTorch runtime cross-check), so end-to-end BF16 internal activation rounding is not modeled; (ii)~uniform random token prefixes (\(T=8 < 512\)) excite all \(640\) hidden dimensions effectively and keep \(\min p=9.72\times10^{-36}\) above FP32 underflow, whereas natural-language prompts may yield sharper tails and probability underflow; (iii)~the archived spectral gap of \(1.84\text{--}1.97\times10^5\) reflects Gram-matrix squaring noise (\(\sqrt{\varepsilon_{\mathrm{mach}}\sigma_1^2}\approx 10^{-4}\)) rather than model residual; and (iv)~because Gemma~3 omits final soft-capping, real-checkpoint validation of strongly saturated Gemma~2 soft caps remains open (Section~\ref{sec:limitations}).

\FloatBarrier
\section{Beyond the Head Under Discrete Inputs: Internal Leakage and Operational Limits}
\label{sec:internal}

While Section~\ref{sec:shared} showed that the tied vocabulary head is exposed across all nine Gemma-style prototypes (and the real Gemma~3~270M checkpoint), deeper internal parameters do not leak uniformly under discrete-only queries. In our standard dense Transformer prototypes (Gemma~1, Gemma~2, Gemma~3, PaliGemma~2-style, and our reduced dense masked-diffusion prototype—noting that official DiffusionGemma uses a Gemma~4 MoE encoder--decoder~\cite{diffusion}), single-model discrete prompts pass through multiple nonlinear attention and GeGLU blocks before reaching the readout, offering no simple last-layer differential handle under the single-model discrete queries studied here (in contrast to continuous post-embedding probes~\cite{lin2026}). Answering \textbf{RQ2}, this section focuses on the two architectures where Regime~II permissions introduce an explicit internal structural handle—\emph{paired multi-configuration differential probing} in uncapped nested MatFormer prototypes (Section~\ref{sec:nestedchannels}) and \emph{multi-context temporal probing} in standalone uncapped gated linear recurrences (Section~\ref{sec:recurrentasset})—before synthesizing three empirical and structural limits of our tested discrete-token estimators (Section~\ref{sec:discrete-limits}).

\subsection{Gemma~3n: Nested Feed-Forward Channels and Multilayer Masking}
\label{sec:nestedchannels}

MatFormer organizes feed-forward channels hierarchically so that a smaller sub-model reuses a strict prefix of the wider model's channels~\cite{matformer}, a design adopted in Gemma~3n alongside per-layer embeddings (PLE)~\cite{gemma3n}. From a confidentiality perspective, elastic serving introduces a Regime~II access condition: a caller can submit the \emph{same} discrete prefix \(x\) to both the wide and narrow weight-sharing configurations and observe complete log probabilities from each. In our uncapped Gemma~3n-style prototype (\texttt{final\_cap=None}, without post-FFN normalization, and using additive token-indexed PLE), residual width is fixed at \(d=32\) (\(V=128\)) while the FFN intermediate width switches between \(m_{\mathrm{S}}=32\) and \(m_{\mathrm{B}}=40\), isolating \(m_{\mathrm{out}}=8\) outer channels. Crucially, in this prototype at depth \(L=1\), both configurations share the exact same token embeddings, attention block, inner \(m_{\mathrm{S}}\) FFN channels, and additive token-indexed PLE vectors on prefix \(x\); subtracting the pre-final-RMSNorm residuals therefore cancels PLE and all shared components identically, isolating the outer \(m_{\mathrm{out}}\) channels once Final-RMSNorm rescaling is accounted for (note that reference Gemma~3n text configurations~\cite{gemma3n} additionally apply hidden-state-gated PLE, post-FFN normalization, and a final soft cap \(c=30\), so residual cancellation in official checkpoints requires separate verification).

Let \(\mathbf{D}\in\R^{d\times m_{\mathrm{out}}}\) collect the down-projection vectors of the \(m_{\mathrm{out}}\) additional channels in the final layer as columns, and write \(\E_{\mathrm{eff}}=\E\diag(\bm\gamma)\) (equal to \(\E\) under the prototype's unit final gains). The confidential asset of interest is the vocabulary-projected subspace spanned by those outer channels:
\begin{equation}
 \mathcal{S}_{\mathrm{extra}}=\col(\Pmat\E_{\mathrm{eff}}\mathbf{D})
       \ \subseteq\ \col(\Pmat\E_{\mathrm{eff}}),\qquad
 r:=\dim\mathcal{S}_{\mathrm{extra}}\le m_{\mathrm{out}} .
 \label{eq:nestedasset}
\end{equation}
Because any invertible mixing of the \(m_{\mathrm{out}}\) columns preserves \(\mathcal{S}_{\mathrm{extra}}\), this target captures the joint projected readout subspace of the outer block without identifying individual channel weight vectors, input gates, up-projections, or per-layer embeddings.

\begin{proposition}[MatFormer Differential Identity and Conditional \(\beta\)-Elimination]\label{prop:matformer}
Consider an uncapped tied-head model (\(g=\mathrm{id}\)) in which only the final FFN layer changes width between the narrow and wide configurations, so that on prefix \(x\) their pre-final-RMSNorm residuals satisfy \(\mathbf{r}_{\mathrm{wide}}(x)=\mathbf{r}_{\mathrm{narrow}}(x)+\mathbf{D}\mathbf{v}(x)\) with \(\mathbf{v}(x)\in\R^{m_{\mathrm{out}}}\). Let \(\alpha_{\mathrm{B}}(x)=s(\mathbf{r}_{\mathrm{wide}}(x))^{-1}\) and \(\alpha_{\mathrm{S}}(x)=s(\mathbf{r}_{\mathrm{narrow}}(x))^{-1}\) be the inverse RMS factors from Eq.~\eqref{eq:norm}, and define the centered log-probability difference \(\Delta\tilde{\mathbf{z}}(x):=\Pmat\bigl(\bm\ell_{\mathrm{wide}}(x)-\bm\ell_{\mathrm{narrow}}(x)\bigr)\). Then:
\begin{enumerate}
  \item[\textnormal{(a)}] For every prefix \(x\),
  \begin{equation}
  \begin{aligned}
    \Delta\tilde{\mathbf{z}}(x)
    &=\beta(x)\,\Pmat\bm\ell_{\mathrm{narrow}}(x)
      +\alpha_{\mathrm{B}}(x)\,\Pmat\E_{\mathrm{eff}}\mathbf{D}\,\mathbf{v}(x),\\
    \beta(x)
    &:=\frac{\alpha_{\mathrm{B}}(x)-\alpha_{\mathrm{S}}(x)}{\alpha_{\mathrm{S}}(x)}.
  \end{aligned}
    \label{eq:matformer-beta}
  \end{equation}
  \item[\textnormal{(b)}] Let \(\mathbf{U}\in\R^{V\times r}\) (\(r=\dim\mathcal{S}_{\mathrm{extra}}\le m_{\mathrm{out}}\)) be any orthonormal basis of the \emph{true} subspace \(\mathcal{S}_{\mathrm{extra}}\), and define the projected residuals \(\mathbf{q}_{\Delta}(x):=(\mathbf{I}_V-\mathbf{U}\mathbf{U}^{\mathsf{T}})\Delta\tilde{\mathbf{z}}(x)\) and \(\mathbf{q}_{\mathrm{S}}(x):=(\mathbf{I}_V-\mathbf{U}\mathbf{U}^{\mathsf{T}})\Pmat\bm\ell_{\mathrm{narrow}}(x)\). Whenever \(\mathbf{q}_{\mathrm{S}}(x)\neq\mathbf{0}\), the nuisance scalar \(\beta(x)\) is uniquely determined conditional on \(\mathcal{S}_{\mathrm{extra}}\) by
  \begin{equation}
    \beta(x)=\frac{\mathbf{q}_{\Delta}(x)^{\mathsf{T}}\mathbf{q}_{\mathrm{S}}(x)}{\|\mathbf{q}_{\mathrm{S}}(x)\|_2^2}.
    \label{eq:beta-closed}
  \end{equation}
\end{enumerate}
\end{proposition}

\begin{proof}
For~(a), Eqs.~\eqref{eq:norm}--\eqref{eq:distribution} with \(g=\mathrm{id}\) and \(\Pmat\one=\mathbf{0}\) yield \(\Pmat\bm\ell_{\mathrm{narrow}}(x)=\alpha_{\mathrm{S}}(x)\Pmat\E_{\mathrm{eff}}\mathbf{r}_{\mathrm{narrow}}(x)\) and \(\Pmat\bm\ell_{\mathrm{wide}}(x)=\alpha_{\mathrm{B}}(x)\Pmat\E_{\mathrm{eff}}\bigl(\mathbf{r}_{\mathrm{narrow}}(x)+\mathbf{D}\mathbf{v}(x)\bigr)\). Subtracting the former from the latter and substituting \(\alpha_{\mathrm{S}}(x)^{-1}\Pmat\bm\ell_{\mathrm{narrow}}(x)\) for \(\Pmat\E_{\mathrm{eff}}\mathbf{r}_{\mathrm{narrow}}(x)\) gives
\[
  \Delta\tilde{\mathbf{z}}(x)
  =\bigl(\alpha_{\mathrm{B}}(x)-\alpha_{\mathrm{S}}(x)\bigr)\alpha_{\mathrm{S}}(x)^{-1}\Pmat\bm\ell_{\mathrm{narrow}}(x)
    +\alpha_{\mathrm{B}}(x)\Pmat\E_{\mathrm{eff}}\mathbf{D}\,\mathbf{v}(x),
\]
which is Eq.~\eqref{eq:matformer-beta}.

For~(b), because \(\Pmat\E_{\mathrm{eff}}\mathbf{D}\mathbf{v}(x)\in\mathcal{S}_{\mathrm{extra}}=\col(\mathbf{U})\), left-multiplying Eq.~\eqref{eq:matformer-beta} by \((\mathbf{I}_V-\mathbf{U}\mathbf{U}^{\mathsf{T}})\) annihilates the second term, leaving \(\mathbf{q}_{\Delta}(x)=\beta(x)\mathbf{q}_{\mathrm{S}}(x)\). Taking the inner product with \(\mathbf{q}_{\mathrm{S}}(x)\) and dividing by \(\|\mathbf{q}_{\mathrm{S}}(x)\|_2^2>0\) yields Eq.~\eqref{eq:beta-closed}. \qed
\end{proof}

\paragraph{Alternating \(\beta\)-elimination and the multilayer Jacobian obstruction.}
Because the true \(\mathcal{S}_{\mathrm{extra}}\) is initially unknown, our alternating estimator substitutes the current \(m_{\mathrm{out}}\)-dimensional estimate \(\widehat{\mathbf{U}}\) into Eq.~\eqref{eq:beta-closed} to update \(\hat{\beta}(x)\), and re-extracts \(\widehat{\mathbf{U}}\) as the top \(m_{\mathrm{out}}\) left singular vectors of \([\Delta\tilde{\mathbf{z}}(x)-\hat{\beta}(x)\Pmat\bm\ell_{\mathrm{narrow}}(x)]_{x=1}^n\) (note that conditional uniqueness of \(\beta(x)\) given the true \(\mathcal{S}_{\mathrm{extra}}\) does not by itself prove global uniqueness of this joint alternating fit). Naive SVD on \(\Delta\tilde{\mathbf{z}}\) ignores the \(\beta(x)\Pmat\bm\ell_{\mathrm{narrow}}(x)\) norm-coupling term and incurs substantial error (\(e_{\mathrm{align}}=7.25\times10^{-2}\) in the GeGLU \(L=1\) run; \(6.87\times10^{-2}\) in SiLU). Applying 30 alternating \(\beta\)-elimination rounds reduces the single-layer GeGLU residual against the joint projected subspace \(\mathcal{S}_{\mathrm{extra}}\) to \(2.64\times10^{-8}\) (while the wide model alone recovers the full head space to \(5.91\times10^{-10}\)).

Crucially, however, Proposition~\ref{prop:matformer} breaks down when \emph{all} layers switch width simultaneously in a multilayer MatFormer (\(L\ge 2\)). An outer-channel perturbation \(\bm\delta_l(x)\in\col(\mathbf{D}_l)\) injected at an earlier layer \(l<L\) passes through subsequent nonlinear attention and FFN blocks; to first order around the narrow configuration, its contribution to the final residual is \(\mathbf{J}_{L\leftarrow l}(x)\bm\delta_l(x)\), where the downstream Jacobian \(\mathbf{J}_{L\leftarrow l}(x)\) depends on the prefix \(x\). Across prefixes, these propagated perturbations no longer stay confined to a fixed \(m_{\mathrm{out}}\)-dimensional subspace: in a local finite-difference diagnostic around the narrow model on 256 prefixes (seed~33), the ratio of the 9th to 8th singular value of propagated layer-1 perturbations rises from \(0.165\) at \(L=2\) to \(0.255\) at \(L=3\) and \(0.390\) at \(L=6\) (matched SiLU controls: \(0.167\) to \(0.389\)), showing measurable energy leaking beyond the leading eight directions. Table~\ref{tab:nesteddepth} records the resulting impact on our alternating estimator: global multilayer width switching increases alignment residuals against the final-layer target \(\mathcal{S}_{\mathrm{extra}}\) to \(0.515\text{--}0.755\), whereas an evaluator diagnostic that toggles \emph{only} the final layer restores low residuals at every tested depth (\(2.50\times10^{-8}\) to \(5.96\times10^{-6}\); matched SiLU control at \(L=3\): \(2.15\times10^{-7}\)). Thus, multilayer composition serves as a practical mask against simple last-layer differential extraction unless per-layer width controls are exposed.

\begin{table}[!ht]
\centering\small
\caption{Final-layer eight-channel subspace residual \(e_{\mathrm{align}}\) (Eq.~\eqref{eq:alignment}) in nested GeGLU MatFormer prototypes (\(d=32,V=128,m_{\mathrm{S}}=32,m_{\mathrm{B}}=40\)). At \(L=1\), global and final-layer-only switching coincide.}
\label{tab:nesteddepth}
\begin{tabular}{@{}r@{\hspace{18pt}}c@{\hspace{18pt}}c@{}}
\toprule
Depth \(L\) & All layers switch (Regime~II) & Final layer only (diagnostic)\\
\midrule
1 & \multicolumn{2}{c}{\(2.64\times10^{-8}\)}\\
2 & \(0.515\) & \(2.50\times10^{-8}\)\\
3 & \(0.546\) & \(5.96\times10^{-6}\)\\
6 & \(0.755\) & \(2.83\times10^{-8}\)\\
\bottomrule
\end{tabular}
\end{table}

\subsection{RecurrentGemma: Projective Obstructions and Cross-Context Decay Identification}
\label{sec:recurrentasset}

RecurrentGemma builds on the Griffin hybrid architecture, combining local attention with Real-Gated Linear Recurrent Units (RG-LRU)~\cite{griffin,recurrent}. To isolate the algebraic identifiability of gated linear recurrence, our prototype evaluates a \emph{standalone single-layer RG-LRU} (without interleaved attention or FFN blocks) coupled directly to a tied vocabulary head with unit final RMSNorm gains under discrete token inputs and 8-decimal \emph{absolute raw logits}. Absolute logits (rather than shift-invariant log probabilities) are explicitly required in the end-to-end attack below so that the gauge-fixed output matrix \(\widetilde{\mathbf{W}}\) recovers the uncentered embedding table \(\E\) up to rotation and can be fed back directly into the recurrent input gate without an unknown row-mean shift \(\one\mathbf{a}^{\mathsf{T}}\). For any token \(v\in\{1,\ldots,V\}\), write its scaled embedding as \(\mathbf{x}(v):=\sqrt{d}\,\E_{v,:}^{\mathsf{T}}\) (matching Eq.~\eqref{eq:embed-in}). On input token \(x_t\), the unit updates its recurrent state via
\begin{equation}
\begin{aligned}
  \mathbf{r}_t&=\mathbf{a}(x_t)\odot\mathbf{r}_{t-1}+\sqrt{\one-\mathbf{a}(x_t)^{\odot 2}}\odot\mathbf{x}(x_t),\\
  \mathbf{a}(x_t)&=\exp\!\bigl(-\operatorname{softplus}(\bm\Lambda)\odot\sigma(\mathbf{W}_r\mathbf{x}(x_t))\bigr)\in(0,1)^d,
\end{aligned}
  \label{eq:rglru}
\end{equation}
followed by Final-RMSNorm (\(\epsilon=10^{-6}\)) and uncapped readout \(\mathbf{z}_t=\E\,\mathbf{r}_t/s(\mathbf{r}_t)\). While a width-16 instance immediately exposes the uncentered head space \(\col(\E)\) to \(5.41\times10^{-10}\), a deeper confidentiality question asks whether temporal queries expose the internal \emph{memory time scales}—the coordinatewise decay rates \(\mathbf{a}(q)\) associated with a repeated padding token \(q\).

Fix a repeated token \(q\) after an arbitrary probe prefix. Over the padded suffix, Eq.~\eqref{eq:rglru} reduces to a linear time-invariant (LTI) affine recurrence \(\mathbf{r}_t=\mathbf{A}_q\mathbf{r}_{t-1}+\mathbf{b}_q\) with diagonal transition matrix \(\mathbf{A}_q=\diag(\mathbf{a}(q))\) and constant drive \(\mathbf{b}_q=\sqrt{\one-\mathbf{a}(q)^{\odot 2}}\odot\mathbf{x}(q)\). Proposition~\ref{prop:recurrent} formalizes why the spectrum \(\spec(\mathbf{A}_q)\) is coordinate-free, characterizes a single-trajectory projective ambiguity over \emph{unconstrained} affine recurrences under \(\epsilon=0\), and shows why within the gated family Eq.~\eqref{eq:rglru} one token's transition law does not determine transition laws for other tokens.

\begin{proposition}[Spectrum Invariance and Single-Context Structural Ambiguities]\label{prop:recurrent}
Consider the affine recurrence \(\mathbf{r}_{t+1}=\mathbf{A}_q\mathbf{r}_t+\mathbf{b}_q\) with \(\mathbf{A}_q=\diag(a_1,\ldots,a_d)\), \(a_j\in(0,1)\), observed through normalized directions.
\begin{enumerate}
  \item[\textnormal{(a)}] \emph{Basis invariance:} Under any invertible state-coordinate change \(\tilde{\mathbf{r}}_t=\mathbf{G}^{-1}\mathbf{r}_t\), the transformed transition \(\mathbf{G}^{-1}\mathbf{A}_q\mathbf{G}\) preserves the spectrum \(\spec(\mathbf{A}_q)=\{a_1,\ldots,a_d\}\).
  \item[\textnormal{(b)}] \emph{Unconstrained projective ray ambiguity (\(\epsilon=0\)):} Suppose \(\epsilon=0\) so that readout reveals only the positive unit ray \(\mathbf{r}_t/\|\mathbf{r}_t\|_2\). Fix any index \(k\) with \(b_{q,k}\neq 0\), let \(r_k^\star=b_{q,k}/(1-a_k)\) be the \(k\)-th fixed point, and consider any trajectory with \(r_{0,k}\neq r_k^\star\). Setting \(\eta=\operatorname{sign}(r_{0,k}-r_k^\star)\), \(\mathbf{c}=\eta\mathbf{e}_k\), and \(\delta=-\eta r_k^\star=\eta b_{q,k}/(a_k-1)\), the transformed states
  \[
    \mathbf{r}'_t:=\frac{\mathbf{r}_t}{\mathbf{c}^{\mathsf{T}}\mathbf{r}_t+\delta}
  \]
  satisfy \(\mathbf{r}'_t=\lambda_t\mathbf{r}_t\) with \(\lambda_t=(\mathbf{c}^{\mathsf{T}}\mathbf{r}_t+\delta)^{-1}>0\) for \emph{every} \(t\ge 0\) (so \(\mathbf{r}'_t/\|\mathbf{r}'_t\|_2=\mathbf{r}_t/\|\mathbf{r}_t\|_2\) whenever \(\mathbf{r}_t\neq\mathbf{0}\), and \(\mathbf{r}'_t=\mathbf{0}\) if \(\mathbf{r}_t=\mathbf{0}\)), yet obey the distinct \emph{unconstrained} affine LTI recurrence \(\mathbf{r}'_{t+1}=\mathbf{A}'\mathbf{r}'_t+\mathbf{b}'\) with
  \[
    \mathbf{A}'=\frac{1}{a_k}\!\left(\mathbf{A}_q-\frac{1}{\delta}\mathbf{b}_q\mathbf{c}^{\mathsf{T}}\right),
    \qquad
    \mathbf{b}'=\frac{1}{a_k\delta}\mathbf{b}_q,
  \]
  whose spectrum \(\spec(\mathbf{A}')=\{1/a_k\}\cup\{a_j/a_k : j\neq k\}\) differs from \(\spec(\mathbf{A}_q)\). Because \(1/a_k>1\), \((\mathbf{A}',\mathbf{b}')\) lies outside the contractive RG-LRU class \(a_j\in(0,1)\) (and finite \(\epsilon>0\) breaks exact radial invariance, without by itself establishing finite-precision identifiability).
  \item[\textnormal{(c)}] \emph{Cross-context parametric underdetermination:} Within the exact RG-LRU family Eq.~\eqref{eq:rglru}, for any fixed suffix initial state \(\mathbf{r}_0\) (e.g., prefixes composed of \(q_0\)), any perturbation \(\mathbf{W}'_r=\mathbf{W}_r+\mathbf{M}\) satisfying \(\mathbf{M}\mathbf{x}(q_0)=\mathbf{0}\) leaves \(\mathbf{a}(q_0)\), \(\mathbf{b}_{q_0}\), and all \(q_0\)-padded suffix trajectories from \(\mathbf{r}_0\) identically unchanged, while generically altering \(\mathbf{a}(q')\) for every unobserved context \(q'\) with \(\mathbf{x}(q')\notin\operatorname{span}(\mathbf{x}(q_0))\) (if other tokens precede the suffix, changing \(\mathbf{W}_r\) may also alter the prefix-induced \(\mathbf{r}_0\)).
\end{enumerate}
\end{proposition}

\begin{proof}
Part~(a) is immediate because matrix similarity preserves the characteristic polynomial.

For~(b), along coordinate \(k\), \(r_{t+1,k}-r_k^\star = a_k r_{t,k}+b_{q,k}-r_k^\star = a_k(r_{t,k}-r_k^\star)\) since \(b_{q,k}=(1-a_k)r_k^\star\). Hence \(\mathbf{c}^{\mathsf{T}}\mathbf{r}_t+\delta=\eta(r_{t,k}-r_k^\star)=a_k^t\eta(r_{0,k}-r_k^\star)>0\) for every \(t\ge 0\), so \(\mathbf{r}'_t\) is a strictly positive scalar multiple of \(\mathbf{r}_t\) and shares its exact unit direction whenever \(\mathbf{r}_t\neq\mathbf{0}\) (with \(\mathbf{r}'_t=\mathbf{0}\) if \(\mathbf{r}_t=\mathbf{0}\)). Moreover, \(\mathbf{c}^{\mathsf{T}}\mathbf{r}_{t+1}+\delta=a_k(\mathbf{c}^{\mathsf{T}}\mathbf{r}_t+\delta)\), whence
\begin{align*}
  \mathbf{A}'\mathbf{r}'_t+\mathbf{b}'
  &=\frac{\mathbf{A}_q\mathbf{r}_t-\delta^{-1}(\mathbf{c}^{\mathsf{T}}\mathbf{r}_t)\mathbf{b}_q}{a_k(\mathbf{c}^{\mathsf{T}}\mathbf{r}_t+\delta)}
    +\frac{\mathbf{b}_q}{a_k\delta}\\
  &=\frac{\mathbf{A}_q\mathbf{r}_t+\bigl(-\delta^{-1}\mathbf{c}^{\mathsf{T}}\mathbf{r}_t+\delta^{-1}(\mathbf{c}^{\mathsf{T}}\mathbf{r}_t+\delta)\bigr)\mathbf{b}_q}{a_k(\mathbf{c}^{\mathsf{T}}\mathbf{r}_t+\delta)}
   =\frac{\mathbf{A}_q\mathbf{r}_t+\mathbf{b}_q}{\mathbf{c}^{\mathsf{T}}\mathbf{r}_{t+1}+\delta}
   =\mathbf{r}'_{t+1}.
\end{align*}
To compute \(\spec(\mathbf{A}')\), note that \(\delta^{-1}\mathbf{b}_q\mathbf{c}^{\mathsf{T}}=\frac{a_k-1}{b_{q,k}}\mathbf{b}_q\mathbf{e}_k^{\mathsf{T}}\) is nonzero only in column~\(k\). Thus \(\widetilde{\mathbf{A}}:=\mathbf{A}_q-\delta^{-1}\mathbf{b}_q\mathbf{c}^{\mathsf{T}}\) is diagonal outside column~\(k\), with diagonal entries \(a_j\) (\(j\neq k\)) and \(\widetilde{A}_{k,k}=a_k-(a_k-1)=1\). Expanding \(\det(\lambda\mathbf{I}_d-\widetilde{\mathbf{A}})\) successively along every column \(j\neq k\) yields \((\lambda-1)\prod_{j\neq k}(\lambda-a_j)\), so \(\spec(\mathbf{A}')=\{1/a_k\}\cup\{a_j/a_k:j\neq k\}\). Since \(1/a_k>1\) whereas all \(a_j<1\), \(\spec(\mathbf{A}')\neq\spec(\mathbf{A}_q)\).

For~(c), \(\mathbf{W}'_r\mathbf{x}(q_0)=\mathbf{W}_r\mathbf{x}(q_0)\) implies identical gate values \(\mathbf{a}(q_0)\) and drive \(\mathbf{b}_{q_0}\), preserving every \(q_0\)-padded suffix trajectory from a fixed \(\mathbf{r}_0\), whereas for any \(\mathbf{x}(q')\notin\operatorname{span}(\mathbf{x}(q_0))\) one may choose \(\mathbf{M}\) with \(\mathbf{M}\mathbf{x}(q_0)=\mathbf{0}\) and \(\mathbf{M}\mathbf{x}(q')\neq\mathbf{0}\), changing \(\sigma(\mathbf{W}'_r\mathbf{x}(q'))\) and hence \(\mathbf{a}(q')\). \qed
\end{proof}

\paragraph{Empirical joint fit via cross-context coupling.}
On the \(d=16\) standalone RG-LRU prototype, a rank-limited direct Ho--Kalman baseline~\cite{hokalman1966} on single-probe logprob differences (11 lag columns vs.\ \(d=16\); one-way nearest-eigenvalue error \(2.85\)) and unconstrained bilinear alternating estimation (\(5.79\times10^{-2}\)) fail to recover the 16 modes, whereas supplying oracle RMSNorm scalars to the multi-probe regression reduces sorted one-to-one eigenvalue error to \(6.72\times10^{-7}\). To test purely black-box recovery from 8-decimal uncapped absolute raw logits on a \(d=4, V=64\) standalone prototype, our end-to-end attack first estimates \(\col(\E)\) by SVD and applies Final-RMSNorm gauge fixing (Proposition~\ref{prop:linear-gauge}(b)) under the prototype's unit final gains, reducing coordinate ambiguity to an unknown orthogonal map \(\mathbf{Q}\in O(4)\) (reducible to \(\mathbf{R}\in SO(4)\) by absorbing a coordinate sign flip into \(\mathbf{W}_r\); Procrustes error \(6.21\times10^{-7}\)). It then jointly fits the shared gate parameters \((\bm\Lambda,\mathbf{W}_r)\) and residual rotation \(\mathbf{R}\) across four distinct padding contexts (\(q\in\{7,11,15,19\}\)) spanning \(\R^4\). Running four random optimization starts on this instance and selecting the low-residual solution by black-box objective value (attained by all four starts under the archived LAPACK SVD sign convention and two of four starts under an alternative sign convention, where the remaining two stalled at unnormalized \(\text{cost}\approx 0.033\text{--}0.036\) and are rejected without ground truth), the four-context joint fit reaches \(\text{cost}=1.20\times10^{-9}\) over 16 sequences (\(\approx 7.5\times10^{-11}\) per sequence) and yields a maximum absolute spectral error of \(2.66\times10^{-6}\) across the four \emph{fitted} contexts. By contrast, fitting only a single context reaches a comparable per-sequence residual floor (\(\text{cost}=2.78\times10^{-10}\) over 4 sequences, \(\approx 7.0\times10^{-11}\) per sequence), while its \emph{cross-context} maximum spectral error evaluated across all four contexts (three unfitted) increases to \(4.98\times10^{-5}\) and \(0.247\) (up to \(0.271\) under alternative SVD column signs)—illustrating Proposition~\ref{prop:recurrent}(c). Scaling this joint fit beyond \(d=4\), to shift-invariant log probabilities, to capped readouts, and to full attention-interleaved Griffin blocks remains open.

\subsection{Limits of Tested Discrete-Token Estimators: Three Operational Boundaries}
\label{sec:discrete-limits}

Taken together with Section~\ref{sec:shared}, our evaluation highlights three concrete boundaries separating the parameter classes recovered by tested discrete-token estimators from those that remain unrecovered under tested controls:
\begin{enumerate}
  \item \emph{Multilayer nonlinear composition masking (Gemma~3n-style, \(L\ge 2\)):} As established in Table~\ref{tab:nesteddepth}, global multilayer width switching propagates earlier-layer outer perturbations through prefix-dependent downstream maps, substantially increasing residuals against the last-layer target \(\mathcal{S}_{\mathrm{extra}}\) (\(e_{\mathrm{align}}=0.515\text{--}0.755\)) unless privileged per-layer width toggles are exposed.
  \item \emph{Position-dependent switch discrimination (Gemma~4 MoE-style):} In our uncapped top-2 (of 6) sparse MoE prototype (\(L=2,d=16,V=64\)), discrete text log probabilities expose the shared output head accurately (\(e_{\mathrm{align}}=6.16\times10^{-10}\), Table~\ref{tab:family-head}). To test whether discrete single-token substitutions reveal last-layer, last-position unordered Top-2 routing switches, we ran \(1{,}000\) probes per substitution position (\(200\) prefixes \(\times 5\) random substitutions). Switch discrimination varied substantially by position: using raw-logit jump norms \(\|\Delta\mathbf{z}\|_2\) (which additionally assumes absolute raw logits) gave \(\mathrm{AUROC}=0.598\) at the last token \(t=5\) (\(920/1{,}000\) switches), \(0.733\) at the middle token \(t=3\) (\(30/1{,}000\)), and \(0.675\) at the first token \(t=0\) (\(34/1{,}000\)); normalizing by the \emph{ground-truth} substituted-token embedding row distance \(\|\E_{t_{\mathrm{new}},:}-\E_{t_{\mathrm{old}},:}\|_2\) (an evaluator-assisted statistic) yielded \(0.520\) (SiLU: \(0.510\)), \(0.689\), and \(0.666\), respectively. Thus, while earlier-position substitutions exhibit above-chance descriptive sample AUROCs despite sparse positive draws (\(30\) and \(34\) of \(1{,}000\), without clustered confidence intervals), this experiment evaluated only binary switch discrimination and did not estimate routing hyperplanes (distinct from multi-tenant batching side effects~\cite{hayes2024} or out-of-scope continuous-input probes~\cite{lin2026}).
  \item \emph{Coordinate-frame rotation barrier in uniform 4-bit embeddings (Gemma~4~E-style):} Although rounded absolute raw logits suppress observation noise far below the 4-bit half-step (\(8.22\times10^{-4}\ll\Delta/2\approx 0.064\); Section~\ref{sec:shared-family}), blind transcripts leave an unknown basis transform \(\mathbf{G}\in GL(d)\)—or residual orthogonal rotation \(\mathbf{Q}\in O(d)\) even after Proposition~\ref{prop:linear-gauge}(b)—that rotates integer lattice entries off the coordinate grid, preventing direct coordinatewise snapping without oracle alignment.
\end{enumerate}

\FloatBarrier
\section{Cross-Architecture Risk Synthesis and Evidential Boundaries}
\label{sec:risk-comparison}

Consider a provider deploying a proprietary Gemma-style service behind a standard discrete-token API returning last-position vocabulary scores. Across all nine tested prototypes—dense, QK-normalized, nested, quantized, sparse-MoE, recurrent, bidirectional-prefix, and masked-diffusion—as well as the real pretrained Gemma~3~270M checkpoint, the vocabulary-centered output-head subspace \(\mathcal{S}=\col(\Pmat\E)\) (Asset Class~A) emerges as a consistent cross-architecture exposure surface. By contrast, deeper internal parameter recovery (Asset Class~B) was achieved in our experiments only under stronger Regime~II controls: paired weight-sharing width configurations in uncapped Gemma~3n prototypes or multi-context temporal absolute raw logits in standalone RecurrentGemma units, while multilayer composition, sparse MoE discrete probing limits, and unknown quantization coordinate frames bound tested discrete estimators. Table~\ref{tab:risk-matrix} consolidates all discrete-token findings by permission regime, asset class, and evidential status. Answering \textbf{RQ3}, this section applies the interface partial order of Section~\ref{sec:interfaces} to resolve apparent empirical reversals, clarifies what quantitative subspace errors mean operationally, and summarizes evidential boundaries across Table~\ref{tab:risk-matrix}.

\begin{table}[!tp]
\centering
\caption{Consolidated discrete-token confidentiality risk matrix across the nine Gemma-style prototypes and the real pretrained Gemma~3~270M checkpoint, ordered by caller permission regime and evidential status (matching Table~\ref{tab:access} and Asset Classes~A--B of Section~\ref{sec:assets}; Class~C incremental fine-tuning shifts are analyzed via Proposition~\ref{prop:adaptation} in Section~\ref{sec:private-adaptation}). Throughout, \(\mathcal{S}=\col(\Pmat\E)\).}
\label{tab:risk-matrix}
\small
\renewcommand{\arraystretch}{0.92}
\setlength{\tabcolsep}{3.5pt}
\begin{tabularx}{\linewidth}{@{}L{2.52cm}L{2.95cm}cY@{}}
\toprule
Prototype & Discrete permission \& prior & Class & Established risk or operational boundary\\
\midrule
\multicolumn{4}{@{}l}{\textit{Regime~I: Single-model zero-bias discrete text APIs}}\\[1pt]
Gemma~1 & Full logits or log probs. & A & \(\mathcal{S}\) (\(5.8\times10^{-10}\)); RMSNorm fixes \(\E_{\mathrm{eff}}\) (logits) or \(\Pmat\E_{\mathrm{eff}}\) (log probs.) up to \(O(d)\) (\(4.8\times10^{-7}\) under unit gains).\\
Gemma~2 & Known \(c\), full capped logits & A & Pre-cap \(\mathcal{S}\) directly via \(\arctanh\) (\(5.9\times10^{-10}\) at \(d=128\)).\\
Gemma~2 & Known \(c\), full log probs./probs. & A & Pre-cap \(\mathcal{S}\) via Alg.~\ref{alg:alt-full}: \(4.6\times10^{-9}\) (\(d=32\), seed~13); \(3.9\text{--}4.8\times10^{-3}\) (\(d=128\), fixed box; \(3.95\times10^{-5}\) on seed~13 feasible domain).\\
Gemma~3, 3n, 4~MoE & Uncapped full log probs. (1 config.) & A & Head-space leakage \(\mathcal{S}\) under linear readout (\(5.9\text{--}6.2\times10^{-10}\)).\\
Gemma~3~270M (real) & Full scores (FP64 ref.; 8-dec./FP32/BF16 abl.) & A & Real pretrained \(\mathcal{S}\) (\(d=640,V=262\text{k}\)): \(2.7\text{--}2.8\times10^{-14}\) (FP64), \(7.9\times10^{-10}\) (8-dec.), \(1.3\times10^{-7}\) (FP32); BF16 \(0.85\text{--}1.73\times10^{-2}\) (Sec.~\ref{sec:shared-real}).\\
PaliGemma~2-style & Full capped logits, 2-pos.\ text prefix & A & Pre-cap \(\mathcal{S}\) under bidirectional text prefix mask (\(6.3\times10^{-10}\)).\\
DiffusionGemma-style & Synthetic mask schedule or last pos. & A & \(\mathcal{S}\) in 2 schedule calls (\(5.5\times10^{-10}\)) or 64-call tested budget (\(8.8\times10^{-10}\)).\\
\midrule
\multicolumn{4}{@{}l}{\textit{Regime~II: Enhanced-control or absolute-score APIs (bias, widths, temporal)}}\\[1pt]
Gemma~2 & Pre-cap bias + Top-5 or Top-1 & A & Absolute (Top-5) or relative (Top-1) raw logits; \(\mathcal{S}\) to \(3.5\text{--}8.5\times10^{-9}\) (Thm.~\ref{thm:restricted-bias}).\\
Gemma~2 & Post-cap bias + Top-5 or Top-1 & A & Capped relative scores; \(\mathcal{S}\) to \(4.0\times10^{-7}\text{--}5.5\times10^{-5}\).\\
Gemma~3n & Uncapped paired wide/narrow log probs. & B & Outer 8-channel subspace at \(L=1\) (\(2.6\times10^{-8}\)); masked at \(L\ge 2\) (\(0.52\text{--}0.76\)).\\
RecurrentGemma & Uncapped temporal abs.\ raw logits & A, B & \(\col(\E)\) at \(d=16\) (\(5.4\times10^{-10}\)); \(d=4\) fit on 4 contexts (\(2.7\times10^{-6}\)).\\
\midrule
\multicolumn{4}{@{}l}{\textit{Empirical negative boundaries \& conditional diagnostics}}\\[1pt]
Gemma~4~MoE & Discrete text perturbations & B & Position-dependent AUROC (\(0.60\text{--}0.73\) raw; \(0.52\text{--}0.69\) truth-norm.); no hyperplane fit.\\
Gemma~3n (\(L\ge 2\)) & Final-layer-only width toggle & B & Conditional diagnostic restores \(2.5\times10^{-8}\text{--}6.0\times10^{-6}\).\\
Gemma~4~E-style & Abs.\ raw logits + oracle basis \& grid & A & Conditional 100\% uniform 4-bit snapping (noise \(8.2\times10^{-4}\ll\Delta/2\)); blind alignment open.\\
\bottomrule
\end{tabularx}
\end{table}

\subsection{Same-Request Preorder, Request Reductions, and Apparent Reversals}\label{sec:interface-order}

Recall the same-request information preorder \(B\preceq A\) defined in Section~\ref{sec:interfaces} (\(\mathcal{U}_B\subseteq\mathcal{U}_A\) with parameter-independent post-processing \(F^B_{\bm\theta}(a)=D_a(F^A_{\bm\theta}(a))\); inducing a partial order on mutually translatable equivalence classes). By direct composition, observational equivalence refines monotonically:
\begin{equation}
  B\preceq A \quad\Longrightarrow\quad \bigl(\bm\theta\sim_A\bm\theta'\ \Rightarrow\ \bm\theta\sim_B\bm\theta'\bigr),
  \label{eq:interface-order}
\end{equation}
so any asset \(q(\bm\theta)\) that is identifiable under \(B\) is automatically identifiable under \(A\) (and conversely, a witness pair \(\bm\theta\sim_B\bm\theta'\) with \(q(\bm\theta)\neq q(\bm\theta')\) refutes identifiability under \(B\) even when \(q\) is identifiable under \(A\)). For example, under fixed zero bias, \(\text{Top-5}_{\text{zero-bias}}\preceq\text{Full}_{\text{zero-bias}}\) (assuming compatible ranking precision and deterministic tie-breaking, since pre-rounding sorting can distinguish tokens whose rounded scores tie), guaranteeing that passive Top-5 truncation can never reveal strictly more information than complete probabilities. Applying Eq.~\eqref{eq:interface-order} together with explicit request-level reductions resolves three apparent reversals across our empirical findings:
\begin{enumerate}
  \item \emph{Pre-cap versus post-cap restricted endpoints against fixed-bias full log probabilities:} At \(d=128\), both pre-cap (\(3.49\text{--}5.51\times10^{-9}\)) and post-cap (\(1.97\text{--}5.52\times10^{-5}\)) bias-enabled restricted interfaces achieved lower alignment residuals than the archived fixed-box full-logprob runs (\(3.94\text{--}4.78\times10^{-3}\)), yet for two \emph{fundamentally different reasons}:
  \begin{itemize}
    \item \emph{Pre-cap bias probes inside \(g_c\):} Enabling pre-cap \texttt{logit\_bias} enlarges \(\mathcal{U}\) (\(\mathcal{U}_{\mathrm{bias}}\not\subseteq\mathcal{U}_{\mathrm{fixed}}\)) and enters inside the nonlinear cap, breaking the post-softmax shift reduction. At width \(d=128\), the pre-cap protocols achieved final subspace-alignment residuals of \(3.49\text{--}5.51\times10^{-9}\) (while Theorem~\ref{thm:restricted-bias} separately characterizes idealized per-prefix score observables—absolute raw logits via three-bias differences for Top-5, and relative raw logits via strict-monotonicity bisection with finite-query midpoint bounds \(2.98\times10^{-8}\) at \(d=128\) and \(3.73\times10^{-8}\) at \(d=32\) for Top-1).
    \item \emph{Post-cap bias reduces via request mapping to exact zero-bias full log probabilities:} Under \(\mathbf{s}_{\mathrm{post}}\), exact zero-bias full log probabilities \(\bm\ell(x)\) already determine every post-cap biased distribution \(\operatorname{softmax}(\bm\ell(x)+\mathbf{b})\) (modulo score rounding and near-ties) and expose the capped relative scores \(t_i=u_i-u_r=\ell_i-\ell_r\) in one query per prefix (Theorem~\ref{thm:restricted-bias}(c)). Post-cap bias is therefore a reconstruction mechanism to overcome output truncation; its lower residual relative to the archived \(4\times10^{-3}\) full-logprob plateau reflects solving over the exact feasible interval Eq.~\eqref{eq:post-feasible} for 16 rounds rather than the truncated \([-17.5,17.5]\) box for 12 rounds—illustrated when switching full log probabilities on seed~13 to the revised per-prefix feasible-interval configuration dropped its 12-round error to \(3.95\times10^{-5}\) (Section~\ref{sec:shared-gemma2}).
  \end{itemize}
  \item \emph{Trajectory versus last-position readouts:} In our DiffusionGemma-style prototype (Table~\ref{tab:family-head}), for any fixed masked sequence and trajectory, extracting only the last position is a strict projection (\(\text{LastPos}\preceq\text{Trajectory}\)). Empirically, our archived runs contrast an 8-step synthetic mask schedule returning \(8\times 12=96\) correlated vectors per call (2 calls, \(5.45\times10^{-10}\)) against unmasked last-position queries at a 64-call tested budget (\(8.81\times10^{-10}\)), reflecting the \(96\times\) per-call vector-count ratio rather than identical inputs.
  \item \emph{Causal versus bidirectional multi-position readouts:} In the deterministic causal RG-LRU (Section~\ref{sec:recurrentasset}), state \(\mathbf{r}_t\) depends only on prefix \(x_1,\ldots,x_t\); reading step \(t\) from a length-\(T\) response equals querying the length-\(t\) prefix at its last position, so multi-position returns are pure request batching—the genuine structural requirement is spanning multiple contexts. In bidirectional masked diffusion, later positions influence earlier scores, so multi-step trajectories cannot generally be emulated by single-position prefix calls.
\end{enumerate}

\subsection{Interpreting Quantitative Errors Across Asset Classes}\label{sec:error-interpretation}

A recurring pitfall in model-extraction risk reporting is equating one small objective or subspace residual with uniform recovery of every underlying parameter. Even strictly within discrete-token experiments, metrics on the \emph{same} attack can diverge by orders of magnitude: fitting a single RecurrentGemma context reaches a per-sequence objective floor of \(\approx 7.0\times10^{-11}\) (\(\text{cost}=2.78\times10^{-10}\) across 4 sequences) yet incurs cross-context maximum spectral errors up to \(0.247\text{--}0.271\) across the four-context evaluation (Proposition~\ref{prop:recurrent}(c)); conversely, centered SVD on Gemma~1 achieves \(GL(d)\) subspace alignment below \(6\times10^{-10}\) while orthogonal Procrustes row-geometry error remains \(0.223\) until RMSNorm gauge fixing reduces it to \(4.83\times10^{-7}\) under unit gains (Proposition~\ref{prop:linear-gauge}(b)).

For shared vocabulary-head recovery, let \(\mathbf{Y}=\mathbf{U}\bm\Sigma\mathbf{V}^{\mathsf{T}}=\sum_{j=1}^r \sigma_j\mathbf{u}_j\mathbf{v}_j^{\mathsf{T}}\in\R^{V\times n_{\mathrm{test}}}\) (\(\sigma_1\ge\cdots\ge\sigma_r>0\)) be a thin SVD of a held-out centered raw-logit matrix, and let \(\widehat{\bm\Pi}=\widehat{\mathbf{U}}\widehat{\mathbf{U}}^{\mathsf{T}}\) be the orthogonal projector onto \(\widehat{\mathcal{S}}\). Because right-multiplication by orthonormal rows \(\mathbf{V}^{\mathsf{T}}\) preserves the Frobenius norm, Eq.~\eqref{eq:heldout} decomposes exactly into weighted directional errors:
\begin{equation}
  e_{\mathrm{test}}^2
  =\frac{\|(\mathbf{I}_V-\widehat{\bm\Pi})\mathbf{U}\bm\Sigma\|_F^2}{\|\bm\Sigma\|_F^2}
  =\sum_{j=1}^r w_j\,\bigl\|(\mathbf{I}_V-\widehat{\bm\Pi})\mathbf{u}_j\bigr\|_2^2,
  \qquad
  w_j:=\frac{\sigma_j^2}{\sum_{k=1}^r \sigma_k^2}.
  \label{eq:energy-interpretation}
\end{equation}
Dropping all nonnegative summands except term~\(j\) gives the directional bound \(\|(\mathbf{I}_V-\widehat{\bm\Pi})\mathbf{u}_j\|_2\le e_{\mathrm{test}}/\sqrt{w_j}\). Applied to our archived width-128 fixed-box Gemma~2 runs (\(e_{\mathrm{test}}\in[5.11,6.61]\times10^{-3}\)), Eq.~\eqref{eq:energy-interpretation} shows that only \(e_{\mathrm{test}}^2\in[2.61,4.37]\times10^{-5}\) of held-out squared centered score energy (vocabulary-mean-centered variance) falls outside \(\widehat{\mathcal{S}}\) (capturing \(>99.995\%\) of the 48-prefix test energy)—while warning both that tail directions with small energy share \(w_j\) can retain much larger angular error and that when \(n_{\mathrm{test}}<d\) (as with \(n_{\mathrm{test}}=48\) at \(d=128\) or \(n_{\mathrm{test}}=128\) at \(d=640\)), held-out energy probes at most an \(n_{\mathrm{test}}\)-dimensional span and must be paired with direct subspace metrics (\(e_{\mathrm{align}}\) or principal angles) to assess all \(d\) directions. Neither \(e_{\mathrm{align}}\) nor \(e_{\mathrm{test}}\) equals a fraction of individual weight entries recovered.

\subsection{Evidential Status Across Table~\ref{tab:risk-matrix}}\label{sec:evidential-discipline}

Following the replication rules and three-way evidential distinction of Section~\ref{sec:metrics}~\cite{bouthillier2021}, Table~\ref{tab:risk-matrix} separates three regimes that must not be conflated into a binary ``extracted / secure'' verdict: (i)~\emph{explicit algebraic symmetries and parameter-class ambiguities}, carefully distinguished by scope—readout-level matrix symmetries and gauge orbits (Proposition~\ref{prop:linear-gauge}), single-trajectory projective ambiguity in unconstrained affine recurrences (Proposition~\ref{prop:recurrent}(b)), and single-context gate-nullspace equivalence within RG-LRU for fixed suffix initial states (Proposition~\ref{prop:recurrent}(c)); (ii)~\emph{empirical masking or estimator limits} under tested budgets—specifically global multilayer MatFormer switching (\(0.515\text{--}0.755\)), single-token MoE switch-discrimination probes (\(1{,}000\) probes/position), and the archived fixed-box Gemma~2 runs—which do not preclude stronger estimators; and (iii)~\emph{conditional diagnostics} (oracle-aligned uniform 4-bit snapping, evaluator-assisted MoE embedding-normalized AUROC, and final-layer-only MatFormer toggles), isolated because privileged information enters prior to scoring. Cross-scale differences between \(d=32\) and \(d=128\) likewise reflect combined scaling of width, depth, vocabulary size, and prefix length rather than width alone.

\FloatBarrier
\section{Private Adaptation Risk and Provider Defenses}\label{sec:discussion}

\subsection{Incremental Exposure Under Public-Base Fine-Tuning}\label{sec:private-adaptation}

In practical deployments built atop open-weight ecosystems, services often initialize from a \emph{public open-weight checkpoint} and apply private fine-tuning or parameter-efficient adaptation~\cite{sealion,hu2022}. For such providers, the operational risk question is narrower than whether the output head is recoverable in the abstract: \emph{what does discrete-API head-space recovery reveal beyond the already public base weights?} Prior work has studied grey-box classifier-head extraction atop public pretrained encoders~\cite{zanella2021} and single-token log-probability tracking of behavioral changes in commercial LLM APIs~\cite{chauvin2026}; for tied generative heads, Proposition~\ref{prop:adaptation} characterizes algebraically what head-subspace recovery exposes about a private update \(\Delta\E\) and when an update remains invisible to head-space extraction.

\begin{proposition}[Subspace Projection of Private Updates and Head-Space Blind Spot]\label{prop:adaptation}
Let \(\E_0\in\R^{V\times d}\) be a known public base output head with centered subspace \(\mathcal{S}_0=\col(\Pmat\E_0)\) satisfying \(\rank(\Pmat\E_0)=d\), and let \(\bm\Pi_0\) be the orthogonal projector onto \(\mathcal{S}_0\). Let \(\E_1=\E_0+\Delta\E\in\R^{V\times d}\) be a privately adapted head on the same aligned vocabulary indexing, with centered pre-cap subspace \(\mathcal{S}_1=\col(\Pmat\E_1)\) (whether recovered linearly in uncapped models or via soft-cap inversion/refinement in Gemma~2). Then:
\begin{enumerate}
  \item[\textnormal{(a)}] \emph{Orthogonal-complement leakage identity:}
  \begin{equation}
    (\mathbf{I}_V-\bm\Pi_0)\Pmat\E_1
    =(\mathbf{I}_V-\bm\Pi_0)\Pmat\,\Delta\E,
    \label{eq:adaptation}
  \end{equation}
  so \((\mathbf{I}_V-\bm\Pi_0)\mathcal{S}_1=\col\bigl((\mathbf{I}_V-\bm\Pi_0)\Pmat\,\Delta\E\bigr)\). Consequently, observing \(\mathcal{S}_1\not\subseteq\mathcal{S}_0\) proves \(\Delta\E\neq\mathbf{0}\) and directly reveals the exact \emph{column space} of the orthogonally projected update \((\mathbf{I}_V-\bm\Pi_0)\Pmat\,\Delta\E\) (without fixing its magnitude or individual matrix entries, since rescaling \(\E_1\) preserves \(\mathcal{S}_1\)).
  \item[\textnormal{(b)}] \emph{Exact subspace-preserving adaptation family:} Conversely, \(\mathcal{S}_1=\mathcal{S}_0\) holds if and only if there exist \(\mathbf{G}\in GL(d)\) and \(\mathbf{a}\in\R^d\) such that
  \begin{equation}
    \E_1=\E_0\mathbf{G}+\one\mathbf{a}^{\mathsf{T}},
    \qquad\text{equivalently}\quad
    \Delta\E=\E_0(\mathbf{G}-\mathbf{I}_d)+\one\mathbf{a}^{\mathsf{T}}.
    \label{eq:adaptation-blindspot}
  \end{equation}
  (If \(\rank(\Pmat\E_1)<d\), one may instead observe a strict rank drop \(\mathcal{S}_1\subsetneq\mathcal{S}_0\) while \((\mathbf{I}_V-\bm\Pi_0)\mathcal{S}_1=\{\mathbf{0}\}\).)
\end{enumerate}
\end{proposition}

\begin{proof}
For~(a), because every column of \(\Pmat\E_0\) lies in \(\mathcal{S}_0=\operatorname{im}(\bm\Pi_0)\), \((\mathbf{I}_V-\bm\Pi_0)\Pmat\E_0=\mathbf{0}\). Expanding \(\Pmat\E_1=\Pmat\E_0+\Pmat\,\Delta\E\) and left-multiplying by \((\mathbf{I}_V-\bm\Pi_0)\) yields Eq.~\eqref{eq:adaptation}. Taking column spaces on both sides gives \((\mathbf{I}_V-\bm\Pi_0)\mathcal{S}_1=\col\bigl((\mathbf{I}_V-\bm\Pi_0)\Pmat\,\Delta\E\bigr)\), which depends solely on \(\mathcal{S}_1\) and the public projector \(\bm\Pi_0\); if \(\mathcal{S}_1\not\subseteq\mathcal{S}_0\), this projected subspace is nonzero, forcing \(\Delta\E\neq\mathbf{0}\).

For~(b), if \(\E_1=\E_0\mathbf{G}+\one\mathbf{a}^{\mathsf{T}}\) with \(\mathbf{G}\in GL(d)\), then \(\Pmat\one=\mathbf{0}\) gives \(\Pmat\E_1=\Pmat\E_0\mathbf{G}\), and invertibility of \(\mathbf{G}\) yields \(\mathcal{S}_1=\col(\Pmat\E_0\mathbf{G})=\col(\Pmat\E_0)=\mathcal{S}_0\). Conversely, suppose \(\mathcal{S}_1=\mathcal{S}_0\). Since every column of \(\Pmat\E_1\) belongs to \(\col(\Pmat\E_0)\), there exists \(\mathbf{G}\in\R^{d\times d}\) such that \(\Pmat\E_1=\Pmat\E_0\mathbf{G}\). Because \(\rank(\Pmat\E_1)=\dim\mathcal{S}_0=\rank(\Pmat\E_0)=d\), we obtain \(d=\rank(\Pmat\E_0\mathbf{G})\le\rank(\mathbf{G})\le d\), so \(\mathbf{G}\in GL(d)\). Finally, \(\Pmat(\E_1-\E_0\mathbf{G})=\mathbf{0}\) implies that every column \(j\in\{1,\ldots,d\}\) of \(\E_1-\E_0\mathbf{G}\) lies in \(\ker(\Pmat)=\operatorname{span}(\one)\), hence equals \(a_j\one\) for some scalar \(a_j\in\R\). Setting \(\mathbf{a}=(a_1,\ldots,a_d)^{\mathsf{T}}\) gives Eq.~\eqref{eq:adaptation-blindspot}. \qed
\end{proof}

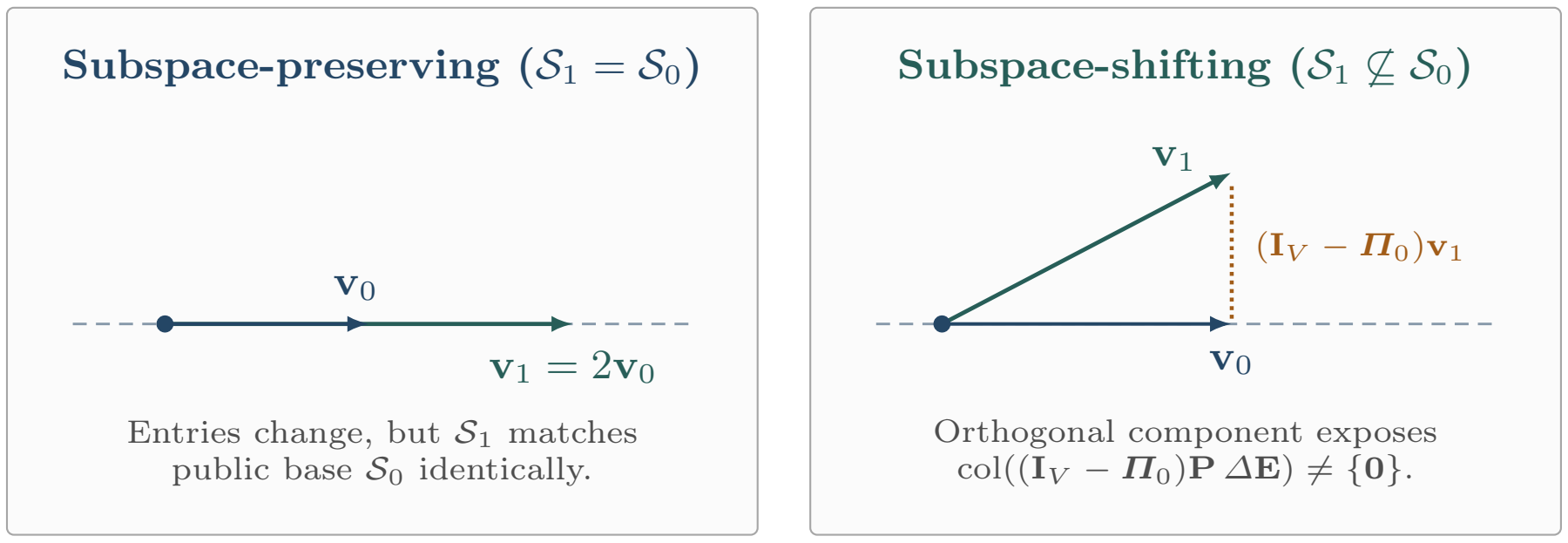
\begin{figure}[!t]
\centering
\begingroup
\definecolor{adblue}{HTML}{244665}
\definecolor{adteal}{HTML}{275E58}
\definecolor{adamber}{HTML}{A15C18}
\begin{tikzpicture}[x=1mm,y=1mm,font=\footnotesize,
  change/.style={-{Latex[length=1.65mm]},line width=.9pt,draw=adteal},
  base/.style={-{Latex[length=1.65mm]},line width=.75pt,draw=adblue},
  spanline/.style={line width=.55pt,draw=adblue!55,densely dashed}]
 \draw[rounded corners=1.5pt,black!35,fill=gray!3] (0,0) rectangle (57,40);
 \draw[rounded corners=1.5pt,black!35,fill=gray!3] (61,0) rectangle (118,40);
 \node[font=\bfseries\footnotesize,adblue] at (28.5,35.4) {Subspace-preserving (\(\mathcal{S}_1=\mathcal{S}_0\))};
 \node[font=\bfseries\footnotesize,adteal] at (89.5,35.4) {Subspace-shifting (\(\mathcal{S}_1\not\subseteq\mathcal{S}_0\))};
 \draw[spanline] (5,16) -- (52,16);
 \draw[change] (12,16) -- (43,16);
 \draw[base] (12,16) -- (27.5,16);
 \fill[adblue] (12,16) circle (.65);
 \node[above,adblue] at (26.5,16.7) {\(\mathbf{v}_0\)};
 \node[below,adteal] at (43,15.1) {\(\mathbf{v}_1=2\mathbf{v}_0\)};
 \node[font=\scriptsize,black!70,align=center] at (28.5,6.2) {Entries change, but \(\mathcal{S}_1\) matches\\public base \(\mathcal{S}_0\) identically.};
 \draw[spanline] (66,16) -- (113,16);
 \draw[base] (71,16) -- (93,16);
 \draw[change] (71,16) -- (93,27.5);
 \draw[adamber,densely dotted,line width=.85pt] (93,16.4) -- (93,26.8);
 \fill[adblue] (71,16) circle (.65);
 \node[below,adblue] at (93,15.1) {\(\mathbf{v}_0\)};
 \node[above left,adteal] at (91.5,26.5) {\(\mathbf{v}_1\)};
 \node[right,font=\scriptsize,adamber] at (93.6,21.8) {\((\mathbf{I}_V-\bm\Pi_0)\mathbf{v}_1\)};
 \node[font=\scriptsize,black!70,align=center] at (89.5,6.2) {Orthogonal component exposes\\\(\col((\mathbf{I}_V-\bm\Pi_0)\Pmat\,\Delta\E)\neq\{\mathbf{0}\}\).};
\end{tikzpicture}
\endgroup
\caption{Geometric contrast between subspace-preserving and subspace-shifting private adaptations of a one-column centered head (\(V=3,d=1\)) in the plane orthogonal to \(\one\). The dashed line marks the known public base subspace \(\mathcal{S}_0=\operatorname{span}(\mathbf{v}_0)\). \emph{Left:} Rescaling \(\mathbf{v}_0\mapsto 2\mathbf{v}_0\) alters individual weights while leaving \(\mathcal{S}_1=\mathcal{S}_0\) indistinguishable by head-space recovery alone. \emph{Right:} When an update shifts the head outside \(\mathcal{S}_0\), the observable quantity is the \emph{column space} \(\col\bigl((\mathbf{I}_V-\bm\Pi_0)\Pmat\,\Delta\E\bigr)\) spanned by the dotted orthogonal component (not its scale or individual entries; Proposition~\ref{prop:adaptation}).}
\label{fig:adaptation}
\end{figure}

Proposition~\ref{prop:adaptation} and Figure~\ref{fig:adaptation} expose two operational realities for fine-tuned deployments behind discrete text APIs:
\begin{itemize}
  \item \emph{Frozen-head LoRA and internal-only adapters:} When adaptation freezes the tied embedding table (\(\Delta\E=\mathbf{0}\)) and confines low-rank updates to internal attention or FFN blocks~\cite{hu2022}, \(\mathcal{S}_1=\mathcal{S}_0\) is already known from the public base checkpoint. Head-subspace statistics via Section~\ref{sec:shared} are therefore invariant to adapter weights (whether behavioral drift is detectable on given queries is a separate question~\cite{chauvin2026}, and in our study internal outer FFN channels or recurrent spectra were exposed only when Regime~II paired-width or temporal absolute-score interfaces were enabled).
  \item \emph{Adapted tied heads:} Whenever continual pretraining, full-parameter tuning, or aligned-index vocabulary updates modify \(\E\) without staying in Eq.~\eqref{eq:adaptation-blindspot}, the \emph{column space} of the update projected outside \(\mathcal{S}_0+\operatorname{span}(\one)\) is exposed through Eq.~\eqref{eq:adaptation} (though scale and individual entries remain undetermined, e.g., \(\mathbf{v}+\mathbf{w}\) vs.\ \(2(\mathbf{v}+\mathbf{w})\) yield the same \(\mathcal{S}_1\)). On finite prompt sets, certifying a genuine private shift requires bounding rounding and soft-cap estimation residuals against the public-base projection.
\end{itemize}
Because our experiments evaluate reduced prototypes and an unmodified public base checkpoint rather than a privately fine-tuned service, Proposition~\ref{prop:adaptation} establishes the exact algebraic mechanism governing incremental head exposure rather than an empirical estimate of \(\Delta\E\) on a specific deployed fine-tune.

\subsection{Actionable Discrete-API Hardening and Confidentiality Reporting}\label{sec:provider-defenses}

Our findings shift model-confidentiality defense from relying on architectural obscurity (which fails once the Gemma topology is public) to systematically hardening the discrete serving interface \((\mathcal{K},\mathcal{U},\mathcal{O})\). Extending model-card reporting practices~\cite{mitchell2019} to include an explicit \emph{confidentiality specification}—naming the protected asset class, public parent checkpoint \(\mathcal{K}\), and exact API controls exposed to each caller role—lets providers align interface design with security boundaries. Table~\ref{tab:hardening} maps our technical results directly onto concrete discrete-API controls alongside established model-stealing defenses~\cite{juuti2019,orekondy2020,kariyappa2020,carlini2024}.

\begin{table}[!tp]
\centering\small
\renewcommand{\arraystretch}{1.12}
\setlength{\tabcolsep}{3.8pt}
\caption{Actionable discrete-token API hardening controls derived from Sections~\ref{sec:shared}--\ref{sec:risk-comparison}. Each control mitigates a specific exposure pathway while noting residual risks that remain active if parallel channels stay open.}
\label{tab:hardening}
\begin{tabularx}{\linewidth}{@{}L{2.95cm}L{3.95cm}Y@{}}
\toprule
Discrete-API control & Exposure pathway mitigated & Residual risk / caveat\\
\midrule
Remove \texttt{logit\_bias} (or restrict bias strictly post-cap) & Eliminates active restricted-API protocols of Table~\ref{tab:restricted} (or blocks direct pre-cap inversion, increasing tested residuals by \(47\text{--}15{,}840\times\)). & Full score/log-prob returns still expose \(\mathcal{S}\) via Algorithm~\ref{alg:alt-full}; post-cap bias alone still enables latent-reference recovery.\\
\addlinespace[4pt]
Suppress raw/pre-softmax logits; truncate or coarsen normalized score precision & Blocks closed-form \(\arctanh\) inversion (\(10^{-10}\)), removes the absolute-score route to uncentered head geometry and recurrent fitting; BF16 rounding prevented blind width estimation on Gemma~3~270M raw logits (\(\hat{d}=2\)), and perturbation~\cite{orekondy2020,kariyappa2020} adds further noise. & 8-dec.\ and FP32 full log probs.\ still leak \(\mathcal{S}\) to \(10^{-10}\text{--}10^{-7}\) on uncapped Gemma~3~270M (and permit centered RMSNorm gauge analysis under Prop.~\ref{prop:linear-gauge}(b), or iterative cap recovery via Alg.~\ref{alg:alt-full}); BF16 log probs.\ still select \(\hat{d}=640\) (gap \(2.39\)), and fixed-rank (\(d=640\)) BF16 subspaces preserve \(99.83\%\text{--}99.94\%\) held-out energy.\\
\addlinespace[4pt]
Serve one fixed width (or isolate elastic tiers across separate checkpoints) & Eliminates paired wide/narrow differential probing of MatFormer outer FFN channels (Section~\ref{sec:nestedchannels}). & Single-model text head \(\mathcal{S}\) remains observable if full log probabilities are returned.\\
\addlinespace[4pt]
Return last-position outputs only on non-causal/diffusion APIs & Reduces per-call delivered score-vector count by \(96\times\) in our masked-diffusion schedule (Table~\ref{tab:family-head}). & Does not prevent head recovery under high query budgets; causal models can still be queried prefix-by-prefix.\\
\addlinespace[4pt]
Monitor query distributions, bias sweeps, and repeated-token suffixes & Candidate monitoring signals include active \texttt{logit\_bias} sweeps, identical prefixes across widths, and repeated-pad suffixes, analogous to PRADA~\cite{juuti2019} (untested here). & Must account for \emph{score vectors delivered} rather than raw HTTP calls alone, enforce cross-account rate limits, and isolate any internal continuous-state interfaces~\cite{lin2026}.\\
\bottomrule
\end{tabularx}
\end{table}

Two deployment principles follow directly from Table~\ref{tab:hardening}. First, \emph{controls must be audited jointly over \((\mathcal{K},\mathcal{U},\mathcal{O})\)}: closing one channel leaves parallel paths open (e.g., removing \texttt{logit\_bias} disables Theorem~\ref{thm:restricted-bias} while leaving passive full-logprob recovery open, and internal continuous-state endpoints must stay strictly isolated~\cite{lin2026}). Second, \emph{rate limiting should track effective score observations rather than raw HTTP calls alone}: at \(d=128\), Top-1 and Top-5 post-cap reached closely matched residuals at a \(119\times\) logical-call ratio (\(4.42\times 10^6\) vs.\ \(3.72\times 10^4\)), whereas our DiffusionGemma-style mask schedule returned \(96\) correlated score vectors per call (noting that vector counts do not translate one-to-one into independent information or serving cost). Quantifying production latency, billing cost, detector false-positive rates, and utility-versus-confidentiality trade-offs of aggressive rounding or noise injection~\cite{orekondy2020,kariyappa2020} remains an important engineering step.

\section{Limitations, Future Directions, and Conclusion}\label{sec:closing}

\subsection{Scope Boundaries and Future Directions}\label{sec:limitations}

Three concrete boundaries mark where our current discrete-token study stops and where empirical follow-up is needed:
\begin{enumerate}
  \item \emph{End-to-end production serving conditions and strong soft-cap saturation:} Although Section~\ref{sec:shared-real} validates Class~A full-output recovery and output-precision sensitivity on the real pretrained \texttt{google/gemma-3-270m} checkpoint (\(d=640,V=262{,}144\)) with authentic trained anisotropy and \(1{,}605\times\) RMSNorm gain spread, that validation runs a deterministic FP64 NumPy reference forward pass on random token prefixes (\(T=8\)) without final soft-capping or PyTorch runtime cross-checking, while the remaining architectural mechanisms are evaluated on reduced-scale FP64 prototypes (\(d\le 128\)) without rate limits. Validating discrete-API extraction under natural-language prompt distributions (with sharper probability tails), end-to-end BF16/FP16 serving arithmetic, stochastic sampling, and strongly saturated real Gemma~2 checkpoints (\(|z|\gg c\), untested in our random \(d=128\) runs where \(0\%\) of entries exceed \(c=30\)) remains an important next step.
  \item \emph{Scaling Regime~II internal discrete attacks:} Our RecurrentGemma cross-context decay-spectrum recovery is demonstrated at \(d=4\) under 8-decimal absolute logits on a standalone single-layer RG-LRU. Extending cross-context identification to higher widths, shift-invariant log probabilities, and full attention-interleaved Griffin blocks~\cite{griffin}, as well as testing whether deeper multilayer MatFormer models resist multi-layer joint estimators, remain open problems.
  \item \emph{Blind lattice alignment and quantitative defense trade-offs:} Closing the gap from transcript-only subspace recovery (up to \(O(d)\)) to blind entrywise extraction of quantized Gemma~4~E-style weights without oracle alignment remains open, as does measuring end-to-end utility-versus-confidentiality Pareto curves for output truncation, noise injection~\cite{orekondy2020,kariyappa2020}, and stochastic sampling on production workloads.
\end{enumerate}

\subsection{Conclusion}\label{sec:conclusion}

This paper presented an interface-centric study of \emph{discrete-token} black-box partial parameter recovery across nine reduced-scale Gemma-style architectural prototypes supplemented by a local reference evaluation of the pretrained \texttt{google/gemma-3-270m} checkpoint, while excluding continuous-input cryptanalytic oracles from our threat model. Across both single-model zero-bias interfaces (Regime~I) and enhanced-control interfaces (Regime~II), the vocabulary-centered tied readout \(\mathcal{S}=\col(\Pmat\E)\) emerged as a consistent cross-architecture exposure surface. On the reduced-scale prototypes, Final-RMSNorm quadratic gauge fixing constrains the effective head \(\E_{\mathrm{eff}}\) (under absolute raw logits) or \(\Pmat\E_{\mathrm{eff}}\) (under log probabilities) up to \(O(d)\) under idealized spanning conditions—transferring to \(\E\) (resp.\ \(\Pmat\E\)) up to \(O(d)\times\R_+\) under equal gain magnitudes—while Gemma~2's pre-cap subspace remains recoverable through the final soft cap, with pre-cap bias reducing alignment error by \(47\text{--}15{,}840\times\) relative to tested post-cap estimators. On pretrained Gemma~3~270M (\(d=640,V=262{,}144\)), full-vocabulary column-space recovery persists across FP64, 8-decimal, and FP32 outputs despite \(1{,}605\times\) trained gain spread, whereas BF16 rounding prevents blind raw-logit width detection (\(\hat{d}=2\)) while leaving log probabilities at \(\hat{d}=640\) and preserving \(99.83\%\text{--}99.94\%\) of held-out centered score energy at fixed rank.

Beyond the shared readout, architecture-specific Regime~II experiments delineate concrete operational boundaries. Paired uncapped widths isolate the projected outer FFN subspace in single-layer MatFormer prototypes (\(L=1\)) before multilayer composition raises last-layer residuals (\(L\ge 2\)), and multi-context absolute-logit fitting recovers decay spectra on four fitted contexts in a standalone \(d=4\) recurrent prototype. By contrast, single-token discrete perturbations exhibit position-dependent switch discrimination without recovering sparse MoE routing hyperplanes, and unknown basis frames preclude direct coordinatewise 4-bit snapping without oracle alignment. For private adaptations initialized from a public base checkpoint, our algebraic analysis further identifies the exact column space of the vocabulary-centered update projected orthogonally to the public centered head subspace.

Taken together, these results show that architectural complexity alone does not guarantee black-box parameter confidentiality for services built atop open-weight backbones. Rather, partial parameter identifiability and confidentiality boundaries are governed jointly by the target parameter class, readout transformations, and permitted API controls, and should be evaluated and documented accordingly.

\subsubsection*{AI-use disclosure: Substantial AI contribution.}
We used large language models to assist with algorithm development, mathematical derivations and proof analysis, implementation and experimental analysis, and manuscript preparation. The authors take responsibility for the claims, results, and final content.

\FloatBarrier
\clearpage
\bibliographystyle{splncs04}
\bibliography{references}

\begin{thebibliography}{10}
\providecommand{\url}[1]{\texttt{#1}}
\providecommand{\urlprefix}{URL }
\providecommand{\doi}[1]{https://doi.org/#1}

\bibitem{sealion}
{AI Singapore}: {SEA-LION} v3: Advancing {Southeast Asian} {AI} in an open,
  inclusive, and responsible manner. 12 November (2024),
  \url{https://sea-lion.ai/blog/sea-lion-v3-2/}

\bibitem{gqa}
Ainslie, J., Lee-Thorp, J., de~Jong, M., Zemlyanskiy, Y., Lebron, F., Sanghai,
  S.: {GQA}: Training generalized multi-query transformer models from
  multi-head checkpoints. In: Proceedings of the 2023 Conference on Empirical
  Methods in Natural Language Processing. pp. 4895--4901. Association for
  Computational Linguistics (2023). \doi{10.18653/v1/2023.emnlp-main.298}

\bibitem{asselineau2026}
Asselineau, R., Derbez, P., Fouque, P.A., Minaud, B.: Cryptanalytic extraction
  of deep neural networks with non-linear activations. IACR Cryptology ePrint
  Archive, Report 2026/253 (2026), \url{https://eprint.iacr.org/2026/253}

\bibitem{bonapellissier2022}
Bona-Pellissier, J., Malgouyres, F., Bachoc, F.: Local identifiability of deep
  {ReLU} neural networks: The theory. In: Advances in Neural Information
  Processing Systems. vol.~35, pp. 27549--27562 (2022).
  \doi{10.52202/068431-1998}, \url{https://arxiv.org/abs/2206.07424}

\bibitem{recurrent}
Botev, A., De, S., Smith, S.L., Fernando, A., Muraru, G.C., Haroun, R., et~al.:
  {RecurrentGemma}: Moving past transformers for efficient open language
  models. Technical report, arXiv:2404.07839 (2024).
  \doi{10.48550/arXiv.2404.07839}

\bibitem{bouthillier2021}
Bouthillier, X., Delaunay, P., Bronzi, M., Trofimov, A., Nichyporuk, B., Szeto,
  J., Mohammadi~Sepahvand, N., Raff, E., Madan, K., Voleti, V., Ebrahimi~Kahou,
  S., Michalski, V., Arbel, T., Pal, C., Varoquaux, G., Vincent, P.: Accounting
  for variance in machine learning benchmarks. In: Proceedings of Machine
  Learning and Systems. vol.~3 (2021),
  \url{https://proceedings.mlsys.org/paper_files/paper/2021/hash/0184b0cd3cfb185989f858a1d9f5c1eb-Abstract.html}

\bibitem{canales2024}
Canales-Mart{\'i}nez, I.A., Ch{\'a}vez-Saab, J., Hambitzer, A.,
  Rodr{\'i}guez-Henr{\'i}quez, F., Satpute, N., Shamir, A.: Polynomial time
  cryptanalytic extraction of neural network models. In: Advances in Cryptology
  -- {EUROCRYPT} 2024. Lecture Notes in Computer Science, vol. 14653, pp.
  3--33. Springer (2024). \doi{10.1007/978-3-031-58734-4_1}

\bibitem{carlini2024hardlabel}
Carlini, N., Ch{\'a}vez-Saab, J., Hambitzer, A., Rodr{\'i}guez-Henr{\'i}quez,
  F., Shamir, A.: Polynomial time cryptanalytic extraction of deep neural
  networks in the hard-label setting. In: Advances in Cryptology -- {EUROCRYPT}
  2025. Lecture Notes in Computer Science, vol. 15601, pp. 364--396. Springer
  (2025). \doi{10.1007/978-3-031-91107-1_13}

\bibitem{carlini2020}
Carlini, N., Jagielski, M., Mironov, I.: Cryptanalytic extraction of neural
  network models. In: Advances in Cryptology -- {CRYPTO} 2020. Lecture Notes in
  Computer Science, vol. 12172, pp. 189--218. Springer (2020).
  \doi{10.1007/978-3-030-56877-1_7}

\bibitem{carlini2024}
Carlini, N., Paleka, D., Dvijotham, K.D., Steinke, T., Hayase, J., Cooper,
  A.F., Lee, K., Jagielski, M., Nasr, M., Conmy, A., Wallace, E., Rolnick, D.,
  Tram{\`e}r, F.: Stealing part of a production language model. In: Proceedings
  of the 41st International Conference on Machine Learning. Proceedings of
  Machine Learning Research, vol.~235, pp. 5680--5705. PMLR (2024),
  \url{https://proceedings.mlr.press/v235/carlini24a.html}

\bibitem{chauvin2026}
Chauvin, T., Le~Merrer, E., Ta{\"i}ani, F., Tredan, G.: Log probability
  tracking of {LLM} {APIs}. In: International Conference on Learning
  Representations (2026), \url{https://arxiv.org/abs/2512.03816}

\bibitem{griffin}
De, S., Smith, S.L., Fernando, A., Botev, A., Cristian-Muraru, G., Gu, A.,
  Haroun, R., Berrada, L., Chen, Y., Srinivasan, S., Desjardins, G., Doucet,
  A., Budden, D., Teh, Y.W., Pascanu, R., De~Freitas, N., Gulcehre, C.:
  {Griffin}: Mixing gated linear recurrences with local attention for efficient
  language models. Technical report, arXiv:2402.19427 (2024).
  \doi{10.48550/arXiv.2402.19427}

\bibitem{matformer}
{Devvrit}, Kudugunta, S., Kusupati, A., Dettmers, T., Chen, K., Dhillon, I.,
  Tsvetkov, Y., Hajishirzi, H., Kakade, S., Farhadi, A., Jain, P.: {MatFormer}:
  Nested transformer for elastic inference. In: Advances in Neural Information
  Processing Systems. vol.~37 (2024). \doi{10.52202/079017-4461}

\bibitem{adoption}
Farabet, C., Lacombe, O.: Inside the {Gemmaverse}: Celebrating one billion
  {Gemma} downloads. Google, August 20 (2026),
  \url{https://blog.google/innovation-and-ai/technology/developers-tools/gemma-one-billion-downloads/}

\bibitem{switch}
Fedus, W., Zoph, B., Shazeer, N.: Switch transformers: Scaling to trillion
  parameter models with simple and efficient sparsity. Journal of Machine
  Learning Research  \textbf{23}(120),  1--39 (2022),
  \url{https://jmlr.org/papers/v23/21-0998.html}

\bibitem{fefferman1994}
Fefferman, C.: Reconstructing a neural net from its output. Revista
  Matem{\'a}tica Iberoamericana  \textbf{10}(3),  507--555 (1994).
  \doi{10.4171/RMI/160}

\bibitem{finlayson2024}
Finlayson, M., Ren, X., Swayamdipta, S.: Logits of {API}-protected {LLMs} leak
  proprietary information. In: First Conference on Language Modeling (2024),
  \url{https://openreview.net/forum?id=oRcYFm8vyB}

\bibitem{ganea2019}
Ganea, O.E., Gelly, S., B{\'e}cigneul, G., Severyn, A.: Breaking the softmax
  bottleneck via learnable monotonic pointwise non-linearities. In: Proceedings
  of the 36th International Conference on Machine Learning. Proceedings of
  Machine Learning Research, vol.~97, pp. 2073--2082. PMLR (2019),
  \url{https://proceedings.mlr.press/v97/ganea19a.html}

\bibitem{gemma2}
{Gemma Team}: {Gemma 2}: Improving open language models at a practical size.
  Technical report, arXiv:2408.00118 (2024). \doi{10.48550/arXiv.2408.00118}

\bibitem{gemma1}
{Gemma Team}: {Gemma}: Open models based on {Gemini} research and technology.
  Technical report, arXiv:2403.08295 (2024). \doi{10.48550/arXiv.2403.08295}

\bibitem{gemma3report}
{Gemma Team}: {Gemma 3} technical report. Technical report, arXiv:2503.19786
  (2025). \doi{10.48550/arXiv.2503.19786}

\bibitem{godfrey2022}
Godfrey, C., Brown, D., Emerson, T., Kvinge, H.: On the symmetries of deep
  learning models and their internal representations. In: Advances in Neural
  Information Processing Systems. vol.~35, pp. 11893--11905 (2022),
  \url{https://arxiv.org/abs/2205.14258}

\bibitem{gemmapytorch}
{Google}: The official {PyTorch} implementation of {Google}'s {Gemma} models.
  Reference implementation, GitHub, accessed November (2026),
  \url{https://github.com/google/gemma_pytorch}

\bibitem{diffusion}
{Google DeepMind}: {DiffusionGemma} model overview. Gemma documentation,
  accessed 30 November (2026), \url{https://gemma.ai/models/diffusiongemma/}

\bibitem{gemma3n}
{Google DeepMind}: {Gemma 3n} model overview. Gemma documentation, accessed 30
  November (2026), \url{https://gemma.ai/models/gemma-3n/}

\bibitem{gemma4}
{Google DeepMind}: {Gemma 4} model overview. Gemma documentation (2026),
  \url{https://gemma.ai/models/gemma-4/}

\bibitem{hasan2026}
Hasan, M., Vassilev, A.: Curvature cryptanalysis of smooth transformer
  feed-forward networks. arXiv:2608.28843 (2026).
  \doi{10.48550/arXiv.2608.28843}

\bibitem{hayes2024}
Hayes, J., Shumailov, I., Yona, I.: Buffer overflow in mixture of experts. In:
  NeurIPS 2024 Workshop on Safe Generative AI (2024),
  \url{https://arxiv.org/abs/2402.05526}

\bibitem{hokalman1966}
Ho, B.L., K{\'a}lm{\'a}n, R.E.: Effective construction of linear state-variable
  models from input/output functions. Regelungstechnik  \textbf{14},  545--548
  (1966). \doi{10.1524/auto.1966.14.112.545}

\bibitem{hu2022}
Hu, E.J., Shen, Y., Wallis, P., Allen-Zhu, Z., Li, Y., Wang, S., Wang, L.,
  Chen, W.: {LoRA}: Low-rank adaptation of large language models. In:
  International Conference on Learning Representations (2022),
  \url{https://arxiv.org/abs/2106.09685}

\bibitem{hf_gemma3_v455}
{Hugging Face}: {Transformers} v4.55.0 {Gemma 3} reference implementation.
  GitHub software release (2025),
  \url{https://github.com/huggingface/transformers/blob/v4.55.0/src/transformers/models/gemma3/modeling_gemma3.py}

\bibitem{jagielski2020}
Jagielski, M., Carlini, N., Berthelot, D., Kurakin, A., Papernot, N.: High
  accuracy and high fidelity extraction of neural networks. In: 29th USENIX
  Security Symposium. pp. 1345--1362. USENIX Association (2020),
  \url{https://www.usenix.org/conference/usenixsecurity20/presentation/jagielski}

\bibitem{juuti2019}
Juuti, M., Szyller, S., Marchal, S., Asokan, N.: {PRADA}: Protecting against
  {DNN} model stealing attacks. In: 2019 IEEE European Symposium on Security
  and Privacy (EuroS\&P). pp. 512--527. IEEE (2019).
  \doi{10.1109/EuroSP.2019.00044}

\bibitem{kariyappa2020}
Kariyappa, S., Qureshi, M.K.: Defending against model stealing attacks with
  adaptive misinformation. In: Proceedings of the IEEE/CVF Conference on
  Computer Vision and Pattern Recognition. pp. 770--778 (2020).
  \doi{10.1109/CVPR42600.2020.00085}

\bibitem{krishna2020}
Krishna, K., Tomar, G.S., Parikh, A.P., Papernot, N., Iyyer, M.: Thieves on
  {Sesame Street}! {Model} extraction of {BERT}-based {APIs}. In: International
  Conference on Learning Representations (2020),
  \url{https://openreview.net/forum?id=Byl5NREFDr}

\bibitem{gemma3_270m}
Lacombe, O., Kenealy, K., Black, K., Kumar, R., Visin, F., Zhang, J.:
  Introducing {Gemma 3 270M}: The compact model for hyper-efficient {AI}.
  Google Developers Blog, August 14 (2025),
  \url{https://developers.googleblog.com/en/introducing-gemma-3-270m/}

\bibitem{lin2026}
Lin, X., Ma, R., Chen, Y., Yu, H., Wang, A., Wang, X.: Cryptanalytic extraction
  of multilayer transformers. IACR Cryptology ePrint Archive, Report 2026/3082
  (2026), \url{https://eprint.iacr.org/2026/3082}

\bibitem{milli2019}
Milli, S., Schmidt, L., Dragan, A.D., Hardt, M.: Model reconstruction from
  model explanations. In: Proceedings of the Conference on Fairness,
  Accountability, and Transparency. pp.~1--9. Association for Computing
  Machinery (2019). \doi{10.1145/3287560.3287562}

\bibitem{mitchell2019}
Mitchell, M., Wu, S., Zaldivar, A., Barnes, P., Vasserman, L., Hutchinson, B.,
  Spitzer, E., Raji, I.D., Gebru, T.: Model cards for model reporting. In:
  Proceedings of the Conference on Fairness, Accountability, and Transparency.
  pp. 220--229. Association for Computing Machinery (2019).
  \doi{10.1145/3287560.3287596}

\bibitem{orekondy2019}
Orekondy, T., Schiele, B., Fritz, M.: Knockoff nets: Stealing functionality of
  black-box models. In: Proceedings of the IEEE/CVF Conference on Computer
  Vision and Pattern Recognition. pp. 4954--4963 (2019).
  \doi{10.1109/CVPR.2019.00509}

\bibitem{orekondy2020}
Orekondy, T., Schiele, B., Fritz, M.: Prediction poisoning: Towards defenses
  against {DNN} model stealing attacks. In: International Conference on
  Learning Representations (2020),
  \url{https://openreview.net/forum?id=SyevYxHtDB}

\bibitem{press2017}
Press, O., Wolf, L.: Using the output embedding to improve language models. In:
  Proceedings of the 15th Conference of the European Chapter of the Association
  for Computational Linguistics: Volume 2, Short Papers. pp. 157--163.
  Association for Computational Linguistics (2017). \doi{10.18653/v1/E17-2025}

\bibitem{rolnick2020}
Rolnick, D., K{\"o}rding, K.: Reverse-engineering deep {ReLU} networks. In:
  Proceedings of the 37th International Conference on Machine Learning.
  Proceedings of Machine Learning Research, vol.~119, pp. 8178--8187. PMLR
  (2020), \url{https://proceedings.mlr.press/v119/rolnick20a.html}

\bibitem{shazeer2020}
Shazeer, N.: {GLU} variants improve transformer. arXiv:2002.05202 (2020).
  \doi{10.48550/arXiv.2002.05202}

\bibitem{shi2026}
Shi, C., Fu, X.: Cryptanalytic extraction of isolated bias-free {GLU}
  feed-forward blocks by antipodal separation. arXiv:2608.06631 (2026).
  \doi{10.48550/arXiv.2608.06631}

\bibitem{paligemma2}
Steiner, A., Susano~Pinto, A., Tschannen, M., Keysers, D., Wang, X., Bitton,
  Y., Gritsenko, A., Minderer, M., Sherbondy, A., Long, S., Qin, S., Ingle, R.,
  Bugliarello, E., Kazemzadeh, S., Mesnard, T., Alabdulmohsin, I., Beyer, L.,
  Zhai, X.: {PaliGemma 2}: A family of versatile {VLMs} for transfer. Technical
  report, arXiv:2412.03555 (2024). \doi{10.48550/arXiv.2412.03555}

\bibitem{rope2024}
Su, J., Ahmed, M., Lu, Y., Pan, S., Bo, W., Liu, Y.: {RoFormer}: Enhanced
  transformer with rotary position embedding. Neurocomputing  \textbf{568},
  127063 (2024). \doi{10.1016/j.neucom.2023.127063}

\bibitem{tramer}
Tram{\`e}r, F., Zhang, F., Juels, A., Reiter, M.K., Ristenpart, T.: Stealing
  machine learning models via prediction {APIs}. In: 25th USENIX Security
  Symposium. pp. 601--618. USENIX Association (2016),
  \url{https://www.usenix.org/conference/usenixsecurity16/technical-sessions/presentation/tramer}

\bibitem{truong2021}
Truong, J.B., Maini, P., Walls, R.J., Papernot, N.: Data-free model extraction.
  In: Proceedings of the IEEE/CVF Conference on Computer Vision and Pattern
  Recognition. pp. 4771--4780 (2021). \doi{10.1109/CVPR46437.2021.00474}

\bibitem{vaswani2017}
Vaswani, A., Shazeer, N., Parmar, N., Uszkoreit, J., Jones, L., Gomez, A.N.,
  Kaiser, {\L}., Polosukhin, I.: Attention is all you need. In: Advances in
  Neural Information Processing Systems. vol.~30 (2017),
  \url{https://arxiv.org/abs/1706.03762}

\bibitem{wallace2020}
Wallace, E., Stern, M., Song, D.: Imitation attacks and defenses for black-box
  machine translation systems. In: Proceedings of the 2020 Conference on
  Empirical Methods in Natural Language Processing. pp. 5531--5546. Association
  for Computational Linguistics (2020). \doi{10.18653/v1/2020.emnlp-main.446}

\bibitem{yang2018}
Yang, Z., Dai, Z., Salakhutdinov, R., Cohen, W.W.: Breaking the softmax
  bottleneck: A high-rank {RNN} language model. In: International Conference on
  Learning Representations (2018), \url{https://arxiv.org/abs/1711.03953}

\bibitem{zanella2021}
Zanella-B{\'e}guelin, S., Tople, S., Paverd, A., K{\"o}pf, B.: Grey-box
  extraction of natural language models. In: Proceedings of the 38th
  International Conference on Machine Learning. Proceedings of Machine Learning
  Research, vol.~139, pp. 12278--12286. PMLR (2021),
  \url{https://proceedings.mlr.press/v139/zanella-beguelin21a.html}

\bibitem{rmsnorm2019}
Zhang, B., Sennrich, R.: Root mean square layer normalization. In: Advances in
  Neural Information Processing Systems. vol.~32 (2019),
  \url{https://arxiv.org/abs/1910.07467}

\end{thebibliography}
\clearpage
\appendix
\renewcommand{\theHsection}{appendix.\Alph{section}}
\section{Complexity Analysis Across Discrete-API Attack Scenarios}\label{app:complexity}

This appendix consolidates the asymptotic \emph{query}, \emph{client-side time}, and \emph{client-side space} complexities of every attack and diagnostic scenario analyzed in Sections~\ref{sec:shared}--\ref{sec:discussion}, bringing together the exact query formulas already stated in Sections~\ref{sec:shared-linear} and~\ref{sec:shared-restricted} alongside uniform time and memory bounds for all remaining protocols. Throughout this appendix, calligraphic \(\mathcal{O}(\cdot)\) denotes asymptotic complexity to avoid confusion with the orthogonal group \(O(d)\) used in the main text. All matrix and dimension symbols follow Table~\ref{tab:notation}: \(V\) is the vocabulary size, \(d\) the residual width, \(n\) the number of fitting prefixes (typically \(d\le n\le V\) for subspace recovery), \(k\ge 2\) the Top-\(k\) cutoff, \(q\) the Top-1 bisection depth per token (Theorem~\ref{thm:restricted-bias}), \(K\) the number of alternating refinement rounds, \(S\) the number of 1D scalar objective evaluations per prefix per round, and \(m_{\mathrm{out}}\) the number of outer MatFormer FFN channels. Server-side forward-pass cost is proportional to unique non-cached prefix evaluations (distinct from logical API calls \(N\) whenever repeated prefixes are cached, as noted in Section~\ref{sec:interfaces}). Table~\ref{tab:complexity} summarizes all scenarios, followed by brief derivations.

\begin{table}[!t]
\centering\scriptsize
\renewcommand{\arraystretch}{1.14}
\setlength{\tabcolsep}{2.8pt}
\caption{Summary of query, client-side time, and client-side space complexity across all discrete-API attack and diagnostic scenarios in Sections~\ref{sec:shared}--\ref{sec:discussion}. For SVD-based estimators, \(\mu:=\min(V,n)\) (typically \(\mu=n\) when \(d\le n\le V\)). Memory bounds assume implicit vocabulary centering and implicit orthogonal projections (never materializing \(V\times V\) matrices).}
\label{tab:complexity}
\begin{tabularx}{\linewidth}{@{}L{2.75cm}L{2.65cm}Y L{2.25cm}@{}}
\toprule
Attack / diagnostic (Sec.) & Logical queries \(N\) & Client-side time & Client-side space\\
\midrule
Uncapped linear head (Secs.~\ref{sec:shared-linear}, \ref{sec:shared-family}) & \(n\ge d\) & \(\mathcal{O}(Vn\mu)\) & \(\mathcal{O}(Vn)\)\\
Blocked-Gram large-\(V\) (Sec.~\ref{sec:shared-real}) & \(n\ge d\) & \(\mathcal{O}(Vn^2+n^3)\) & \(\mathcal{O}(Vn)\) or \(\mathcal{O}(n^2+V_{\mathrm{blk}}n+Vd)\)\\
Final-RMSNorm gauge (Sec.~\ref{sec:shared-linear}, Prop.~\ref{prop:linear-gauge}(b)) & \(n\ge \frac{d(d+1)}{2}\) & \(\mathcal{O}(Vnd+nd^4)\) (given \(\widehat{\mathbf{W}}\)) & \(\mathcal{O}(nd^2+Vd)\) (stream: \(\mathcal{O}(d^4+Vd)\))\\
Gemma~2 / PaliGemma~2 abs.\ capped (Secs.~\ref{sec:shared-gemma2}, \ref{sec:shared-family}) & \(n\ge d\) & \(\mathcal{O}(Vn\mu)\) & \(\mathcal{O}(Vn)\)\\
Gemma~2 full log probs.\ (Sec.~\ref{sec:shared-gemma2}, Alg.~\ref{alg:alt-full}) & \(n>d\) & \(\mathcal{O}\bigl(K(nSVd+Vn\mu)\bigr)\) & \(\mathcal{O}(Vn)\)\\
Gemma~2 Top-\(k\) pre-cap (Sec.~\ref{sec:shared-restricted}, Thm.~\ref{thm:restricted-bias}(b)) & \(n\bigl(1+3(\lceil\frac{V-1}{k-1}\rceil+1)\bigr)\) & \(\mathcal{O}\bigl(Vn(S_{\mathrm{inv}}+\mu)\bigr)\) & \(\mathcal{O}(Vn)\)\\
Gemma~2 Top-1 pre-cap (Sec.~\ref{sec:shared-restricted}, Thm.~\ref{thm:restricted-bias}(a)) & \(n\bigl(1+(V-1)q\bigr)\) & \(\mathcal{O}\bigl(Vn(q+\mu)\bigr)\) & \(\mathcal{O}(Vn)\)\\
Gemma~2 Top-\(k\) post-cap (Sec.~\ref{sec:shared-restricted}, Thm.~\ref{thm:restricted-bias}(c)) & \(n\bigl(1+\lceil\frac{V-1}{k-1}\rceil\bigr)\) & \(\mathcal{O}\bigl(K(nSVd+Vn\mu)\bigr)\) & \(\mathcal{O}(Vn)\)\\
Gemma~2 Top-1 post-cap (Sec.~\ref{sec:shared-restricted}, Thm.~\ref{thm:restricted-bias}(c)) & \(n\bigl(1+(V-1)q\bigr)\) & \(\mathcal{O}\bigl(nVq+K(nSVd+Vn\mu)\bigr)\) & \(\mathcal{O}(Vn)\)\\
DiffusionGemma-style (Sec.~\ref{sec:shared-family}) & \(N_{\mathrm{call}}\ge\lceil d/M_{\mathrm{vec}}\rceil\) & \(\mathcal{O}(Vn_{\mathrm{vec}}\min(V,n_{\mathrm{vec}}))\) & \(\mathcal{O}(Vn_{\mathrm{vec}})\)\\
Gemma~4~E-style 4-bit diag.\ (Sec.~\ref{sec:shared-family}) & \(n\ge d\) & \(\mathcal{O}(Vn\mu+Vd^2)\) & \(\mathcal{O}(Vn)\)\\
Gemma~3n MatFormer (Sec.~\ref{sec:nestedchannels}, Prop.~\ref{prop:matformer}) & \(2n\ (n>m_{\mathrm{out}})\) & \(\mathcal{O}(KVn\mu)\) (trunc.: \(\mathcal{O}(KVnm_{\mathrm{out}})\)) & \(\mathcal{O}(Vn)\)\\
RecurrentGemma Stage~2 (Sec.~\ref{sec:recurrentasset}, Prop.~\ref{prop:recurrent}) & \(CS_{\mathrm{seq}}\) seq.\ (\(M_{\mathrm{tr}}\) single-pos.) & \(\mathcal{O}\bigl(M_{\mathrm{tr}}Vd+N_{\mathrm{start}}I_{\mathrm{opt}}(M_{\mathrm{tr}}d^5+d^6)\bigr)\) & \(\mathcal{O}(Vd+M_{\mathrm{tr}}d^3+d^4)\)\\
Gemma~4~MoE probes (Sec.~\ref{sec:discrete-limits}) & \(P_{\mathrm{mo}}(1+M_{\mathrm{sub}})\) / pos. & \(\mathcal{O}\bigl(P_{\mathrm{mo}}M_{\mathrm{sub}}(V+\log(P_{\mathrm{mo}}M_{\mathrm{sub}}))\bigr)\) & \(\mathcal{O}(V+P_{\mathrm{mo}}M_{\mathrm{sub}})\)\\
Fine-tuning shift proj.\ (Sec.~\ref{sec:private-adaptation}, Prop.~\ref{prop:adaptation}) & \(0\) extra (Class~A queries) & \(\mathcal{O}(Vd^2)\) & \(\mathcal{O}(Vd)\)\\
\bottomrule
\end{tabularx}
\end{table}

\paragraph{1. Uncapped linear head recovery and blocked-Gram implementation (Sections~\ref{sec:shared-linear}, \ref{sec:shared-family}, and~\ref{sec:shared-real}).}
Collecting \(n\ge d\) full-vocabulary score vectors yields a matrix \(\mathbf{L}\in\R^{V\times n}\). Subtracting each column's vocabulary mean implements \(\Pmat\mathbf{L}\) in \(\mathcal{O}(Vn)\) time without materializing \(\Pmat\in\R^{V\times V}\). Thin SVD of \(\Pmat\mathbf{L}\) costs \(\mathcal{O}(Vn\min(V,n))\) time and \(\mathcal{O}(Vn)\) space. For large vocabularies (\(V\gg n\ge d\), as in Gemma~3~270M with \(V=262{,}144,n=768\)), forming the centered query Gram matrix \((\Pmat\mathbf{L})^{\mathsf{T}}(\Pmat\mathbf{L})\in\R^{n\times n}\) in vocabulary blocks of \(V_{\mathrm{blk}}\) rows costs \(\mathcal{O}(Vn^2)\), its eigendecomposition costs \(\mathcal{O}(n^3)\), and reconstructing the \(V\times d\) basis in blocks costs \(\mathcal{O}(Vnd)\), giving total time \(\mathcal{O}(Vn^2+n^3)=\mathcal{O}(Vn^2)\) and streaming space \(\mathcal{O}(n^2+V_{\mathrm{blk}}n+Vd)\) (or \(\mathcal{O}(Vn)\) when holding the score matrix in memory).

\paragraph{2. Final-RMSNorm quadratic gauge fixing (Section~\ref{sec:shared-linear}, Proposition~\ref{prop:linear-gauge}(b)).}
Spanning the \(D_{\mathrm{sym}}:=d(d+1)/2\)-dimensional symmetric matrix space \(\mathbb{S}^d\) requires \(n\ge D_{\mathrm{sym}}=\Theta(d^2)\) queries. Given a rank-\(d\) representative \(\widehat{\mathbf{W}}\in\R^{V\times d}\) (recovered first from \(\Theta(d)\) queries), computing \(\widehat{\mathbf{W}}^+\) takes \(\mathcal{O}(Vd^2)\) and projecting all \(n\) centered or raw responses \(\hat{\mathbf{h}}_j=\widehat{\mathbf{W}}^+\mathbf{y}_j\) takes \(\mathcal{O}(Vnd)\). Solving the \(n\times D_{\mathrm{sym}}\) linear system Eq.~\eqref{eq:rms-quad} via QR or normal equations costs \(\mathcal{O}(nD_{\mathrm{sym}}^2)=\mathcal{O}(nd^4)\) (with \(D_{\mathrm{sym}}^3=\mathcal{O}(d^6)\le\mathcal{O}(nd^4)\)), followed by Cholesky factorization in \(\mathcal{O}(d^3)\) and rescaling \(\widehat{\mathbf{W}}\mathbf{L}_{\mathrm{c}}^{-1}\) in \(\mathcal{O}(Vd^2)\). Storing the quadratic design matrix requires \(\mathcal{O}(nd^2+Vd)\) space, reducible to \(\mathcal{O}(d^4+Vd)\) by accumulating the \(D_{\mathrm{sym}}\times D_{\mathrm{sym}}\) normal equations in a single streaming pass.

\paragraph{3. Soft-capped complete-score recovery (Section~\ref{sec:shared-gemma2}, Algorithm~\ref{alg:alt-full}).}
Under absolute capped logits (Gemma~2 and PaliGemma~2-style), coordinatewise \(g_c^{-1}\) inversion adds \(\mathcal{O}(Vn)\) time before thin SVD, preserving \(\mathcal{O}(Vn\min(V,n))\) time and \(\mathcal{O}(Vn)\) space over \(n\ge d\) queries. Under full normalized log probabilities (Algorithm~\ref{alg:alt-full}, \(n>d\)), applying \(\mathbf{Q}_\perp\mathbf{w}=\mathbf{w}-\mathbf{U}(\mathbf{U}^{\mathsf{T}}\mathbf{w})\) implicitly evaluates each scalar objective in \(\mathcal{O}(Vd)\) time; over \(S\) scalar evaluations per prefix (multi-start grid plus bounded 1D minimization) and one thin SVD per round across \(K\) rounds, total time is \(\mathcal{O}\bigl(K(nSVd+Vn\min(V,n))\bigr)\) and space is \(\mathcal{O}(Vn)\).

\paragraph{4. Bias-enabled restricted APIs (Section~\ref{sec:shared-restricted}, Theorem~\ref{thm:restricted-bias}).}
Logical query counts are exact from Section~\ref{sec:shared-restricted}: Top-\(k\) pre-cap uses \(N=n\bigl(1+3(\lceil(V-1)/(k-1)\rceil+1)\bigr)=\Theta(nV/k)\), Top-\(k\) post-cap uses \(N=n\bigl(1+\lceil(V-1)/(k-1)\rceil\bigr)=\Theta(nV/k)\), and both Top-1 protocols use \(N=n\bigl(1+(V-1)q\bigr)=\Theta(nVq)\) (where \(q=\lceil\log_2(B/(2\varepsilon))\rceil\) achieves midpoint accuracy \(\varepsilon\)). On the client side, Top-\(k\) pre-cap solves \(nV\) independent 1D three-bias inversions (Eq.~\eqref{eq:three-bias}, \(S_{\mathrm{inv}}\) scalar evaluations each) plus one thin SVD in \(\mathcal{O}\bigl(Vn(S_{\mathrm{inv}}+\min(V,n))\bigr)\) time; Top-1 pre-cap requires \(\mathcal{O}(nVq)\) time for bisection updates plus one thin SVD in \(\mathcal{O}\bigl(Vn(q+\min(V,n))\bigr)\) time. Both post-cap protocols assemble the capped relative score matrix \([t_{x,i}]\in\R^{V\times n}\) and then run \(K\) rounds of alternating latent-reference refinement with the same per-round cost as Algorithm~\ref{alg:alt-full}, yielding \(\mathcal{O}\bigl(K(nSVd+Vn\min(V,n))\bigr)\) time for Top-\(k\) post-cap and \(\mathcal{O}\bigl(nVq+K(nSVd+Vn\min(V,n))\bigr)\) time for Top-1 post-cap. All four protocols require \(\mathcal{O}(Vn)\) space to store the reconstructed score matrix.

\paragraph{5. Diffusion trajectories and conditional 4-bit snapping (Section~\ref{sec:shared-family}).}
In the DiffusionGemma-style prototype, each mask-schedule call outputs \(M_{\mathrm{vec}}\) full-vocabulary vectors (where \(M_{\mathrm{vec}}\) equals \(N_{\mathrm{step}}T_{\mathrm{pos}}\), or \(1\) for last-position calls), so \(N_{\mathrm{call}}\ge\lceil d/M_{\mathrm{vec}}\rceil\) calls produce \(n_{\mathrm{vec}}=N_{\mathrm{call}}M_{\mathrm{vec}}\) score columns whose centered thin SVD takes \(\mathcal{O}\bigl(Vn_{\mathrm{vec}}\min(V,n_{\mathrm{vec}})\bigr)\) time and \(\mathcal{O}(Vn_{\mathrm{vec}})\) space. For the Gemma~4~E-style conditional 4-bit diagnostic, querying \(n\ge d\) absolute raw logits and recovering the head subspace costs \(\mathcal{O}(Vn\min(V,n))\) time and \(\mathcal{O}(Vn)\) space; oracle alignment (\(\mathcal{O}(Vd^2)\)) and lattice rounding (\(\mathcal{O}(Vd)\)) add lower-order overhead.

\paragraph{6. Internal Regime~II assets and operational boundaries (Sections~\ref{sec:nestedchannels}--\ref{sec:discrete-limits}).}
\emph{Gemma~3n MatFormer:} Querying \(n>m_{\mathrm{out}}\) shared prefixes on both widths takes \(N=2n\) calls; each of \(K\) alternating \(\beta\)-elimination rounds updates \(\hat{\beta}(x)\) via Eq.~\eqref{eq:beta-closed} in \(\mathcal{O}(Vnm_{\mathrm{out}})\) time plus SVD in \(\mathcal{O}(Vn\min(V,n))\) (or \(\mathcal{O}(Vnm_{\mathrm{out}})\) via rank-\(m_{\mathrm{out}}\) truncated SVD), using \(\mathcal{O}(Vn)\) space.
\emph{RecurrentGemma:} Stage~1 runs Proposition~\ref{prop:linear-gauge}(b) in \(n_{\mathrm{head}}\ge d(d+1)/2\) queries. Stage~2 evaluates \(C\ge d\) padding contexts over \(S_{\mathrm{seq}}\) trajectories of \(T_{\mathrm{pad}}\) scored steps, requiring \(CS_{\mathrm{seq}}\) multi-step calls (or \(M_{\mathrm{tr}}:=CS_{\mathrm{seq}}T_{\mathrm{pad}}\) single-position causal calls) and \(\mathcal{O}(M_{\mathrm{tr}}Vd)\) projection time onto \(\widetilde{\mathbf{W}}^+\). Joint nonlinear least squares optimizes \(p_{\mathrm{rg}}=d+d^2+d(d-1)/2=\Theta(d^2)\) parameters over \(m_{\mathrm{res}}=M_{\mathrm{tr}}d\) residuals across \(N_{\mathrm{start}}\) starts and \(I_{\mathrm{opt}}\) iterations: each Gauss--Newton / Levenberg--Marquardt step takes \(\mathcal{O}(m_{\mathrm{res}}p_{\mathrm{rg}}^2+p_{\mathrm{rg}}^3)=\mathcal{O}(M_{\mathrm{tr}}d^5+d^6)\) time and \(\mathcal{O}(m_{\mathrm{res}}p_{\mathrm{rg}}+p_{\mathrm{rg}}^2)=\mathcal{O}(M_{\mathrm{tr}}d^3+d^4)\) space, giving total time \(\mathcal{O}\bigl(M_{\mathrm{tr}}Vd+N_{\mathrm{start}}I_{\mathrm{opt}}(M_{\mathrm{tr}}d^5+d^6)\bigr)\) and explaining why direct fitting scales rapidly beyond \(d=4\).
\emph{Gemma~4~MoE probes:} Testing \(P_{\mathrm{mo}}\) prefixes with \(M_{\mathrm{sub}}\) substitutions per position uses \(P_{\mathrm{mo}}(1+M_{\mathrm{sub}})\) calls, \(\mathcal{O}\bigl(P_{\mathrm{mo}}M_{\mathrm{sub}}(V+\log(P_{\mathrm{mo}}M_{\mathrm{sub}}))\bigr)\) time, and \(\mathcal{O}(V+P_{\mathrm{mo}}M_{\mathrm{sub}})\) space.

\paragraph{7. Public-base fine-tuning incremental shift projection (Section~\ref{sec:private-adaptation}, Proposition~\ref{prop:adaptation}).}
Once \(\widehat{\mathcal{S}}_1=\col(\widehat{\mathbf{U}}_1)\) is obtained via any Class~A protocol, no extra API queries are needed because \(\E_0\) is public. Computing an orthonormal basis \(\mathbf{U}_0\in\R^{V\times d}\) of \(\Pmat\E_0\), projecting \(\widehat{\mathbf{U}}_1-\mathbf{U}_0(\mathbf{U}_0^{\mathsf{T}}\widehat{\mathbf{U}}_1)\) implicitly, and extracting the orthogonal-complement column space via thin SVD all run in \(\mathcal{O}(Vd^2)\) time and \(\mathcal{O}(Vd)\) space.

\end{document}